\documentclass[aps,prd,reprint,superscriptaddress,nofootinbib,floatfix,
               longbibliography]{revtex4-2}

\usepackage{amsmath,amssymb}
\usepackage{graphicx}
\usepackage{bm}
\usepackage{slashed}
\usepackage{dcolumn}
\usepackage{xcolor}
\usepackage[colorlinks=true,linkcolor=blue,citecolor=blue,urlcolor=blue]{hyperref}

\graphicspath{{figures/}}

\newcommand{\lH}{\lambda_H}
\newcommand{\lP}{\lambda_\Phi}
\newcommand{\lS}{\lambda_\varphi}
\newcommand{\lHP}[1]{\lambda_{H\Phi,#1}}
\newcommand{\lHS}{\lambda_{H\varphi}}
\newcommand{\lPS}{\lambda_{\Phi\varphi}}
\newcommand{\mPsq}{m_\Phi^2}
\newcommand{\mSsq}{m_\varphi^2}

\newcommand{\Tc}{T_c}
\newcommand{\Tn}{T_n}
\newcommand{\Tp}{T_p}
\newcommand{\betaH}{\beta/H_*}

\newcommand{\OmGW}{h^2\Omega_{\rm GW}}
\newcommand{\SNR}{\mathrm{SNR}}

\newcommand{\Lcut}{\Lambda}

\newcommand{\GeV}{\,\mathrm{GeV}}
\newcommand{\TeV}{\,\mathrm{TeV}}
\newcommand{\Ztwo}{\mathbb{Z}_2}
\newcommand{\BR}{\mathrm{BR}}

\newcommand{\sigSI}{\sigma_{\rm SI}^{p}}

\newif\ifshowplan \showplantrue

\begin{document}

\title{A strong electroweak phase transition through a singlet phase: gravitational waves, neutrino masses, and dark matter in the scoto-singlet model}

\author{Rameswar Sahu}
\email{rameswars@iitk.ac.in}
\affiliation{Department of Physics, Indian Institute of Technology Kanpur, Uttar Pradesh 208016, India.}

\begin{abstract}
The scoto-singlet model adds an inert scalar doublet, a real scalar
singlet, and two singlet fermions to the Standard Model. A single
$\mathbb{Z}_2$ symmetry then generates neutrino masses at one loop and
stabilizes the dark matter, while the new scalars can change the nature
of the electroweak phase transition. We ask whether this transition can
be strong enough to produce a gravitational-wave background observable by
LISA, DECIGO, or BBO, while the model remains perturbative up to 10~TeV.
Combining random scans with a targeted sampling based on active learning,
we find that it can, but never in a single step. Every strong transition
passes first through a phase in which the singlet field acquires an
expectation value, and it occurs only when the singlet vacuum is neither
too shallow nor too deep compared with the electroweak one. About one
percent of the parameter points with a negative singlet mass parameter
yield a signal detectable by DECIGO. This fraction is stable under a
change of the renormalization scale, even though the predictions for
individual points are not. The same parameter points can also explain
the dark matter and the neutrino masses. No scalar can be the dark matter
in this region, but the lightest singlet fermion reproduces the observed
abundance through coannihilation with the odd scalars. The decay
$\mu\to e\gamma$ then emerges as the most promising complementary probe
of the model.
\end{abstract}

\maketitle

\section{Introduction}
\label{sec:intro}

The Standard Model (SM) describes the known particles and their
interactions with remarkable precision, yet it leaves several basic
questions unanswered. Neutrinos are massive, but the SM offers no
mechanism for their masses. Astrophysical and cosmological observations
point to a large amount of dark matter, but none of the SM particles can
play this role. A third question concerns the early Universe itself: how
the electroweak symmetry, which is restored at high temperatures, came to
be broken as the Universe cooled.

The answer to this last question depends on the scalar sector. In the SM
with the measured Higgs mass, lattice studies have shown that the
symmetry is not broken in a phase transition at all, but in a smooth
crossover~\cite{Kajantie:1996mn,DOnofrio:2015gop}. Additional scalar
fields near the electroweak scale can change this picture. They can turn
the crossover into a first-order phase transition, in which bubbles of
the broken phase nucleate in the symmetric plasma, expand, and finally
fill the Universe. Such a transition would be interesting for two
reasons. It provides the departure from thermal equilibrium that
electroweak baryogenesis requires~\cite{Morrissey:2012db}. It would also
leave a trace that can still be observed today: the collisions of the
bubbles, and above all the sound waves that they excite in the plasma,
produce a stochastic background of gravitational
waves~\cite{Caprini:2015zlo,Caprini:2019egz,Athron:2023xlk}. For a
transition at the electroweak scale, this background is expected at
frequencies between about $10^{-4}$ and $1\,\mathrm{Hz}$. This range will
be covered by the planned space-based interferometers
LISA~\cite{LISA:2017pwj}, DECIGO~\cite{Seto:2001qf,Kawamura:2020pcg}, and
BBO~\cite{Crowder:2005nr}. Gravitational waves may therefore become a new
probe of the scalar sector, complementary to collider experiments.

The three questions are usually addressed separately, but they need not
be. A particularly economical framework for the first two is the
scotogenic model~\cite{Ma:2006km}. It extends the SM by an inert scalar
doublet~\cite{Deshpande:1977rw,Barbieri:2006dq,LopezHonorez:2006gr} and
by singlet Majorana fermions, and it imposes an exact $\Ztwo$ symmetry
under which all new fields are odd. This single symmetry has two
consequences. It forbids neutrino masses at tree level, so that they are
generated only at one loop and are naturally small. It also makes the
lightest odd particle stable, so that it can be the dark matter. The
scoto-singlet model~\cite{Beniwal:2020hjc} adds one more ingredient, a
real scalar singlet that is also odd under $\Ztwo$. Through a trilinear
coupling to the Higgs field, the singlet mixes with the neutral CP-even
component of the inert doublet. This mixing changes the neutrino-mass and
dark-matter phenomenology of the original model and opens up a large part
of its parameter space~\cite{Beniwal:2020hjc}.

The new scalars, however, do more than generate neutrino masses and
provide dark matter. They also couple to the Higgs field, and they
therefore take part in the thermal history of the electroweak symmetry.
This raises a natural question, which is the subject of this paper: can
the scoto-singlet model, with parameters that account for the neutrino
masses and the dark matter, also produce a first-order electroweak phase
transition strong enough to leave an observable gravitational-wave
signal?

Each ingredient of the model has been studied in this respect before. In
the inert doublet model, a strong first-order transition is a generic
possibility, driven by the couplings of the inert scalars to the Higgs
field~\cite{Chowdhury:2011ga,Blinov:2015vma}. The transition then
usually proceeds in a single step, although multistep histories occur in
parts of the parameter space~\cite{Benincasa:2022elt}. Extensions of the
SM by a real singlet have been studied extensively as
well~\cite{Profumo:2007wc,Espinosa:2011ax,Curtin:2014jma,Vaskonen:2016yiu,Kurup:2017dzf,Beniwal:2017eik}.
In these models the singlet can acquire an expectation value before the
electroweak symmetry is broken. The later transition into the electroweak
vacuum then proceeds across a barrier that is already present in the
tree-level potential~\cite{Espinosa:2011ax}, a mechanism that is also
known for other scalar multiplets~\cite{Patel:2012pi}.

Gravitational waves have also been studied in several scotogenic models:
in the minimal model with its inert doublet~\cite{Borah:2020wut}, in a
variant with Dirac neutrinos in which hidden scalars trigger a two-step
transition~\cite{Bian:2018bxr}, and in a model with neutrino masses at
two loops~\cite{Bonilla:2023aij}. The setup closest to ours is a recent
study of the inert doublet model extended by a real
singlet~\cite{Naik:2026nyz}, in which a two-step transition through a
singlet phase produces a signal in the decihertz range. In that model,
however, the doublet and the singlet are stabilized by two separate
discrete symmetries. The trilinear coupling $\kappa\,(\Phi^\dagger
H)\varphi$, which mixes the singlet with the inert doublet, is therefore
forbidden, and neutrino masses are not part of the study. To our
knowledge, the electroweak phase transition in the scoto-singlet model
itself has not been investigated so far.

A reliable answer to our question requires care in several respects. The
first concerns the size of the couplings. A strong transition in a single
step needs large couplings, and large couplings grow quickly under
renormalization-group evolution. In this model we find that couplings of
the required size become nonperturbative already below about $1\TeV$. A
perturbative description of such solutions is then not trustworthy, and
we must ask whether strong transitions survive when the couplings are
kept small. The second concerns the dynamics. With three scalar fields
that can acquire expectation values, the Universe may pass through
several intermediate phases before it reaches the electroweak vacuum. The
thermal history therefore has to be followed in the full field space,
rather than along a single direction. The third concerns the reliability
of the predictions. Perturbative calculations of the gravitational-wave
amplitude for a given parameter point carry large theoretical
uncertainties~\cite{Croon:2020cgk}, and conclusions should be based on
quantities that are stable against them. Finally, a consistent picture
requires that the parameter points with a strong transition also explain
the dark matter and the neutrino data, and that they respect the bounds
from lepton flavor violation.

We address these points one by one. We require all couplings to remain
perturbative up to a scale of at least $10\TeV$. We then follow the
complete thermal history in the space of the Higgs field, the neutral
CP-even component of the inert doublet, and the singlet, using the
one-loop effective potential at finite temperature. Strong transitions
turn out to be rare, so we combine two kinds of sampling. Random scans
give an unbiased estimate of how often a detectable signal occurs, and a
targeted sampling guided by machine-learning
classifiers~\cite{Caron:2019xkx} maps the region of strong transitions in
more detail. We test how robust the results are by evaluating the
transitions at the percolation temperature and by varying the
renormalization scale. Finally, for every parameter point with a
detectable signal, we compute the dark-matter relic abundance, the
neutrino masses, the rates of lepton-flavor-violating processes, and the
direct-detection cross section.

The picture that emerges is simple. When the couplings are kept
perturbative, the electroweak symmetry is never broken in a single
strong step. The Universe instead takes a detour through a phase in
which the singlet has an expectation value, either alone or together
with the Higgs field and the inert doublet, and it later tunnels from
this phase into the electroweak vacuum. How strong this second step is
depends mainly on how deep the singlet vacuum is compared with the
electroweak one. If the singlet vacuum is shallow, the transition is
weak. If it is almost as deep as the electroweak vacuum, bubbles never
form, and the Universe remains trapped in the intermediate phase.
Detectable signals come from the
window in between. Within the scanned region, about one in a hundred of the parameter points with a negative singlet mass parameter, for which the singlet direction is unstable at the origin, gives a signal detectable by DECIGO. As expected for a one-loop calculation, the   
prediction for any single point depends strongly on the renormalization
scale. The fraction of points with a detectable signal, however, changes
by less than a factor of two.

The requirement of a detectable signal also has consequences for the
other two questions. In the region where the signal is detectable, none
of the new scalars can be the dark matter in a standard thermal history.
The dark matter is instead the lighter Majorana fermion. It reaches the
observed abundance through coannihilation with the new scalars, which
requires it to be only a few percent lighter than the lightest of them. The neutrino
masses and mixings can be reproduced for every such point. Among the
lepton-flavor-violating processes, the decay $\mu\to e\gamma$ is the most
promising probe, while the conversion of muons into electrons in nuclei
turns out to be strongly suppressed.

The paper is organized as follows. In Sec.~\ref{sec:model} we introduce
the model, and in Sec.~\ref{sec:constraints} we describe the theoretical
and experimental constraints on its scalar sector.
Section~\ref{sec:veff} presents the finite-temperature effective
potential, and Sec.~\ref{sec:pt_gw} explains how we analyze the phase
transitions and compute the gravitational-wave signals. Our numerical
strategy is described in Sec.~\ref{sec:numerics}, and the results for the
phase transitions and the gravitational waves are presented in
Sec.~\ref{sec:results}. Section~\ref{sec:robustness} examines how robust
these results are. In Sec.~\ref{sec:dm_nu} we turn to dark matter,
neutrino masses, and lepton flavor violation. We illustrate our findings
with benchmark points in Sec.~\ref{sec:benchmarks} and summarize our
conclusions in Sec.~\ref{sec:conclusions}.
\section{The scoto-singlet model}
\label{sec:model}

We begin by introducing the model and fixing our notation. The
scoto-singlet model~\cite{Beniwal:2020hjc} extends the scotogenic
model~\cite{Ma:2006km} by a real scalar singlet. Besides the SM fields, it
therefore contains three kinds of new fields: an inert scalar doublet
$\Phi$, a real scalar singlet $\varphi$, and gauge-singlet Majorana
fermions $\psi_k$. All of them are odd under an exact $\Ztwo$ symmetry,
under which the SM fields are even.

This symmetry is the organizing principle of the model, and it plays two
roles. First, it forbids the coupling of the lepton doublets to the new
fermions through the Higgs doublet. A Dirac mass for the neutrinos can
then not arise at tree level, and the neutrino masses are generated only
at one loop. Second, it makes the lightest $\Ztwo$-odd particle stable,
so that this particle is a candidate for the dark matter (DM). We
consider the minimal version of the model with two Majorana fermions,
$k=1,2$. Two is the smallest number of fermions that can reproduce the
two measured neutrino mass splittings. The quantum numbers of the new
fields are listed in Table~\ref{tab:fields}.

In the rest of this section we first describe the scalar potential and
the resulting mass spectrum. We then discuss the structure of the
potential away from the electroweak vacuum, which will be the key to the
phase transition. Finally, we turn to the fermions, which generate the
neutrino masses, and to the possible dark-matter candidates.

\begin{table}[t]
\caption{\label{tab:fields}Quantum numbers of the new fields. All SM fields
are even under $\Ztwo$. The hypercharge is normalized as $Q=T_3+Y$.}
\begin{ruledtabular}
\begin{tabular}{lcccc}
Field & $SU(3)_C$ & $SU(2)_L$ & $U(1)_Y$ & $\Ztwo$ \\
\hline
$\Phi$             & $\mathbf{1}$ & $\mathbf{2}$ & $1/2$ & $-$ \\
$\varphi$          & $\mathbf{1}$ & $\mathbf{1}$ & $0$   & $-$ \\
$\psi_k$ ($k=1,2$) & $\mathbf{1}$ & $\mathbf{1}$ & $0$   & $-$ \\
\end{tabular}
\end{ruledtabular}
\end{table}

\subsection{Scalar potential and spectrum}
\label{subsec:scalar_sector}

The scalar sector determines both the particle spectrum and, as we shall
see, the thermal history of the model. Its potential is the most general
renormalizable one that is invariant under the gauge group and under the
$\Ztwo$ symmetry,
\begin{align}
V ={}& -\mu_H^2\, H^\dagger H + \lH (H^\dagger H)^2
      + \mPsq\, \Phi^\dagger\Phi + \lP (\Phi^\dagger\Phi)^2
\nonumber\\
&+ \tfrac12 \mSsq\, \varphi^2 + \tfrac14 \lS\, \varphi^4
 + \lHP1 (H^\dagger H)(\Phi^\dagger\Phi)
\nonumber\\
&+ \lHP2 (H^\dagger\Phi)(\Phi^\dagger H)
 + \tfrac12 \left[\lHP3 (H^\dagger\Phi)^2 + \mathrm{H.c.}\right]
\nonumber\\
&+ \tfrac12 \lHS\, (H^\dagger H)\,\varphi^2
 + \tfrac12 \lPS\, (\Phi^\dagger\Phi)\,\varphi^2
\nonumber\\
&+ \left[\kappa\, (\Phi^\dagger H)\,\varphi + \mathrm{H.c.}\right],
\label{eq:potential}
\end{align}
where $H$ is the SM Higgs doublet. The trilinear coupling
$\kappa$ has mass dimension one, and it is the only renormalizable
operator that couples all three scalar multiplets. It is allowed by the
symmetry because both $\Phi^\dagger H$ and $\varphi$ are $\Ztwo$ odd, so
their product is even. This term will play a central role in what
follows. It mixes the neutral components of $\Phi$ and $\varphi$ in the
electroweak vacuum, and it links the three field directions during the
thermal evolution. We take all couplings in Eq.~\eqref{eq:potential} to
be real, so that the scalar sector conserves CP.

The vacuum of interest today is the one in which only the Higgs doublet
acquires an expectation value,
\begin{equation}
\langle H\rangle = \frac{1}{\sqrt2}\begin{pmatrix}0\\ v\end{pmatrix},
\qquad
\langle\Phi\rangle = 0,
\qquad
\langle\varphi\rangle = 0,
\label{eq:vacuum}
\end{equation}
with $v=246.22\GeV$. Since neither $\Phi$ nor $\varphi$ acquires an
expectation value, the $\Ztwo$ symmetry remains unbroken in this vacuum.
The minimization condition gives $\mu_H^2=\lH v^2$, and the Higgs mass is
$m_h^2=2\lH v^2$, so that $m_h=125.20\GeV$ fixes $\lH\simeq0.129$. At tree
level, the Higgs mass and the electroweak vacuum are therefore the same as
in the SM.

To obtain the spectrum of the new scalars, we write the inert doublet in
terms of its components,
\begin{equation}
\Phi = \begin{pmatrix} \phi^+ \\[2pt] \frac{1}{\sqrt2}\left(\phi_R + i A\right)
\end{pmatrix}.
\label{eq:Phi}
\end{equation}
Since $\langle\Phi\rangle=0$, none of these components is absorbed by the
gauge bosons, and $\phi^\pm$, $\phi_R$, and $A$ are all physical fields.
The charged scalar and the CP-odd scalar $A$ have no partner to mix with,
and their masses are
\begin{align}
m_{\phi^\pm}^2 &= \mPsq + \tfrac12 \lHP1 v^2,
\label{eq:mch}\\
m_A^2 &= \mPsq + \tfrac12 \left(\lHP1+\lHP2-\lHP3\right) v^2 .
\label{eq:mA}
\end{align}

The CP-even component $\phi_R$ is different as it mixes with the singlet through the trilinear
coupling. In the basis $(\phi_R,\varphi)$ the
mass-squared matrix reads
\begin{equation}
\mathcal{M}_{\rm even}^2 =
\begin{pmatrix} a & c \\ c & b \end{pmatrix},
\label{eq:Meven}
\end{equation}
with
\begin{equation}
\begin{aligned}
a &= \mPsq + \tfrac12\left(\lHP1+\lHP2+\lHP3\right) v^2,\\
b &= \mSsq + \tfrac12 \lHS v^2,
\qquad
c = \kappa v .
\end{aligned}
\label{eq:abc}
\end{equation}
The off-diagonal entry $c$ is proportional to $\kappa$, so the mixing
disappears when the trilinear coupling is switched off. The mass
eigenstates are
\begin{equation}
\eta_1 = \cos\theta\,\phi_R + \sin\theta\,\varphi,
\qquad
\eta_2 = -\sin\theta\,\phi_R + \cos\theta\,\varphi,
\label{eq:eta}
\end{equation}
with masses
\begin{equation}
m_{\eta_{1,2}}^2 = \frac12\left[a+b \pm \sqrt{(a-b)^2 + 4c^2}\,\right].
\label{eq:meta}
\end{equation}
We label the states so that $m_{\eta_1}\ge m_{\eta_2}$. With this ordering,
the mixing angle is fixed uniquely in the interval $(-\pi/2,\pi/2]$ by
\begin{equation}
\cos 2\theta = \frac{a-b}{m_{\eta_1}^2-m_{\eta_2}^2},
\qquad
\sin 2\theta = \frac{2c}{m_{\eta_1}^2-m_{\eta_2}^2} .
\label{eq:theta}
\end{equation}
The lighter state $\eta_2$ is mostly singlet when $|\theta|<\pi/4$ and
mostly doublet otherwise. Both situations occur in the parameter region of
interest, and we therefore do not attach a fixed singlet or doublet
character to $\eta_2$.

The potential of Eq.~\eqref{eq:potential} contains more parameters than
we need, and we reduce their number by one simplifying choice. In the
numerical analysis we set $\lHP3=\lHP2$. With this choice,
Eqs.~\eqref{eq:mch} and \eqref{eq:mA} give $m_A=m_{\phi^\pm}$. The charged
and CP-odd scalars are then degenerate, and their one-loop contribution
to the $T$ parameter vanishes for any value of the mixing angle, so that
the oblique constraints act only through $S$. This choice is a
simplifying assumption. It is not required by any symmetry or
measurement, but it removes one free parameter without affecting the
features of the model that matter for the phase transition. With $\lH$
and $\mu_H^2$ fixed by the Higgs mass and the electroweak scale, the
scalar sector is then described by nine parameters,
\begin{equation}
\left\{\lP,\ \lS,\ \lPS,\ \lHP1,\ \lHP2,\ \lHS,\ \kappa,\ \mPsq,\ \mSsq\right\}.
\label{eq:params}
\end{equation}

\subsection{Tree-level vacuum structure}
\label{subsec:vacuum_structure}

The mass spectrum derived above describes only small fluctuations around the electroweak vacuum.
To understand the phase transition, we also need to know what the
potential looks like away from this vacuum, because the early Universe
may pass through other phases before it reaches it. In this subsection we
therefore examine the stationary points of the tree-level potential. The
thermal corrections, which we add in Sec.~\ref{sec:veff}, decide when
each phase is favored, but much of the structure that matters is already
visible at tree level.

The thermal history takes place in the space of the neutral CP-even
field directions. We denote the corresponding background fields by
\begin{equation}
H^0 = \frac{h}{\sqrt2},
\qquad
\Phi^0 = \frac{p}{\sqrt2},
\qquad
\varphi = s ,
\label{eq:background}
\end{equation}
where $p$ is the background value of $\phi_R$. Along these directions the
tree-level potential reads
\begin{align}
V_0(h,p,s) ={}& -\tfrac12 \mu_H^2 h^2 + \tfrac14 \lH h^4
 + \tfrac12 \mPsq p^2 + \tfrac14 \lP p^4
\nonumber\\
&+ \tfrac12 \mSsq s^2 + \tfrac14 \lS s^4 + \kappa\, h\, p\, s
\nonumber\\
&+ \tfrac14 \left(\lHP1+\lHP2+\lHP3\right) h^2 p^2
\nonumber\\
&+ \tfrac14 \lHS h^2 s^2 + \tfrac14 \lPS p^2 s^2 .
\label{eq:V0}
\end{align}
We label a phase by the fields that are nonzero in it. The electroweak
vacuum of Eq.~\eqref{eq:vacuum} is then $(v,0,0)$, and its energy density
is $V_0(v,0,0)=-\lH v^4/4$.

The most important alternative to the electroweak vacuum is a phase in
which only the singlet is nonzero. Such a phase exists if the singlet
mass parameter is negative. For $\mSsq<0$, the point $(0,0,w)$ with
\begin{equation}
w^2 = -\frac{\mSsq}{\lS}
\label{eq:w}
\end{equation}
is a stationary point of $V_0$. In this singlet phase the electroweak
symmetry is unbroken, while the $\Ztwo$ symmetry is broken by the singlet
expectation value. Its energy density is $V_0(0,0,w)=-m_\varphi^4/(4\lS)$,
where $m_\varphi^4\equiv(\mSsq)^2$.

The relative depth of the two minima will be the central quantity of our
analysis. We measure it by the ratio
\begin{equation}
r \equiv \frac{V_0(0,0,w)}{V_0(v,0,0)} = \frac{m_\varphi^4}{\lS \lH v^4},
\qquad (\mSsq<0).
\label{eq:r}
\end{equation}
The electroweak vacuum can be the global minimum only if $r<1$, that is,
only if it is deeper than the singlet one. This condition is necessary
but not sufficient, because other stationary points may still lie deeper.
We therefore check numerically for every parameter point that the
electroweak vacuum is the global minimum (Sec.~\ref{sec:constraints}).
When $(v,0,0)$ and $(0,0,w)$ are both local minima, an important feature
appears: the two minima are separated by a barrier that exists already at
tree level, without any thermal effect. For $(v,0,0)$ to be a minimum
along the singlet direction, the portal coupling must lift the singlet
mass at the electroweak vacuum, $\mSsq+\frac12\lHS v^2>0$. We shall see
in Sec.~\ref{sec:results} that the ratio $r$ controls, to a large extent,
the strength of the phase transition.

Phases with several nonzero fields can also occur, and here the
trilinear coupling leaves a characteristic imprint. The derivative of
$\kappa\,hps$ with respect to any one field is proportional to the
product of the other two. A stationary point with $h\neq0$ and either
$p\neq0$ or $s\neq0$ must therefore have all three fields nonzero, as
long as $\kappa\neq0$. Mixed phases that involve the Higgs direction thus
appear in the form $(h,p,s)$, and they break both the electroweak and the
$\Ztwo$ symmetries.

The inert direction, finally, behaves differently from the singlet one. A
stationary point $(0,u,0)$ with $u\neq0$ would require $\mPsq<0$. In that
case, Eq.~\eqref{eq:mch} shows that only a large and positive $\lHP1$ can
keep the charged scalar above the LEP limit. At the same time, the
charged scalar cannot become heavy, because $\lHP1$ is bounded in our
scan. Both effects enhance the charged-scalar loop in
$h\to\gamma\gamma$, whose amplitude grows with $\lHP1 v^2/m_{\phi^\pm}^2$
and interferes destructively with the $W$ loop. We checked this
explicitly with a random sample drawn from the scan ranges of
Sec.~\ref{sec:numerics}, but with $\mPsq<0$. None of the points with
a physical spectrum satisfies the diphoton constraint of
Sec.~\ref{sec:constraints}. We therefore restrict the analysis to
$\mPsq\ge0$. As a consequence, the singlet is the only new field direction
that can be destabilized at the origin of field space, and the singlet
phase is the natural intermediate step on the way to the electroweak
vacuum.

\subsection{Fermion sector and radiative neutrino masses}
\label{subsec:neutrino_masses}

We now turn to the fermions, which connect the inert doublet to the
leptons and generate the neutrino masses. Their Lagrangian is
\begin{equation}
\mathcal{L}_\psi = \sum_{k=1}^{2}\left[
\frac12\,\overline{\psi_k}\left(i\slashed{\partial} - M_k\right)\psi_k
- \left( y_{k\alpha}\,\overline{L_\alpha}\,\widetilde{\Phi}\,\psi_k
+ \mathrm{H.c.}\right)\right],
\label{eq:Lpsi}
\end{equation}
where $L_\alpha$ ($\alpha=e,\mu,\tau$) are the lepton doublets,
$\widetilde\Phi=i\sigma_2\Phi^*$, and $y$ is a complex $2\times3$ Yukawa
matrix. We work in the basis in which the Majorana mass matrix is real,
positive, and diagonal, and we order the masses as $M_1<M_2$. In the
following we write $m_{\psi_k}\equiv M_k$.

Since $\langle\Phi\rangle=0$, the Yukawa coupling does not generate a
neutrino mass at tree level. A Majorana mass arises instead at one loop,
from diagrams in which $\psi_k$ and the neutral scalars $\eta_1$, $\eta_2$,
and $A$ circulate~\cite{Ma:2006km,Beniwal:2020hjc}. The result can be
written as
\begin{equation}
(M_\nu)_{\alpha\beta} = \sum_{k=1}^{2} y_{k\alpha}\, \Lambda_k\, y_{k\beta},
\label{eq:Mnu}
\end{equation}
with
\begin{align}
\Lambda_k = \frac{m_{\psi_k}}{32\pi^2}\Big[
&\cos^2\theta\, F\big(m_{\eta_1}^2/m_{\psi_k}^2\big)
+ \sin^2\theta\, F\big(m_{\eta_2}^2/m_{\psi_k}^2\big)
\nonumber\\
&- F\big(m_A^2/m_{\psi_k}^2\big)\Big],
\label{eq:Lambdak}
\end{align}
where
\begin{equation}
F(x) = \frac{x\ln x}{x-1}.
\label{eq:Floop}
\end{equation}
The structure of $\Lambda_k$ is easy to understand. Only the $\phi_R$
component of $\eta_1$ and $\eta_2$ couples to the leptons, which explains
the weights $\cos^2\theta$ and $\sin^2\theta$. The CP-even and CP-odd
scalars contribute with opposite signs, so that, as in the scotogenic
model, the neutrino masses vanish when the two contributions cancel. In
the limit $\theta\to0$ this happens for $m_{\eta_1}=m_A$, which
corresponds to $\lHP3\to0$. With only two fermions, $M_\nu$ has rank two,
and the lightest neutrino is massless.

Rather than scanning the Yukawa couplings directly, we use the neutrino
data to fix them. This is done with the Casas--Ibarra
method~\cite{Casas:2001sr}, adapted to two fermions. Writing
$M_\nu=U^*D_\nu U^\dagger$, where $U$ is the
Pontecorvo--Maki--Nakagawa--Sakata (PMNS) matrix, every Yukawa matrix
that reproduces the oscillation data can be written as
\begin{equation}
y = \widehat{\Lambda}^{-1/2}\, R\, D_\nu^{1/2}\, U^\dagger,
\qquad
\widehat\Lambda = \mathrm{diag}(\Lambda_1,\Lambda_2),
\label{eq:CI}
\end{equation}
where $\widehat\Lambda^{-1/2}$ is taken on the principal branch when a
$\Lambda_k$ is negative. We assume normal ordering, for which
\begin{equation}
D_\nu^{1/2} =
\begin{pmatrix}
0 & \sqrt{m_2} & 0\\
0 & 0 & \sqrt{m_3}
\end{pmatrix},
\label{eq:Dnu}
\end{equation}
with $m_1=0$, $m_2=\sqrt{\Delta m_{21}^2}$, and $m_3=\sqrt{\Delta m_{31}^2}$.
The remaining freedom is contained in the matrix $R$, a complex
orthogonal $2\times2$ matrix that we write as
\begin{equation}
R = \begin{pmatrix}\cos z & \sin z\\ -\sin z & \cos z\end{pmatrix},
\qquad
z = z_1 + i z_2 ,
\label{eq:R}
\end{equation}
with $z_1$ and $z_2$ real. For $U$ we use the standard
parametrization~\cite{ParticleDataGroup:2024cfk}, multiplied on the right
by $\mathrm{diag}(1,e^{i\xi},1)$. Since $m_1=0$, the phase $\xi$ is the only
physical Majorana phase. The mixing angles, the Dirac phase, and the mass
splittings are fixed to the NuFIT~6.0 best-fit values for normal
ordering, obtained with the Super-Kamiokande atmospheric
data~\cite{Esteban:2024eli}: $\sin^2\theta_{12}=0.308$,
$\sin^2\theta_{13}=0.02215$, $\sin^2\theta_{23}=0.470$,
$\delta_{\rm CP}=212^\circ$, $\Delta m_{21}^2=7.49\times10^{-5}\,{\rm eV}^2$,
and $\Delta m_{31}^2=2.534\times10^{-3}\,{\rm eV}^2$. For a given scalar
spectrum, the fermion sector is then fully specified by four quantities:
the masses $m_{\psi_1}$ and $m_{\psi_2}$, the complex angle $z$, and the
Majorana phase $\xi$. We discuss their ranges in
Sec.~\ref{subsec:nu_lfv}.

\subsection{Dark matter candidates}
\label{subsec:dm_candidates}

The last ingredient is the dark matter. The lightest $\Ztwo$-odd particle
is stable, and to be the dark matter it must be electrically neutral.
This leaves three candidates: the CP-even scalar $\eta_2$, the CP-odd
scalar $A$, and the lighter fermion $\psi_1$. Both scalar and fermion
dark matter have been studied in the scotogenic and scoto-singlet
literature~\cite{Ma:2006km,Barbieri:2006dq,LopezHonorez:2006gr,Beniwal:2020hjc}.

In this work we do not choose a candidate from the outset. We first
determine the region of parameter space in which the phase transition
produces a detectable gravitational-wave signal, and only then ask which
candidate can account for the observed relic density there. As we show in
Sec.~\ref{sec:dm_nu}, no scalar can account for the observed dark matter
in this region in a standard thermal history, and the dark matter must
therefore be the fermion $\psi_1$.
\section{Constraints on the scalar sector}
\label{sec:constraints}

Before we study the thermal history, we make sure that every parameter
point describes a consistent theory and agrees with existing data. This
section collects the conditions that we impose for this purpose. They
fall into two groups. The first group consists of theoretical
requirements on the scalar potential: the couplings must be perturbative,
the potential must be bounded from below, scattering amplitudes must
respect unitarity, and the electroweak vacuum must be the global minimum.
We also require that the model remain weakly coupled up to a high scale,
a condition that will turn out to shape our results. The second group
consists of experimental constraints, from direct searches at LEP, from
the properties of the Higgs boson, and from electroweak precision data.
All conditions are summarized in Table~\ref{tab:constraints}.

Throughout, the couplings of Eq.~\eqref{eq:potential} are understood as
$\overline{\rm MS}$ parameters at the scale $Q=v$. The constraints
discussed here involve only the scalar sector. Those that involve the
fermions, namely lepton flavor violation, the relic density, and direct
detection, also depend on the Yukawa couplings and on the masses
$m_{\psi_k}$. We therefore discuss them separately, in
Sec.~\ref{sec:dm_nu}.

\subsection{Theoretical consistency}
\label{subsec:theory}

We begin with the conditions that the scalar potential must satisfy for
the theory to be well defined.

\paragraph*{Perturbativity and stability.}
The simplest requirement is that all quartic couplings be perturbative,
$|\lambda_i|<4\pi$. The same couplings also decide whether the potential is
bounded from below, because at large field values only the quartic terms
matter. These terms form a quadratic form in $|H|^2$, $|\Phi|^2$, and
$\varphi^2$, with one complication. The $\lHP2$ and $\lHP3$ operators
depend not only on the magnitudes of the two doublets but also on their
relative orientation. Minimizing over this orientation replaces $\lHP1$ by
$\lHP1+\min\left(0,\lHP2-|\lHP3|\right)$. The potential is then bounded
from below if the resulting $3\times3$ matrix of quartic couplings is
copositive, and we impose the necessary and sufficient conditions for
copositivity given in Ref.~\cite{Kannike:2012pe}. The trilinear coupling
$\kappa$ does not enter these conditions, because its contribution is
subleading at large field values. It is limited instead by a naturalness
argument: a large $\kappa$ induces a large one-loop correction to the Higgs
mass, which leads to the estimate
$|\kappa|\lesssim1.5\TeV$~\cite{Beniwal:2020hjc}. Our scan range,
$|\kappa|\le500\GeV$, satisfies this bound comfortably.

\paragraph*{Perturbative unitarity.}
Perturbativity of the couplings is a necessary condition, but a stronger
requirement follows from the unitarity of scattering amplitudes. At high
energies, the two-to-two scattering of the scalar fields is governed by
the quartic couplings alone. To capture all channels, we write the two
doublets and the singlet in terms of nine real fields and construct the
full matrix of $s$-wave amplitudes between the 45 two-particle states.
Every eigenvalue of this matrix must satisfy
$|a_0|<1/2$~\cite{Lee:1977eg}. Rather than relying on a block-diagonal
decomposition, we compute the matrix numerically from the fourth
derivatives of the potential and diagonalize it for each parameter point.
As a check, when the singlet couplings are switched off, our eigenvalues
reproduce the analytic results for the two-Higgs-doublet
model~\cite{Ginzburg:2005dt}.

\paragraph*{Vacuum structure.}
The electroweak vacuum must be a stable minimum, so all physical masses
squared must be positive. It must also be the global minimum of the
tree-level potential; otherwise the Universe would eventually end up in a
different, deeper vacuum. As discussed in
Sec.~\ref{subsec:vacuum_structure}, this second condition is not
automatic when $\mSsq<0$, and in the presence of the trilinear coupling it
cannot be reduced to simple analytic inequalities. We therefore minimize
the tree-level potential numerically in the neutral field space
$(h,p,a,s)$, where $a$ is the CP-odd neutral component of $\Phi$. The
minimization starts from 120 initial points distributed over the field
space, and a parameter point is rejected if any of the minima found lies
deeper than $(v,0,0)$. 

\paragraph*{Validity up to $10\TeV$.}
All conditions so far are imposed at the single scale $Q=v$. They do not
ensure that the model remains weakly coupled at higher energies, and not
even up to the masses of its own heavy states. Large quartic couplings
grow quickly under renormalization-group (RG) running, and they can enter
the nonperturbative regime at a surprisingly low scale. To control this,
we evolve all dimensionless couplings with the one-loop $\beta$ functions
of the scoto-singlet model~\cite{Beniwal:2020hjc}, starting from $Q=v$.
The gauge couplings and the top Yukawa coupling are taken from
Ref.~\cite{Buttazzo:2013uya}, and the remaining Yukawa couplings are
neglected. For the fermions $\psi_k$ this is justified because their
Yukawa couplings are small. Even the largest values allowed by lepton
flavor violation satisfy $|y_{k\alpha}|<0.22$, with a median of $0.036$
over our parameter points (Sec.~\ref{subsec:nu_lfv}). We define the
validity scale $\Lcut$ as the scale at which the first quartic coupling
reaches $|\lambda_i|=4\pi$, and we require
\begin{equation}
\Lcut \ge 10\TeV .
\label{eq:cutoff}
\end{equation}

This requirement shapes our results in an essential way, and it is
worth explaining why we impose it. In a preliminary scan, we allowed the
couplings to take any value up to $4\pi$ at $Q=v$. The strongest
transitions then occurred for large portal couplings, $\lHS\sim10$. For
such points, however, the couplings become nonperturbative below about
$1\TeV$, often below the mass of the heavier CP-even scalar itself. A
weakly coupled description of these points, and in particular the
one-loop effective potential used to compute their phase transition,
cannot be trusted. Equation~\eqref{eq:cutoff} removes them, and it
restricts the analysis to a region in which the one-loop treatment of
Secs.~\ref{sec:veff} and \ref{sec:pt_gw} is meaningful.

\subsection{Collider and precision constraints}
\label{subsec:pheno}

We now turn to the experimental constraints. The new scalars can be
probed in three ways: directly, through their production at colliders;
indirectly, through their effect on the decays of the Higgs boson; and
through their loop contributions to electroweak precision observables.
We discuss these in turn.

\paragraph*{LEP.}
The inert scalars couple to the electroweak gauge bosons, so they could
have been produced in electron--positron collisions at LEP. Charged
scalars are excluded below roughly $80\GeV$, and we require
$m_{\phi^\pm}>80\GeV$~\cite{Pierce:2007ut}. This bound also closes the
decays $Z\to\phi^+\phi^-$ and $W^\pm\to\phi^\pm X$. For the neutral
states, we require the decay $Z\to A\,\eta_i$ to be kinematically
forbidden, $m_A+m_{\eta_i}>m_Z$. In addition, we apply the LEP-II exclusion
of neutral inert scalars~\cite{Lundstrom:2008ai}. It removes the region
with $m_{\rm light}<80\GeV$, $m_{\rm heavy}<100\GeV$, and
$m_{\rm heavy}-m_{\rm light}>8\GeV$, and we apply it to both pairs
$(A,\eta_1)$ and $(A,\eta_2)$. Since only the $\phi_R$ component of $\eta_i$
couples to the $Z$ boson, applying these limits to both CP-even states is
conservative.

\paragraph*{Invisible Higgs decays.}
Light inert scalars also affect the Higgs boson itself. The couplings of
$h$ to pairs of $\Ztwo$-odd scalars follow from Eq.~\eqref{eq:potential}.
For the CP-even states, they are obtained after rotation to the mass
basis, and they include a contribution from $\kappa$. When kinematically
allowed, these couplings induce the decays $h\to\eta_i\eta_j$ and $h\to AA$.
The scalars produced in this way decay further into $\psi_1$ and leptons.
We count all such decays as invisible, which is conservative, and we
require $\BR(h\to{\rm inv})<0.107$~\cite{ATLAS:2023tkt}.

\paragraph*{Diphoton rate.}
The charged scalar affects the Higgs boson through loops as well. It
contributes to $h\to\gamma\gamma$ with an amplitude proportional to
$\lHP1 v^2/(2m_{\phi^\pm}^2)$~\cite{Djouadi:2005gi}. The tree-level
couplings of $h$ to the SM particles are unchanged, so the Higgs
production rates are those of the SM, and the signal strength is
\begin{equation}
\mu_{\gamma\gamma} =
\frac{\Gamma(h\to\gamma\gamma)}{\Gamma_{\rm SM}(h\to\gamma\gamma)}
\left[1-\BR(h\to{\rm inv})\right].
\label{eq:mugg}
\end{equation}
Here the second factor accounts for the change of the total width. We
require $\mu_{\gamma\gamma}$ to lie within $2\sigma$ of the measured
average, $\mu_{\gamma\gamma}=1.10\pm0.06$~\cite{ParticleDataGroup:2024cfk},
that is, $0.98<\mu_{\gamma\gamma}<1.22$. This choice is deliberately
strict, and the reason is worth spelling out. A positive $\lHP1$ combined
with a light charged scalar suppresses the diphoton rate. Since the
measured central value lies above unity, a suppression of even a few
percent moves the prediction to the lower edge of the allowed range, and
we exclude such points rather than accept them at the margin.

\paragraph*{Electroweak precision data.}
Finally, the new scalars modify the self-energies of the gauge bosons. We
describe these effects by the oblique parameters $S$ and
$T$~\cite{Peskin:1991sw}, which we compute at one loop with the
inert-doublet expressions of Ref.~\cite{Barbieri:2006dq}. We extend these
expressions to include the $\phi_R$--$\varphi$ mixing, taking into account
that only the $\phi_R$ component of each $\eta_i$ couples to the gauge
bosons. As noted in Sec.~\ref{subsec:scalar_sector}, $T=0$ for our choice
$\lHP3=\lHP2$, so the constraint acts through $S$. We compare our results
with the global electroweak fit of Ref.~\cite{Fischer:2026bka}, which
gives $S=0.01\pm0.07$ and $T=0.02\pm0.05$ for $U=0$, with a correlation
coefficient of $0.94$. We require $\chi^2_{ST}<5.99$, which corresponds to
the $95\%$ confidence level for two degrees of freedom.

\begin{table}[t]
\caption{\label{tab:constraints}Constraints imposed on every parameter
point. Couplings are evaluated at $Q=v$, except in the cutoff condition.}
\begin{ruledtabular}
\begin{tabular}{ll}
Constraint & Condition \\
\hline
Perturbativity     & $|\lambda_i|<4\pi$ \\
Bounded from below & copositivity~\cite{Kannike:2012pe} \\
Unitarity          & $|a_0|<1/2$ ($45\times45$ matrix) \\
Global minimum     & $(v,0,0)$ deepest in $(h,p,a,s)$ \\
Validity scale     & $\Lcut\ge10\TeV$ \\
LEP                & $m_{\phi^\pm}>80\GeV$, $m_A+m_{\eta_i}>m_Z$ \\
                   & LEP-II neutral limit~\cite{Lundstrom:2008ai} \\
Invisible width    & $\BR(h\to{\rm inv})<0.107$~\cite{ATLAS:2023tkt} \\
Diphoton rate      & $0.98<\mu_{\gamma\gamma}<1.22$~\cite{ParticleDataGroup:2024cfk} \\
Oblique parameters & $\chi^2_{ST}<5.99$~\cite{Fischer:2026bka} \\
\end{tabular}
\end{ruledtabular}
\end{table}
\section{Finite-temperature effective potential}
\label{sec:veff}

The tree-level potential of Sec.~\ref{sec:model} tells us which vacua the
model has today, but not which phase the Universe prefers at a given
temperature. In the early Universe the scalar fields evolve in a hot
plasma, and all particles that couple to them modify the shape of the
potential through quantum and thermal fluctuations. These modifications
restore the electroweak symmetry at high temperature, and they decide
when, and how, it is broken again as the Universe cools. To describe them
we use the one-loop effective potential in the background fields
$(h,p,s)$ of
Eq.~\eqref{eq:background}~\cite{Coleman:1973jx,Dolan:1973qd,Quiros:1999jp},
\begin{equation}
V_{\rm eff}(h,p,s,T) = V_0 + V_{\rm CW} + V_{\rm CT} + V_T .
\label{eq:Veff}
\end{equation}
Here $V_0$ is the tree-level potential, $V_{\rm CW}$ the one-loop
Coleman--Weinberg correction at zero temperature, $V_{\rm CT}$ a set of
counterterms, and $V_T$ the one-loop thermal correction. We work in the
Landau gauge. In this section we describe each term in turn, together
with the choices we make in evaluating it, and we close with a discussion
of the limitations of this approach.

One feature of the field space is worth noting from the start, because it
will help us interpret the thermal histories later on. A nonzero
background value of $p$ breaks the electroweak symmetry, just as a
nonzero $h$ does, because $\Phi$ is an $SU(2)_L$ doublet with nonzero
hypercharge. The gauge-boson masses therefore depend on the combination
$h^2+p^2$. A nonzero $s$, in contrast, breaks only the $\Ztwo$ symmetry
and leaves the electroweak symmetry intact.

\subsection{Field-dependent masses}
\label{subsec:masses}

Both the zero-temperature and the thermal corrections are determined by
the masses of the particles in the presence of the background fields. We
therefore begin with these masses. For the scalars, they are the
eigenvalues of three mass matrices, one for each sector that does not mix
with the others. In the CP-even sector, spanned by the fluctuations
around $(h,p,s)$, the mass matrix $\mathcal{M}^2_{\rm even}(h,p,s)$ has the
entries
\begin{equation}
\begin{aligned}
\mathcal{M}^2_{hh} &= 3\lH h^2 + \tfrac12\lambda_L p^2 + \tfrac12\lHS s^2 - \mu_H^2,\\
\mathcal{M}^2_{pp} &= \tfrac12\lambda_L h^2 + 3\lP p^2 + \tfrac12\lPS s^2 + \mPsq,\\
\mathcal{M}^2_{ss} &= \tfrac12\lHS h^2 + \tfrac12\lPS p^2 + 3\lS s^2 + \mSsq,\\
\mathcal{M}^2_{hp} &= \kappa s + \lambda_L h p,\\
\mathcal{M}^2_{hs} &= \kappa p + \lHS h s,\\
\mathcal{M}^2_{ps} &= \kappa h + \lPS p s,
\end{aligned}
\label{eq:Meven_field}
\end{equation}
where $\lambda_L\equiv\lHP1+\lHP2+\lHP3$. The trilinear coupling appears in
all three off-diagonal entries, so that away from the electroweak vacuum
all three CP-even states mix in general. The CP-odd sector contains the
neutral Goldstone boson $G^0$ of $H$ and the state $A$ of $\Phi$. Its mass
matrix is
\begin{equation}
\begin{aligned}
\mathcal{M}^2_{G^0G^0} &= \lH h^2 + \tfrac12\lambda_A p^2 + \tfrac12\lHS s^2 - \mu_H^2,\\
\mathcal{M}^2_{AA} &= \tfrac12\lambda_A h^2 + \lP p^2 + \tfrac12\lPS s^2 + \mPsq,\\
\mathcal{M}^2_{G^0A} &= \kappa s + \lHP3\, h p,
\end{aligned}
\label{eq:Modd_field}
\end{equation}
with $\lambda_A\equiv\lHP1+\lHP2-\lHP3$. Similarly, the charged sector
contains the Goldstone boson $G^\pm$ and the charged scalar $\phi^\pm$,
with
\begin{equation}
\begin{aligned}
\mathcal{M}^2_{G^+G^-} &= \lH h^2 + \tfrac12\lHP1 p^2 + \tfrac12\lHS s^2 - \mu_H^2,\\
\mathcal{M}^2_{\phi^+\phi^-} &= \tfrac12\lHP1 h^2 + \lP p^2 + \tfrac12\lPS s^2 + \mPsq,\\
\mathcal{M}^2_{G^+\phi^-} &= \kappa s + \tfrac12\left(\lHP2+\lHP3\right) h p .
\end{aligned}
\label{eq:Mch_field}
\end{equation}
As a check, at the electroweak vacuum $(v,0,0)$ these matrices reproduce
the spectrum of Sec.~\ref{subsec:scalar_sector}, with massless Goldstone
bosons.

The gauge bosons acquire masses from both doublets, in line with the
remark above,
\begin{equation}
m_W^2 = \tfrac14 g^2\left(h^2+p^2\right),
\qquad
m_Z^2 = \tfrac14\left(g^2+g'^2\right)\left(h^2+p^2\right),
\label{eq:mWZ}
\end{equation}
while the photon remains massless at zero temperature. Among the SM
fermions we include the top and bottom quarks, with
$m_{t,b}^2=y_{t,b}^2h^2/2$; the lighter fermions have negligible Yukawa
couplings. The Majorana fermions $\psi_k$ are not included. This is a
deliberate approximation, which we justify in
Sec.~\ref{subsec:psi_neglect}.

\subsection{One-loop potential and renormalization}
\label{subsec:cw}

With these masses, the Coleman--Weinberg potential in the
$\overline{\rm MS}$ scheme reads~\cite{Coleman:1973jx}
\begin{equation}
V_{\rm CW} = \frac{1}{64\pi^2}\sum_i (-1)^{F_i}\, n_i\, m_i^4
\left[\ln\frac{m_i^2}{Q^2} - c_i\right],
\label{eq:VCW}
\end{equation}
where the sum runs over all particles, $n_i$ counts their degrees of
freedom, and $F_i=1$ for fermions and $0$ for bosons. The constants $c_i$
equal $3/2$ for scalars and fermions. For the gauge bosons we treat the
transverse and the longitudinal polarizations as separate species, with
$c_i=1/2$ for the two transverse polarizations and $c_i=3/2$ for the
longitudinal one. At zero temperature all three have the same mass, and
together they reproduce the familiar $\overline{\rm MS}$ value $c_i=5/6$
for each polarization of a massive vector boson. The separation becomes
useful at finite temperature, where only the longitudinal modes acquire a
Debye mass (Sec.~\ref{subsec:thermal}). We set the renormalization scale
to $Q=v$. Since $Q$ is an unphysical parameter, the dependence of our
results on it measures the size of the missing higher-order corrections,
and we study it in Sec.~\ref{sec:robustness}.

In the Landau gauge, the Coleman--Weinberg potential contains a technical
difficulty at the electroweak vacuum. There the Goldstone masses vanish,
and the second derivatives of terms of the form $m_G^4\ln m_G^2$ diverge
logarithmically. This infrared problem is an artifact of fixed-order
perturbation theory, and it disappears once the Goldstone contributions
are resummed~\cite{Martin:2014bca,Elias-Miro:2014pca}. In practice we
regulate it in a simple way. For the lighter eigenvalue of the CP-odd and
of the charged mass matrices, we replace $\ln m_G^2$ by $\ln m_h^2$ inside
the logarithm, while keeping the prefactor $m_G^4$. Near the electroweak
vacuum, where the divergence arises, the modified terms are suppressed by
this vanishing prefactor. The regulator therefore removes the divergence
of the derivatives that enter the counterterms below, without shifting
the potential appreciably.

The one-loop correction also has a physical effect that we want to
remove. It shifts the position of the electroweak minimum and the scalar
masses away from their tree-level values, which would spoil the relation
between the parameters of Sec.~\ref{sec:model} and the measured Higgs
mass and electroweak scale. We compensate these shifts with the
counterterm potential
\begin{align}
V_{\rm CT} ={}& -\tfrac12\delta\mu_H^2 h^2 + \tfrac14\delta\lH h^4
\nonumber\\
&+ \tfrac14\delta\lambda_{hp}\, h^2p^2 + \tfrac14\delta\lambda_{hs}\, h^2s^2 .
\label{eq:VCT}
\end{align}
The four coefficients are fixed by four conditions at $(v,0,0)$: the
electroweak minimum stays at $h=v$, and the curvatures of the potential in
the $h$, $p$, and $s$ directions keep their tree-level values. To write the
solution compactly, we denote by $\partial_h V_{\rm CW}$ the first
derivative of $V_{\rm CW}$ with respect to $h$, and by
$\partial_h^2 V_{\rm CW}$, $\partial_p^2 V_{\rm CW}$, and
$\partial_s^2 V_{\rm CW}$ its second derivatives with respect to $h$, $p$,
and $s$, all evaluated at $(v,0,0)$. The four conditions then give
\begin{equation}
\begin{aligned}
\delta\mu_H^2 &= \frac{3}{2v}\,\partial_h V_{\rm CW} - \frac12\,\partial_h^2 V_{\rm CW},\\
\delta\lH &= \frac{1}{2v^3}\,\partial_h V_{\rm CW} - \frac{1}{2v^2}\,\partial_h^2 V_{\rm CW},\\
\delta\lambda_{hp} &= -\frac{2}{v^2}\,\partial_p^2 V_{\rm CW},
\qquad
\delta\lambda_{hs} = -\frac{2}{v^2}\,\partial_s^2 V_{\rm CW}.
\end{aligned}
\label{eq:CT}
\end{equation}

The form of the counterterms deserves a brief comment. The curvature
conditions in the $p$ and $s$ directions could equally be met with
quadratic counterterms proportional to $p^2$ and $s^2$. We use quartic
counterterms proportional to $h^2$ instead, because these vanish at
$h=0$. In this way the counterterms do not alter the potential in the
electroweak-symmetric phases, in which the high-temperature dynamics
takes place. The off-diagonal entries of the CP-even mass matrix and the
masses of $A$ and $\phi^\pm$ are not fixed by these conditions. They
receive small one-loop shifts, which we neglect when we evaluate the
constraints of Sec.~\ref{sec:constraints} at tree level.

\subsection{Thermal corrections and resummation}
\label{subsec:thermal}

We now add the effect of the plasma. At finite temperature, the particles
in the thermal bath contribute the one-loop correction
\begin{equation}
V_T = \frac{T^4}{2\pi^2}\left[\sum_{b} n_b\, J_B\!\left(\frac{m_b^2}{T^2}\right)
- \sum_{f} n_f\, J_F\!\left(\frac{m_f^2}{T^2}\right)\right],
\label{eq:VT}
\end{equation}
where the sums run over bosons and fermions, and
\begin{equation}
J_{B,F}(y^2) = \int_0^\infty dx\, x^2
\ln\!\left[1\mp e^{-\sqrt{x^2+y^2}}\right].
\label{eq:JBF}
\end{equation}
The physics of these functions is easiest to see in the high-temperature
expansion. Their leading field-dependent terms are proportional to
$m^2T^2$, and since the masses grow with the field values, they favor
the symmetric phase at high temperature. For bosons, $J_B$ contains in
addition a term proportional to $-(m^2/T^2)^{3/2}$. For the gauge bosons,
this cubic term is the familiar source of a barrier between the symmetric
and the broken phase. In the present model a barrier can also exist
already at tree level, as discussed in Sec.~\ref{subsec:vacuum_structure},
but the thermal corrections still determine when each phase becomes
favorable.

For the scalars, the one-loop approximation needs to be improved. When a
scalar mass squared is small or negative, the infrared modes of the field
are strongly enhanced in the plasma, and higher-order contributions
become as important as the one-loop term. The standard remedy is to
resum the leading ``daisy'' diagrams, which amounts to adding thermal
masses to the bosonic propagators~\cite{Parwani:1991gq,Arnold:1992rz}. At
leading order in the high-temperature expansion, the thermal masses of
the scalar fields are
\begin{equation}
\begin{aligned}
\Pi_h &= T^2\Big[\tfrac{\lH}{2} + \tfrac{\lHP1}{6} + \tfrac{\lHP2}{12}
+ \tfrac{\lHS}{24}\\
&\qquad\quad + \tfrac{3g^2+g'^2}{16} + \tfrac{y_t^2+y_b^2}{4}\Big],\\
\Pi_p &= T^2\Big[\tfrac{\lP}{2} + \tfrac{\lHP1}{6} + \tfrac{\lHP2}{12}
+ \tfrac{\lPS}{24} + \tfrac{3g^2+g'^2}{16}\Big],\\
\Pi_s &= T^2\Big[\tfrac{\lS}{4} + \tfrac{\lHS}{6} + \tfrac{\lPS}{6}\Big].
\end{aligned}
\label{eq:Pi}
\end{equation}
They are added to the diagonal entries of the three scalar mass matrices:
$\Pi_h$ to the entries of the $H$ components ($h$, $G^0$, $G^\pm$), $\Pi_p$
to those of the $\Phi$ components ($p$, $A$, $\phi^\pm$), and $\Pi_s$ to
the singlet entry.

The gauge bosons are treated in the same spirit. At this order, only
their longitudinal polarizations acquire a Debye mass. Since both
doublets contribute to the screening, the coefficient is $2$ instead of
the SM value $11/6$. The longitudinal $W$ mass becomes $m_W^2+2g^2T^2$,
and the longitudinal $Z$ and photon masses are the eigenvalues of
\begin{equation}
\begin{pmatrix}
\frac14 g^2(h^2+p^2) + 2g^2T^2 & -\frac14 gg'(h^2+p^2)\\
-\frac14 gg'(h^2+p^2) & \frac14 g'^2(h^2+p^2) + 2g'^2T^2
\end{pmatrix}.
\label{eq:Debye}
\end{equation}
The transverse gauge bosons and the fermions receive no thermal masses at
this order.

It remains to specify where in the potential the thermal masses are used.
Several prescriptions exist, which differ precisely in this
respect~\cite{Parwani:1991gq,Arnold:1992rz,Curtin:2016urg}. We insert the
thermally corrected masses into the thermal functions $J_B$ of
Eq.~\eqref{eq:VT}, while $V_{\rm CW}$ is evaluated with the
zero-temperature masses. This choice resums the leading infrared
contributions, including the cubic terms that drive the transition, and
it leaves the zero-temperature renormalization of Sec.~\ref{subsec:cw}
unchanged. The different prescriptions agree up to terms of higher order
in the couplings. When a thermal mass squared is negative, we use the
real part of $J_B$.

\subsection{The Majorana fermions in the effective potential}
\label{subsec:psi_neglect}

We now return to the approximation mentioned in
Sec.~\ref{subsec:masses}: the fermions $\psi_k$ are not included in
$V_{\rm eff}$. This choice has a practical advantage. It allows us to
determine the thermal history from the scalar parameters alone and to
treat the fermion sector separately afterwards, in Sec.~\ref{sec:dm_nu}.

The approximation is justified because the $\psi_k$ couple to the scalars
only through the Yukawa couplings $y$. Their main effect would be a
contribution $\mathrm{Tr}(y^\dagger y)\,T^2/12$ to the thermal mass
$\Pi_p$ of the inert doublet. The size of this contribution depends on how
large the Yukawa couplings are, and the neutrino masses alone do not fix
it. The neutrino mass constrains only the combination $y^T\hat\Lambda y$ of
Eq.~\eqref{eq:Mnu}, so the individual couplings depend on the
Casas--Ibarra angle $z$. For real $z$, the couplings take their natural
size, $|y_{k\alpha}|\sim10^{-5}$, and the thermal-mass term is of order
$10^{-10}\,T^2$. For complex $z$, the couplings grow as $\cosh z_2$ while
the neutrino masses stay unchanged. This growth is stopped only by the
bounds on lepton flavor violation (Sec.~\ref{subsec:nu_lfv}). Even for the
largest couplings allowed in this way, $|y_{k\alpha}|<0.22$, the term stays
below $0.03\,T^2$, and for $99.9\%$ of the allowed configurations in our
sample it is at most about $10^{-3}\,T^2$. This should be compared with the
contribution of the scalar and gauge couplings to $\Pi_p$. Its coefficient
of $T^2$ lies between $0.3$ and $0.9$ for $90\%$ of the parameter points
with a detectable gravitational-wave signal, and above $0.2$ for nearly
all of them. The contribution of $\psi_k$ to the zero-temperature
potential is suppressed in the same way, because the fermion masses depend
on the background fields only through the combination $y\,p$. To a very
good approximation, the thermal history is therefore independent of the
fermion sector.

\subsection{Limitations of the one-loop treatment}
\label{subsec:limitations}

The perturbative effective potential described above is the standard tool
for scanning large parameter spaces, and it is the tool we use. It has,
however, known limitations, which we state here so that our results can
be read with them in mind. Its predictions depend on the renormalization
scale $Q$ and, in general, on the gauge-fixing
parameter~\cite{Patel:2011th}. Both dependences are signs of missing
higher-order corrections. For quantities that depend exponentially on
the potential, such as the bubble-nucleation rate, the resulting
uncertainties can be large~\cite{Croon:2020cgk}. The validity condition of
Eq.~\eqref{eq:cutoff} keeps all couplings perturbative, which limits
these effects but does not remove them. We therefore quantify the
dependence on $Q$ explicitly in Sec.~\ref{sec:robustness}, and we
formulate our main conclusions in terms of quantities that remain stable
under this variation.
\section{Phase transitions and gravitational waves}
\label{sec:pt_gw}

With the effective potential in hand, we can follow the Universe as it
cools and ask how, and when, the electroweak symmetry is broken. This
section explains how we do this, and it defines the quantities that we
use to describe the transitions and their gravitational-wave signals.
We first describe how we determine the sequence of phases through which
the Universe passes, and how we classify the possible outcomes. We then
introduce the parameters that characterize a first-order transition:
its temperature, its strength, and its duration. Finally, we describe the
gravitational-wave spectrum and the criterion for detectability.

\subsection{Thermal histories}
\label{subsec:histories}

At high temperature the thermal masses dominate the potential, and its
minimum lies at the origin of field space, where both the electroweak and
the $\Ztwo$ symmetries are unbroken. As the Universe cools, new minima
appear. The scalar fields may then pass through one or more intermediate
phases before they finally reach the electroweak vacuum. We determine
this sequence with the \texttt{CosmoTransitions}
package~\cite{Wainwright:2011kj}. The code traces every local minimum of
$V_{\rm eff}$ in the field space $(h,p,s)$ as a function of temperature,
from $T=1\TeV$ down to $T=0$, and then identifies the transitions between
these phases. For each transition from a metastable phase to a deeper
one, it determines whether the transition is of first order, with a
barrier between the two minima, or continuous. For first-order
transitions it also computes the nucleation temperature defined in
Sec.~\ref{subsec:nucleation}. The result for each parameter point is a
thermal history: an ordered list of phases, connected by transitions.

To describe these histories, we label each phase by the fields that have
a nonzero expectation value in it. In practice, we regard a field value
as zero if it is smaller than $5\GeV$. Four types of phase occur in our
scan. The symmetric phase $(0,0,0)$ is realized at high temperature. In
the singlet phase $(0,0,s)$ only the singlet is nonzero, so that the
electroweak symmetry is unbroken while $\Ztwo$ is broken. In the mixed
phase $(h,p,s)$ all three fields are nonzero, and both symmetries are
broken. As discussed in Sec.~\ref{subsec:vacuum_structure}, for
$\kappa\neq0$ a phase with $h\neq0$ and $s\neq0$ must also have $p\neq0$,
although $p$ can be small when $\kappa$ is small; the few such phases with
$|p|<5\GeV$ are counted as mixed phases as well. Finally, the electroweak
phase $(h,0,0)$ evolves into the vacuum $(v,0,0)$ at $T=0$.

We write a first-order transition as $\to$ and a continuous one as
$\rightsquigarrow$. The latter also covers cases in which a field turns on
smoothly within a single traced phase. For example,
$(0,0,0)\rightsquigarrow(0,0,s)\to(h,0,0)$ denotes a history in which the
singlet first develops an expectation value continuously, after which a
first-order transition leads to the electroweak phase.

Every history ends in one of three ways. In the first case, the Universe
reaches the electroweak phase through at least one first-order step.
These are the histories of interest for gravitational waves. In the
second case, the Universe remains trapped in a phase other than the
electroweak one. This happens when the electroweak vacuum is the deeper
minimum, as guaranteed by the constraints of Sec.~\ref{sec:constraints},
but the barrier that separates it from the metastable phase is too high
for bubbles to nucleate before $T=0$. Such histories are not viable,
because the Universe would not end up in the vacuum that we observe. In
the third case, the Universe reaches the electroweak phase only through
continuous steps, without a first-order transition, and no
gravitational-wave signal of the type considered here is produced.

Not every first-order transition is relevant for the detectors. Among
the first-order histories, we therefore retain for the further analysis
only those in which the strongest first-order step has a strength
parameter $\alpha>0.01$, with $\alpha$ defined in
Sec.~\ref{subsec:nucleation}. Weaker transitions produce gravitational
waves that are far too faint for the detectors considered here. We
verified this with a sample of 1000 random parameter points that were
analyzed without the $\alpha$ cut (Sec.~\ref{sec:robustness}). For the bubble-wall velocity $v_w=1$ (see Sec.~\ref{subsec:gw_spectrum}), the
smallest value of $\alpha$ among the points with a detectable signal is
$0.027$, well above the cut. For the slower walls with $v_w=0.6$, the same holds for LISA and DECIGO, but
about $20\%$ of the points detectable by BBO have $\alpha<0.01$. Our
numbers of BBO-detectable points for $v_w=0.6$ are therefore lower bounds.

The retained histories share a common feature. In our scan, every one of
them passes through at least one intermediate phase with a nonzero
singlet field before it reaches the electroweak phase. We group them into
three classes: those that pass only through the singlet phase, labeled
``via $(0,0,s)$''; those that pass only through the mixed phase, labeled
``via $(h,p,s)$''; and those that pass through both, labeled ``via
both''.

Since the $\Ztwo$ symmetry is broken in the singlet and mixed phases, one
may ask whether these phases cause cosmological problems. Domain walls
can form between regions with opposite signs of $s$. These walls are
harmless, however. The $\Ztwo$ symmetry is restored at the final
transition into the electroweak phase, and the walls disappear together
with the phase that supports them. Domain walls could even act as
nucleation sites and make the final transition easier to
complete~\cite{Blasi:2022woz}. We do not include this effect, which could
only reduce the number of trapped histories.

\subsection{Nucleation, percolation and transition parameters}
\label{subsec:nucleation}

We now turn to the first-order steps themselves and to the quantities
that describe them. A first-order transition becomes possible below the
critical temperature $T_c$, at which the two minima involved are
degenerate. It does not start at $T_c$, however. The Universe can leave
the metastable phase only by nucleating bubbles of the new phase, and at
$T_c$ the nucleation rate vanishes. At a temperature $T$, the rate per
unit volume is~\cite{Linde:1981zj}
\begin{equation}
\Gamma(T) \simeq T^4\left(\frac{S_3(T)}{2\pi T}\right)^{3/2}
e^{-S_3(T)/T},
\label{eq:Gamma}
\end{equation}
where $S_3$ is the action of the three-dimensional bounce solution that
interpolates between the two phases. We compute $S_3$ with
\texttt{CosmoTransitions}, which finds the bounce along a path in the full
field space $(h,p,s)$. As the temperature drops below $T_c$, the barrier
becomes smaller and $S_3/T$ decreases. Bubbles start to form efficiently
when about one bubble is nucleated per Hubble volume. For transitions at
the electroweak scale this condition corresponds to
\begin{equation}
\frac{S_3(T_n)}{T_n} \simeq 140 ,
\label{eq:Tn}
\end{equation}
and we use Eq.~\eqref{eq:Tn} to define the nucleation temperature $T_n$.
The relative difference $(T_c-T_n)/T_c$ measures the supercooling, that
is, how long the Universe remains in the metastable phase after the new
phase has become energetically favorable.

The gravitational-wave signal depends mainly on two properties of the
transition: how much energy it releases, and how long it lasts. The
released energy is described by the strength parameter $\alpha$.
Following Refs.~\cite{Giese:2020rtr,Caprini:2019egz}, we define it through
the trace of the energy-momentum tensor of the plasma. For each phase we
use the quantity $\vartheta=(\rho-3p)/4$, which
can aslo be written in terms of the effective potential as
\begin{equation}
\vartheta = V_{\rm eff} - \frac{T}{4}\,\frac{\partial V_{\rm eff}}{\partial T},
\qquad
\alpha = \frac{\Delta\vartheta}{\rho_{\rm rad}},
\label{eq:alpha}
\end{equation}
where $\Delta\vartheta$ is the difference of $\vartheta$ between the
metastable and the new phase, evaluated at $T_n$, and
$\rho_{\rm rad}=\pi^2 g_* T_n^4/30$ is the radiation energy density. We use
$g_*=111.75$, which includes the five new scalar degrees of freedom. A
different quantity, the latent heat
$\Delta(V_{\rm eff}-T\,\partial V_{\rm eff}/\partial T)$, is sometimes used
instead. The trace definition of Eq.~\eqref{eq:alpha} gives a smaller
value, and we prefer it because it measures more accurately the energy
that can be converted into bulk motion of the plasma, which is the source
of the gravitational waves.

The duration of the transition is set by how fast the nucleation rate
grows as the temperature decreases. We describe it by the inverse
duration in units of the Hubble rate $H_*$ at the transition,
\begin{equation}
\frac{\beta}{H_*} = T\,\frac{d}{dT}\left(\frac{S_3}{T}\right)\bigg|_{T_n} .
\label{eq:beta}
\end{equation}
We evaluate the derivative numerically from ten values of $S_3/T$ around
$T_n$, with a relative temperature step of at most $0.4\%$. A large
$\beta/H_*$ corresponds to a short transition and, as we shall see, to a
weak gravitational-wave signal.

A thermal history can contain more than one first-order step, and we
must decide which one determines the signal. We use the step with the
largest $\alpha$. In every history that we retain, this step turns out to
be the final transition into the electroweak phase $(h,0,0)$, and all
transition parameters quoted in the following refer to it. For this step
we also record the order parameter $v_n/T_n$, where $v_n$ is the change of
the Higgs field $h$ across the transition at $T_n$.

The nucleation temperature marks the onset of the transition. The
gravitational waves, however, are produced somewhat later, as the bubbles
grow and collide and as the plasma moves in their wake. A more precise
reference point is therefore the percolation
temperature $T_p$~\cite{Ellis:2018mja}. It is defined through the
probability $P_f(T)=e^{-I(T)}$ that a given point is still in the
metastable phase, with
\begin{align}
I(T) = \frac{4\pi v_w^3}{3}\int_T^{T_c} dT'\,
&\frac{\Gamma(T')}{T'^4 H(T')}
\nonumber\\
&\times\left[\int_T^{T'}\frac{dT''}{H(T'')}\right]^3 .
\label{eq:IT}
\end{align}
Here $v_w$ is the bubble-wall velocity, set to $v_w=1$ in this
calculation, and the Hubble rate $H$ includes the vacuum energy
difference between the two phases. Percolation occurs at $I(T_p)=0.34$,
when about $29\%$ of space has been converted to the new phase. We also
check that the transition actually completes, by requiring that the
physical volume of the metastable phase decreases at $T_p$. This
corresponds to $3+T\,dI/dT<0$ at $T=T_p$~\cite{Ellis:2018mja}.

At $T_p$ we can also compute an alternative measure of the duration,
based on the mean bubble separation $R_*=n_b^{-1/3}$. Here $n_b$ is the
number density of bubbles at the end of the transition, which we take to
be the moment when $P_f=0.01$. The corresponding inverse duration is
\begin{equation}
\frac{\beta_R}{H_*} = \frac{(8\pi)^{1/3}\, v_w}{R_*\, H(T_p)} .
\label{eq:betaR}
\end{equation}
For an exponentially growing nucleation rate, $\beta_R$ coincides with
$\beta$ of Eq.~\eqref{eq:beta}. The percolation analysis is
computationally expensive, so we perform it only for the shortlist of
parameter points studied in Sec.~\ref{sec:robustness}, where we compare
its results with those obtained at $T_n$.

Finally, a few parameter points give transition parameters that we
cannot compute reliably. We flag a point as unreliable when its main step
satisfies any of four conditions, and we exclude all flagged points from
our results. The first condition is $\beta/H_*<10$: the
transition is then so slow that a description based on $T_n$ and the
standard gravitational-wave fits is not reliable. The second is
$\beta/H_*>10^5$, which signals a numerical failure of the derivative in
Eq.~\eqref{eq:beta}. The third is $\alpha>1$, which lies outside the range
in which the gravitational-wave fits of Sec.~\ref{subsec:gw_spectrum} were
calibrated. The fourth is $|S_3(T_n)/T_n-140|>5$, which signals that the
search for $T_n$ did not converge. Together, these conditions remove 101
of the 4920 retained histories (see Tab. \ref{tab:dataset}), about $2\%$.\footnote{The numerical
determination of the phases and of the bounce can fail when two minima
are nearly degenerate, which is where strong transitions occur. We
therefore treat a numerical failure of the bounce solver at a given
temperature as the absence of nucleation at that temperature, and we
repeat a failed phase tracing with smaller temperature steps. After these
measures, 1.6\% of all parameter points still fail. These points are not included in any sample,
including the denominators of the fractions quoted below. Since failures
are more frequent near degenerate minima, the quoted fractions of strong
transitions may be slightly underestimated.}

\subsection{Gravitational-wave spectrum}
\label{subsec:gw_spectrum}

Once the parameters of a transition are known, we can compute the
gravitational waves that it produces. A first-order transition sources
gravitational waves in three ways: through the collisions of the bubble
walls, through the sound waves that the expanding bubbles set up in the
plasma, and through the magnetohydrodynamic turbulence that may develop
later~\cite{Caprini:2015zlo,Caprini:2019egz}. Which of these sources
dominates depends on where the released vacuum energy ends up, and we
therefore begin with the energy budget.

The bubble walls are pushed outward by the pressure difference between
the two phases, and they are slowed down by the friction of the plasma.
In the electroweak case, the friction grows with the Lorentz factor of the
walls. The walls therefore reach a terminal velocity and do not accelerate
without bound~\cite{Bodeker:2009qy,Bodeker:2017cim}. As a consequence,
most of the released energy is transferred to the plasma, as heat and as
bulk motion, while the energy stored in the scalar-field gradients of the
walls is negligible. The fraction that goes into bulk motion is the
efficiency factor $\kappa_{\rm sw}(\alpha,v_w)$, for which we use the fits
of Ref.~\cite{Espinosa:2010hh}. The kinetic energy of the plasma, in units
of the total energy density, is then
\begin{equation}
K = \frac{\kappa_{\rm sw}\,\alpha}{1+\alpha} .
\label{eq:K}
\end{equation}

Since the walls carry a negligible share of the energy, we do not include
a separate contribution from bubble collisions, in line with the
recommendations of Refs.~\cite{Caprini:2015zlo,Caprini:2019egz} for walls
with a terminal velocity. It is worth noting why the opposite choice
would be inconsistent. Adding a collision term with the efficiency factor
of Kamionkowski, Kosowsky, and Turner~\cite{Kamionkowski:1993fg} on top of
the sound-wave term, as is sometimes done, counts the same energy twice. That efficiency
factor also describes the fraction of the vacuum energy converted into
bulk motion of the fluid, and for $v_w=1$ it is numerically close to
$\kappa_{\rm sw}$. The sum of the two then exceeds unity for
$\alpha\gtrsim0.9$, which is impossible for two fractions of the same
energy.

The bulk motion of the plasma takes the form of sound waves. These are
long-lived, and they give the dominant signal~\cite{Hindmarsh:2013xza}.
We use the spectrum of Ref.~\cite{Caprini:2015zlo},
\begin{align}
h^2\Omega_{\rm sw}(f) ={}& 2.65\times10^{-6}
\left(\frac{H_*}{\beta}\right) K^2
\left(\frac{100}{g_*}\right)^{1/3}
\nonumber\\
&\times v_w\, \Upsilon\, S_{\rm sw}\!\left(\frac{f}{f_{\rm sw}}\right),
\label{eq:Omsw}
\end{align}
with the spectral shape and the peak frequency
\begin{align}
S_{\rm sw}(x) &= x^3\left(\frac{7}{4+3x^2}\right)^{7/2},
\label{eq:Ssw}\\
f_{\rm sw} &= \frac{1.9\times10^{-5}\,{\rm Hz}}{v_w}
\left(\frac{\beta}{H_*}\right)\left(\frac{T_n}{100\GeV}\right)
\left(\frac{g_*}{100}\right)^{1/6} .
\label{eq:fsw}
\end{align}
The amplitude grows with the kinetic energy $K$ and with the duration
$H_*/\beta$ of the transition, while the peak frequency grows with
$\beta/H_*$ and with the temperature. Strong and slow transitions at low
temperature therefore give loud signals at low frequency.

The original fit assumes that the sound waves last for a Hubble time.
In practice they decay once nonlinearities develop, after a time
$\tau_{\rm sw}\simeq R_*/\bar U_f$. Here $\bar U_f=\sqrt{3K/4}$ is the
root-mean-square fluid velocity, and $R_*$ is the mean bubble separation,
which we estimate as $R_*H_*=(8\pi)^{1/3}\max(v_w,c_s)/(\beta/H_*)$ with
$c_s=1/\sqrt3$. We account for the finite lifetime with the suppression
factor~\cite{Guo:2020grp}
\begin{equation}
\Upsilon = 1-\frac{1}{\sqrt{1+2\tau_{\rm sw}H_*}} .
\label{eq:Upsilon}
\end{equation}
This factor approaches unity for long-lived sound waves, and it reduces
the signal by a factor $\tau_{\rm sw}H_*$ when this quantity is small.

A small fraction $\epsilon$ of the bulk motion is expected to become
turbulent, and this turbulence adds a second, weaker contribution.
Following Refs.~\cite{Caprini:2009yp,Caprini:2015zlo}, we take
$\epsilon=0.05$ and
\begin{align}
h^2\Omega_{\rm turb}(f) ={}& 3.35\times10^{-4}
\left(\frac{H_*}{\beta}\right) (\epsilon K)^{3/2}
\left(\frac{100}{g_*}\right)^{1/3}
\nonumber\\
&\times v_w\, S_{\rm turb}\!\left(\frac{f}{f_{\rm turb}}\right),
\label{eq:Omturb}
\end{align}
with
\begin{equation}
S_{\rm turb}(x) = \frac{x^3}{(1+x)^{11/3}\,(1+8\pi f/h_*)} .
\label{eq:Sturb}
\end{equation}
The peak frequency $f_{\rm turb}$ is given by Eq.~\eqref{eq:fsw} with
$1.9\times10^{-5}$ replaced by $2.7\times10^{-5}$, and
$h_*=16.5\times10^{-6}\,{\rm Hz}\,(T_n/100\GeV)(g_*/100)^{1/6}$ is the
Hubble rate at the transition, redshifted to today. The total signal is
$h^2\Omega_{\rm GW}=h^2\Omega_{\rm sw}+h^2\Omega_{\rm turb}$. In practice,
turbulence is only a small correction. Among the parameter points with a
detectable signal, it contributes about $1\%$ of the signal-to-noise ratio
for DECIGO and BBO, and less for LISA, and it never dominates.

All the spectra above depend on the bubble-wall velocity $v_w$, which is
not determined by our analysis. A reliable determination of $v_w$
requires solving the coupled equations for the scalar fields and the
out-of-equilibrium plasma particles, which is beyond the scope of this
work. We therefore treat $v_w$ as a parameter. Our main results use
$v_w=1$, which describes fast walls and is a common reference choice. To
show how the conclusions change for slower walls, we also give results
for $v_w=0.6$, just above the speed of sound (Table~\ref{tab:vw} in
Sec.~\ref{sec:results}). Subsonic walls, which are favored for
electroweak baryogenesis, are not considered here.

\subsection{Detectability}
\label{subsec:snr}

The last step is to decide whether a predicted signal can be observed.
For this purpose we compare the spectrum with the noise of a given
detector. We express the noise as an equivalent energy density,
$h^2\Omega_{\rm n}(f)=2\pi^2 f^3 S_n(f)/(3H_{100}^2)$, where $S_n(f)$ is
the strain noise power spectral density and
$H_{100}=100\,{\rm km\,s^{-1}\,Mpc^{-1}}$. The signal-to-noise ratio (SNR)
accumulated during an observation time $T_{\rm obs}$ is
then~\cite{Caprini:2015zlo}
\begin{equation}
{\rm SNR} = \sqrt{T_{\rm obs}\int df
\left[\frac{h^2\Omega_{\rm GW}(f)}{h^2\Omega_{\rm n}(f)}\right]^2} .
\label{eq:SNR}
\end{equation}
This expression collects the signal over the whole frequency band of the
detector. A broad spectrum that lies somewhat below the noise curve at
every frequency can therefore still be detected.

We consider three planned space-based interferometers, which together
cover the frequency range in which an electroweak-scale transition
produces its signal. For LISA we use the sky-averaged sensitivity of
Ref.~\cite{Robson:2018ifk}, without the confusion noise from galactic
binaries, and an observation time of 3 years. For DECIGO and BBO we use
the noise curves of Ref.~\cite{Yagi:2011wg} and an observation time of
4 years. We call a signal detectable if ${\rm SNR}>10$.

In the figures, we represent the detector sensitivities by
power-law-integrated curves~\cite{Thrane:2013oya}. These curves have a
simple meaning: a power-law spectrum that just touches such a curve gives
${\rm SNR}=10$. They serve only to visualize the signals, however.
Detectability is always decided by Eq.~\eqref{eq:SNR}.

For the spectra that we find, BBO is the most sensitive of the three
detectors, followed by DECIGO and then LISA. This ordering holds point by
point. In our data set, every signal that is detectable by LISA is also
detectable by DECIGO, and every signal that is detectable by DECIGO is
also detectable by BBO. The three sets of detectable points are therefore
nested, and in the following we can characterize each point by the least
sensitive detector that would observe it.

\section{Numerical strategy}
\label{sec:numerics}

We now have all the ingredients to analyze a single parameter point: the
constraints of Sec.~\ref{sec:constraints}, the effective potential of
Sec.~\ref{sec:veff}, and the description of the transition and its
gravitational-wave signal in Sec.~\ref{sec:pt_gw}. The remaining question
is how to explore the nine-dimensional parameter space. This is not
straightforward. The thermal history depends on the scalar parameters in
a complicated way, the analysis of each point is computationally
expensive, and, as we shall see, points with a detectable signal are
rare. In this section we describe how we deal with these difficulties. We
first define the region of parameter space that we scan. We then describe
the random scans that provide our unbiased statistics, and finally the
targeted sampling, based on active learning, that we use to map the rare
detectable region in more detail.

\subsection{Parameter space}
\label{subsec:ranges}

As explained in Sec.~\ref{subsec:scalar_sector}, once $\lH$ and $\mu_H^2$
are fixed by the Higgs mass and the electroweak scale, and $\lHP3=\lHP2$
is imposed, the scalar sector depends on the nine parameters of
Eq.~\eqref{eq:params}. We draw them independently from uniform
distributions within the ranges listed in Table~\ref{tab:ranges}. The
fermion sector does not enter at this stage, because it does not affect
the thermal history (Sec.~\ref{subsec:psi_neglect}).

We use three scan regions, each with its own purpose. The first, labeled
``pert'', is our reference region. Its ranges for the quartic couplings
were chosen after a preliminary exploration, such that they cover the
region in which the validity condition $\Lcut\ge10\TeV$ of
Eq.~\eqref{eq:cutoff} can be satisfied. In practice, this condition
removes most of the box, and the accepted points occupy a smaller region
inside it. For example, the largest accepted values are $\lP\simeq1.6$,
$\lS\simeq2.0$, $\lHP2\simeq2.5$, and $\lHS\simeq4.6$, all well below the
upper limits of the box. The lower limits $\lP,\lS\ge0$ follow from the
requirement that the potential be bounded from below.

The other parameters behave in a similar way. The accepted values of the
singlet mass parameter satisfy $\mSsq\gtrsim-2.9\times10^4\GeV^2$, well
inside the box, because a deeper singlet minimum would violate the
global-minimum condition of Sec.~\ref{subsec:theory}. For $\kappa$, the
density of points with a first-order transition falls by more than an
order of magnitude towards $|\kappa|=500\GeV$. The only quartic coupling
for which accepted points reach the boundary of the box with an
appreciable density is $\lPS$, whose range $[-3,3]$ therefore truncates
the allowed region. All fractions quoted in this work refer to the
scanned region and are subject to this qualification.

The second region, labeled ``singlet'', differs from the first only by
the restriction $\mSsq<0$. As we show in Sec.~\ref{subsec:random}, almost
all first-order transitions in the reference region have $\mSsq<0$. In
this case the singlet direction is destabilized at the origin of field
space, and the tree-level barrier of Sec.~\ref{subsec:vacuum_structure}
can form. We use this region to generate the candidates for the targeted
sampling. The third region, labeled ``heavy'', also requires $\mSsq<0$,
but it extends the inert-doublet mass parameter to
$5\times10^4\GeV^2\le\mPsq\le2\times10^5\GeV^2$. It tests whether the
results depend on the upper limit of $\mPsq$ in the first two regions,
near which the accepted points still have an appreciable density. In this
region the coupling $\lHP1$ also reaches the upper end of its range,
since a heavier charged scalar affects the diphoton rate less.

\begin{table}[t]
\caption{\label{tab:ranges}Ranges of the scanned parameters. All
parameters are drawn from uniform distributions. The region ``singlet''
restricts the reference region ``pert'' to $\mSsq<0$, and the region
``heavy'' extends it to larger $\mPsq$. The trilinear coupling $\kappa$ is
given in GeV and the mass parameters in units of $10^4\GeV^2$.}
\begin{ruledtabular}
\begin{tabular}{lccc}
Parameter & pert & singlet & heavy \\
\hline
$\lP$          & $[0,2]$      & $[0,2]$      & $[0,2]$ \\
$\lS$          & $[0,2.5]$    & $[0,2.5]$    & $[0,2.5]$ \\
$\lPS$         & $[-3,3]$     & $[-3,3]$     & $[-3,3]$ \\
$\lHP1$        & $[-1.5,1]$   & $[-1.5,1]$   & $[-1.5,1]$ \\
$\lHP2=\lHP3$  & $[-1,3]$     & $[-1,3]$     & $[-1,3]$ \\
$\lHS$         & $[-1,6]$     & $[-1,6]$     & $[-1,6]$ \\
$\kappa$       & $[-500,500]$ & $[-500,500]$ & $[-500,500]$ \\
$\mPsq$        & $[0,5]$      & $[0,5]$      & $[5,20]$ \\
$\mSsq$        & $[-5,5]$     & $[-5,0]$     & $[-5,0]$ \\
\end{tabular}
\end{ruledtabular}
\end{table}

\subsection{Random scans}
\label{subsec:random}

All our statistical statements are based on random scans, in which
parameter points are drawn uniformly from the regions of
Table~\ref{tab:ranges}. We performed three independent scans in the
reference region ``pert'' and one in the region ``heavy''. Each drawn
point is first tested against the constraints of
Sec.~\ref{sec:constraints}, and every point that passes is analyzed with
\texttt{CosmoTransitions} as described in Sec.~\ref{sec:pt_gw}. We remove
the points for which the numerical analysis fails, as well as the points flagged by the quality conditions of
Sec.~\ref{subsec:nucleation}. The remaining points form our unbiased
samples: 68\,768 points in the reference region and 8\,525 points in the
heavy region. Their composition is given in the first two rows of
Table~\ref{tab:dataset}.

The random scans already reveal the two features that shape the rest of
our strategy. The first is that strong transitions are rare. In the
reference region, only $1.14\%$ of the points lead to a first-order
history with $\alpha>0.01$ that ends in the electroweak vacuum, and only
$0.23\%$ give a signal detectable by DECIGO. The second is that these
transitions are concentrated in one part of the parameter space: $94\%$
of the first-order histories, and all but 4 of the 160 DECIGO-detectable
points, have $\mSsq<0$. Restricted to $\mSsq<0$, the fraction of
first-order histories rises to about $6\%$. We explain this observation
in Sec.~\ref{sec:results}. Here it serves as the motivation for the
targeted sampling described next.

\subsection{Targeted sampling with active learning}
\label{subsec:active_learning}

The low rate of detectable points makes a purely random scan inefficient.
The analysis of a single point with \texttt{CosmoTransitions} takes
between a few seconds and several minutes. Even within the region
$\mSsq<0$, obtaining a few hundred points detectable by LISA from random
sampling alone would therefore require a large computational time. The constraints of Sec.~\ref{sec:constraints}, in contrast, can
be evaluated in a fraction of a second. This difference suggests a simple
idea. Before a point is passed to the expensive analysis, we can predict
how likely it is to give a strong transition, using what we have learned
from the points analyzed so far, and we can then spend the expensive
analysis preferentially on the most promising points. This is the idea
of active learning, which has been applied before to map the allowed
regions of high-dimensional models~\cite{Caron:2019xkx}. It is important to note what the method does and
does not do. It only decides which points are analyzed. Every selected
point is analyzed in exactly the same way as a random point, so the
physics results for a given point do not depend on how the point was
chosen.

The tool that makes the prediction is a classifier. For our purposes, a
classifier is a function of the scan parameters that returns, for each
parameter point, an estimate of the probability that the point has a
given property, for example, a signal detectable by DECIGO. It is
constructed, or ``trained'', from a set of points for which the answer is
already known. We use gradient-boosted decision trees, as implemented in
\texttt{scikit-learn}~\cite{Pedregosa:2011ork}. A decision tree divides
the parameter space into boxes by a sequence of simple cuts, and assigns a probability to each box.
Gradient boosting combines many small trees, each of which corrects the
errors of the previous ones, into one flexible estimate.\footnote{We use the \texttt{HistGradientBoostingClassifier}
with a learning rate of $0.05$, at least 40 points per leaf, an $L_2$
regularization strength of $1$, and at most 500 boosting iterations. The
number of iterations is fixed by early stopping: $15\%$ of the training
points are held out, and the training stops when the performance on them
has not improved for 30 iterations.} The inputs of the classifiers are
the nine scan parameters of Eq.~\eqref{eq:params} together with the two
diagonal entries $a$ and $b$ of the CP-even mass matrix,
Eq.~\eqref{eq:abc}. These two combinations of parameters are not new
information, but providing them directly makes it easier for the trees to
learn the role of the physical masses.

We applied the targeted sampling in four rounds. Each round consists of
three steps, which we now describe in turn.

The first step is to train the classifiers. The training set consists of
all points analyzed so far: in the first round only the random scans of
the reference region, and in each later round also the points of all
previous rounds. Points for which the numerical analysis failed are not used. In the first three rounds we train three separate classifiers. They
predict, respectively, whether a point gives a first-order history with
$\alpha>0.01$ that ends in the electroweak vacuum, a signal detectable by
DECIGO, or a signal detectable by LISA, all for $v_w=1$. The first of these targets is far more common than
the other two, and it keeps the selection from concentrating too narrowly
around the few detectable points known in the early rounds. In the fourth
round we replace them by a single classifier that predicts whether a
point is detectable by at least one of the three detectors. Since the
detectable sets are nested (Sec.~\ref{subsec:snr}), this target contains
all the information of the separate ones. To keep the emphasis on the
strongest signals, we give the detectable points a weight of 3, 2, or 1
according to whether the least sensitive detector that observes them is
LISA, DECIGO, or BBO. The non-detectable points receive a common weight,
chosen such that both classes carry the same total weight. With these
weights, the output of the classifier is a score that ranks the
candidates, rather than a calibrated probability. We check the
quality of each classifier by five-fold cross-validation. The training
set is divided into five parts, each part is predicted by a classifier
trained on the other four, and the predictions are compared with the
known outcomes. As a measure we use the area under the receiver operating
characteristic curve (AUC). It is the probability that a randomly chosen
point with the property is assigned a higher score than a randomly chosen
point without it, so that $0.5$ corresponds to guessing and $1$ to a
perfect ranking. For all our classifiers the AUC lies between 0.92 and
0.98. Since the training set is itself enriched by the earlier
selections, this number is only a rough guide. The more direct measure of
performance is the fraction of selected points that turn out to have the
desired property, which we discuss below.

The second step is to generate candidates. We draw points at random from
the region ``singlet'' and keep those that pass all constraints of
Sec.~\ref{sec:constraints}, including the validity condition
$\Lcut\ge10\TeV$. Since these checks are cheap, we can afford large pools:
between $1.7\times10^4$ and $2.9\times10^4$ candidates per round, several
times more than the number of points that will be analyzed.

The third step is to select the points to be analyzed. Eighty percent of
a round consists of the candidates that the classifiers rank highest. In
rounds 1--3, this part is shared among the three classifiers, with $35\%$
of it for LISA, $45\%$ for DECIGO, and $20\%$ for first-order histories.
Each classifier ranks the candidates by its own predicted probability.
We fill the shares one after the other, in the order listed, each from
the candidates that have not yet been chosen. The shares are filled
separately because the three targets have very different rates, so that
the probabilities of different classifiers cannot be compared directly. In round 4 the whole part is chosen by the single
classifier. The remaining $20\%$ of the round, the ``explore'' points, are
drawn at random from the candidates that were not selected. They monitor
the performance of the classifiers, as we discuss below. The four rounds
contain 5000, 3000, 3000, and 4000 points. For example, the first round
consists of 1400 points chosen by the LISA classifier, 1800 by the DECIGO
classifier, 800 by the first-order classifier, and 1000 explore points.
The selected points are then analyzed with \texttt{CosmoTransitions}, and
the results enter the training set of the next round. As for the random scans, points for which the analysis fails
or that are flagged by the conditions of Sec.~\ref{subsec:nucleation} are
removed. The numbers in Table~\ref{tab:dataset} are therefore slightly
smaller than these round sizes; for the first round, for example, 4777 of
the 5000 points remain.

\begin{table}[t]
\caption{\label{tab:dataset}Composition of the data set. For each sample,
we give the number of analyzed points after numerical failures and flagged
points are removed, the number of first-order histories with
$\alpha>0.01$ that end in the electroweak vacuum (FO), and the number of
points detectable by BBO, DECIGO, and LISA for $v_w=1$. In each
targeted-sampling round, ``sel.'' denotes the points chosen by the
classifiers and ``expl.'' the explore points. Probabilities
are computed from the first two rows only.}
\begin{ruledtabular}
\begin{tabular}{lrrrrr}
Sample & Points & FO & BBO & DECIGO & LISA \\
\hline
Random, pert      & 68\,768 & 787 & 316 & 160 & 52 \\
Random, heavy     &  8\,525 & 573 & 206 & 102 & 35 \\
\hline
Round 1, sel.     &  3\,799 & 890 & 334 & 198 & 73 \\
Round 1, expl.    &     978 &  53 &  16 &  10 &  4 \\
Round 2, sel.     &  2\,293 & 611 & 252 & 150 & 56 \\
Round 2, expl.    &     585 &  19 &  10 &   4 &  1 \\
Round 3, sel.     &  2\,290 & 847 & 354 & 197 & 70 \\
Round 3, expl.    &     583 &  25 &  10 &   9 &  5 \\
Round 4, sel.     &  3\,044 & 993 & 419 & 254 & 103 \\
Round 4, expl.    &     777 &  21 &   8 &   3 &  1 \\
\hline
Total             & 91\,642 & 4\,819 & 1\,925 & 1\,087 & 400 \\
\end{tabular}
\end{ruledtabular}
\end{table}

The outcome of the four rounds is summarized in Table~\ref{tab:dataset}.
Among the selected points, the fraction detectable by DECIGO grows from
$5.2\%$ in the first round to $8.6\%$ in the third, and it stays at
$8.3\%$ in the fourth. For LISA it grows from $1.9\%$ to $3.1\%$ and then
$3.4\%$. In the random samples with $\mSsq<0$, the corresponding fractions
are $1.25\%$ and $0.42\%$. Within the region $\mSsq<0$, the targeted sampling is
therefore more efficient than random sampling by a factor of about $6.6$
for DECIGO and $8.1$ for LISA. Compared with random sampling in
the full reference region, the gain is a factor of about 35--45.

We stopped after the fourth round for two reasons. First, the efficiency
no longer improved. Second, the new detectable points of the fourth round
lie in the same region of parameter space as the earlier ones. For each
scan parameter, at most $3\%$ of the new LISA-detectable points, and at
most $1.2\%$ of the new DECIGO-detectable points, fall outside the range
spanned by the earlier detectable points. Their distances to the nearest
earlier point are also comparable to the typical spacing among the
earlier points. The fourth round thus filled in the known region rather
than finding a new one.

A natural concern is that the classifiers, which only learn from points
analyzed before, might overlook part of the detectable region. The random
scans allow us to check this, because they are independent of the
classifiers. The detectable points found in the random scans of the
reference region lie within the region mapped by the targeted sampling.
Their distances to the nearest mapped point are comparable to the typical
spacing among the mapped points, and for each scan parameter at most
$2.5\%$ of them fall outside the range spanned by the mapped points. The
only systematic exception is a small number of detectable points with
$\mSsq>0$ (13 for BBO, 4 for DECIGO, and none for LISA). These lie outside
the region ``singlet'' and are therefore not covered by the targeted
sampling by construction.

The explore points deserve a final remark, because they are easily
mistaken for a random sample. They are drawn from the candidates that
remain after the most promising ones have been selected, so they are
depleted in strong transitions. Their low success rates in
Table~\ref{tab:dataset} reflect this depletion, and they confirm that the
classifiers indeed separate promising from unpromising candidates. For
the same reason, the explore points cannot be used to estimate how often
a detectable signal occurs.

We therefore use the two kinds of samples for different purposes. All probabilities quoted in this paper, that is, the chance that a parameter point drawn from the scanned region gives a first-order transition or a detectable signal, are computed from the random scans of the regions ``pert'' and ``heavy'' only. The points from
the targeted sampling, including the explore points, are used to map the
detectable region in more detail. They enter the figures that show the
distribution of detectable points in parameter space, the choice of
benchmark points, and the analysis of dark matter, neutrino masses, and
lepton flavor violation in Sec.~\ref{sec:dm_nu}, which is carried out for
every detectable point. The caption of each figure states which sample it
shows.

\section{Thermal histories and gravitational-wave signals}
\label{sec:results}

We now turn to the results of the scans described in
Sec.~\ref{sec:numerics}. Our discussion follows the logic of the
transition itself. We first ask which thermal histories the Universe can
follow in this model, and which of them produce a strong first-order
transition. We then identify the single quantity that decides, to a large
extent, whether such a transition occurs and whether it completes.
Finally, we describe the resulting transition parameters and
gravitational-wave signals, and we show that the inert doublet plays
almost no role in them.

\subsection{Thermal histories}
\label{subsec:res_histories}

The most important qualitative result concerns the simplest possible
history, in which the Universe moves in a single step from the symmetric
phase $(0,0,0)$ directly to the electroweak phase $(h,0,0)$. Such one-step
transitions do occur in our scans, but in the region where the model
remains perturbative up to $10\TeV$ they are always weak. We see this
most clearly in the population sample of Sec.~\ref{sec:robustness}, a set
of 1000 points with $\mSsq<0$ that we analyzed without the cut on
$\alpha$ and at three renormalization scales. All of its one-step
transitions have $\alpha<0.006$, at each of the three scales, and their
signals lie orders of magnitude below the sensitivity of the detectors.

It follows that none of the 4819 first-order histories with $\alpha>0.01$
is a one-step transition. Every one of them first passes through an
intermediate phase in which the singlet has a nonzero expectation value.
In 3347 histories this is the singlet phase $(0,0,s)$, in 1023 it is the
mixed phase $(h,p,s)$, and in the remaining 449 the Universe passes
through both. A typical history of the first class is
$(0,0,0)\rightsquigarrow(0,0,s)\to(h,0,0)$. As the temperature drops, the
singlet first develops an expectation value continuously, and only later
do the fields tunnel to the electroweak phase. About one third of the
histories contain more than one first-order step. As stated in
Sec.~\ref{subsec:nucleation}, however, the strongest step is always the
final transition into $(h,0,0)$, and it is this step that we characterize
in the following.

The reason for this pattern lies in the tree-level vacuum structure
discussed in Sec.~\ref{subsec:vacuum_structure}. When $\mSsq<0$, the
singlet direction is unstable at the origin, and the minimum $(0,0,w)$
exists already at tree level. Whenever $(0,0,w)$ and $(v,0,0)$ are both
local minima, they must be separated by a barrier, and this barrier is a
property of the tree-level potential. It arises from the portal term
$\tfrac14\lHS h^2s^2$, which raises the potential whenever both fields
are nonzero, and both minima can coexist only for
$\lHS>2\sqrt{\lH\lS}$. Adding the leading thermal masses, which are
quadratic in the fields, shifts the two minima but does not remove the
barrier between them. A first-order transition between them therefore
does not rely on the small cubic terms generated by thermal loops, and it
can be strong for moderate values of the couplings. The one-step
transition from $(0,0,0)$ to $(h,0,0)$ has no such tree-level barrier.
It can become strongly first order only through loop effects, and these
require large portal couplings, $\lHS\sim10$. As discussed in
Sec.~\ref{subsec:theory}, such couplings become nonperturbative below
about $1\TeV$, and they are removed by the requirement $\Lcut\ge10\TeV$.

\begin{figure}[t]
\includegraphics[width=\columnwidth]{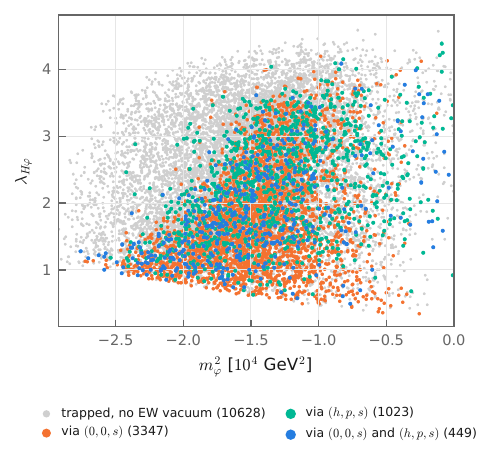}
\caption{\label{fig:histories}Thermal histories in the plane of the
singlet parameters $\mSsq$ and $\lHS$. Colored points are first-order
histories that end in the electroweak vacuum, classified by the
intermediate phase: the singlet phase $(0,0,s)$ (orange), the mixed phase
$(h,p,s)$ (green), or both (blue). Gray points are trapped in a phase
other than the electroweak one. The figure shows all analyzed points,
from both the random scans and the targeted sampling, so the density of
points does not reflect the prior. Points with $\mSsq>0$, about $1\%$ of
the first-order histories, lie outside the plotted range.}
\end{figure}

Figure~\ref{fig:histories} shows where the different histories occur in
the plane of the singlet mass parameter $\mSsq$ and the portal coupling
$\lHS$. Almost all first-order histories lie at $\mSsq<0$. The few histories with $\mSsq>0$ all pass through the mixed
phase. The populated region has a clear structure. It is bounded from below by
the stability condition of the electroweak vacuum along the singlet
direction, $\mSsq+\tfrac12\lHS v^2>0$. Histories through the singlet phase
dominate at small and moderate values of $\lHS$. Histories through the
mixed phase require larger values of the trilinear coupling: for them the
median of $|\kappa|$ is about $240\GeV$, compared with about $80\GeV$ for
histories through the singlet phase only. This is expected, because it is
the term $\kappa\,hps$ that drives $p$ and $s$ away from zero once $h$
becomes nonzero. The trapped points, shown in gray, occupy the region of
more negative $\mSsq$ and larger $\lHS$. There the singlet vacuum is
deeper, and the portal coupling raises the barrier between the two minima,
so that bubbles of the electroweak phase never nucleate.

The first-order histories therefore lie in a band. On one side it is
limited by vacuum stability, and on the other by the region in which the
Universe remains trapped. In the next subsection we show that the
position of a point within this band is controlled, to a large extent, by
a single quantity, the vacuum-depth ratio $r$ of Eq.~\eqref{eq:r}.

\subsection{The vacuum-depth window}
\label{subsec:res_window}

The pattern of Fig.~\ref{fig:histories} suggests that the outcome of the
thermal history is governed by how deep the singlet vacuum is compared
with the electroweak one. We quantify this with the vacuum-depth ratio
$r=m_\varphi^4/(\lS\lH v^4)$ of Eq.~\eqref{eq:r}. It is a tree-level
quantity, computed directly from the Lagrangian parameters. For every
point with $\mSsq<0$ that satisfies the global-minimum condition, it lies
between 0 and 1. Small values of $r$ correspond to a shallow singlet
vacuum, and values close to 1 to two nearly degenerate vacua.

\begin{figure}[t]
\includegraphics[width=\columnwidth]{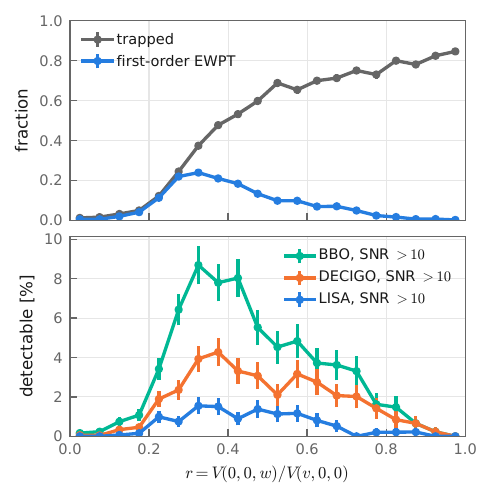}
\caption{\label{fig:window}Outcome of the thermal history as a function
of the tree-level vacuum-depth ratio $r$ of Eq.~\eqref{eq:r}. Upper panel:
fractions of points with a first-order transition into the electroweak
vacuum and of points that remain trapped. Lower panel: percentage of
points with a signal detectable by BBO, DECIGO, and LISA for $v_w=1$. The
sample consists of the 20\,705 points with $\mSsq<0$ from the random scans
of the regions ``pert'' and ``heavy''; the targeted sampling, including
the explore points, is not included. The bins have width $0.05$, and the
error bars show the binomial statistical uncertainty.}
\end{figure}

Figure~\ref{fig:window} shows how the outcome of the thermal history
depends on $r$. It is based on the random scans with $\mSsq<0$ only.
Since these samples are unbiased, the fractions shown can be read as
probabilities for a parameter point drawn uniformly from the scanned
region.

The upper panel shows the fractions of first-order and trapped histories,
and it reveals a clear window. For $r<0.15$, at most about $2\%$ of the
points give a first-order transition, and nearly all points reach the
electroweak vacuum. The first-order fraction then rises
steeply, reaches a maximum of about $24\%$ at $r\simeq0.3$--$0.35$, and
falls again, to below $1\%$ for $r>0.85$. The fraction of trapped
histories, in contrast, grows steadily with $r$, from about $1\%$ at small
$r$ to about $85\%$ for nearly degenerate vacua. Up to $r\simeq0.3$, the
first-order and trapped fractions rise together and are nearly equal.
Beyond this point the two separate, and trapping becomes the dominant
outcome.

This behavior has a simple physical interpretation. When the singlet
vacuum is shallow (small $r$), the electroweak phase becomes favorable
soon after the singlet phase forms. The large difference in free energy
then lets the transition proceed quickly and weakly, or even
continuously. As $r$ grows, the two minima approach degeneracy. The
electroweak phase then becomes favorable only at lower temperatures, the
Universe supercools in the singlet phase, and the energy released in the
transition grows. If the vacua are too close in depth, however, the
tunneling rate never becomes large enough. In that case $S_3/T$ remains
above the nucleation threshold down to $T=0$, and the Universe is
trapped. Strong transitions therefore occur only in an intermediate range
of $r$, where the singlet vacuum is deep enough to delay the transition
but not so deep that it prevents it.

The lower panel shows that the detectable signals follow the same window.
The fraction of points detectable by BBO peaks at about $8.7\%$ for
$r\simeq0.3$--$0.35$. The fraction detectable by DECIGO peaks at about
$4.3\%$ for $r\simeq0.35$--$0.4$, and that detectable by LISA at about
$1.5\%$ in the same range. The same picture holds for the larger set of
detectable points that includes the targeted sampling: of all
DECIGO-detectable points, $90\%$ lie in the range $0.20<r<0.71$, with a
median of $0.41$.

The detectable fractions fall more slowly with $r$ than the first-order
fraction. The reason is that the transitions which still complete at
large $r$ are stronger. Among the first-order histories of the random
scans, the median of $\alpha$ is about $0.02$ for $r<0.5$, $0.04$ for
$0.6<r<0.8$, and $0.08$ for $r>0.8$. Over the same range, the median
nucleation temperature decreases from about $90$ to $50\GeV$, as expected
from the stronger supercooling.

The ratio $r$ thus decides, with a single number, whether a strong
transition occurs and whether it completes. No individual Lagrangian
parameter plays a comparable role. The strength of the transitions that do
occur depends on $r$ more weakly. Among the first-order histories of the random scans with $\mSsq<0$, the rank correlation of $\alpha$ with $r$ is $0.28$, while its correlation with any single parameter of Eq.~\eqref{eq:params} is at most $0.17$ in magnitude. The largest of these values belongs to $\mSsq$, which itself
enters $r$. At fixed $r$, the remaining spread in $\alpha$ reflects the
other couplings, which shape the path between the two minima.

\subsection{Transition parameters and the gravitational-wave signal}
\label{subsec:res_gw}

\begin{figure}[t]
\includegraphics[width=\columnwidth]{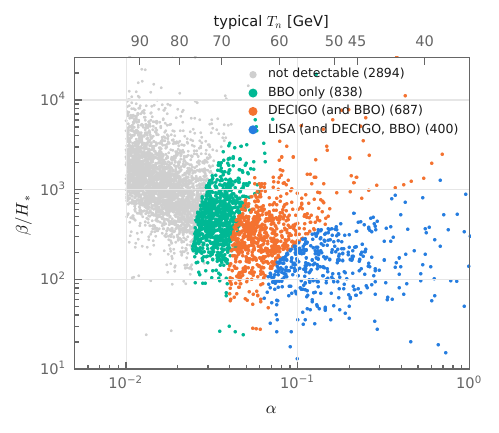}
\caption{\label{fig:alpha_beta}Strength $\alpha$ and inverse duration
$\beta/H_*$ of the first-order transitions, colored according to the least
sensitive detector that observes the signal with ${\rm SNR}>10$ for
$v_w=1$. The upper axis gives the typical nucleation temperature at a
given $\alpha$ (running median). All 4819 first-order histories are shown,
from both the random scans and the targeted sampling.}
\end{figure}

Having seen where strong transitions occur, we now look at their
properties and at the gravitational-wave signals they produce.
Figure~\ref{fig:alpha_beta} shows the strength $\alpha$ and the inverse
duration $\beta/H_*$ of all first-order transitions. Each point is colored
according to the least sensitive detector that observes it. Since the
detectable sets are nested (Sec.~\ref{subsec:snr}), a point labeled LISA
is also detectable by DECIGO and BBO, and a point labeled DECIGO is also
detectable by BBO.

The first lesson of the figure is that detectability is determined mainly
by $\alpha$. The boundaries between the colored regions are steep in
$\alpha$, even though $\beta/H_*$ varies by two orders of magnitude at
fixed $\alpha$. Among the first-order transitions, about $95\%$ of those
with $0.03<\alpha<0.05$ are detectable by BBO, about $95\%$ of those with
$0.05<\alpha<0.08$ by DECIGO, and about $80\%$ of those with $\alpha>0.1$
by LISA.

The strength of the transition is in turn tightly linked to the
nucleation temperature, which is indicated on the upper axis of the
figure. The rank correlation between $\alpha$ and $T_n$ is $-0.86$. The
physical reason is supercooling. In a strong transition the Universe
cools further before the transition takes place, so that the released
vacuum energy is larger compared with the energy density of the
radiation. This is the same mechanism that drives the increase of
$\alpha$ with $r$ discussed in Sec.~\ref{subsec:res_window}.

The transitions are also strong in another sense, the one relevant for
electroweak baryogenesis. The order parameter $v_n/T_n$ of the transition
into the electroweak phase exceeds unity for all but 2 of the 4819
first-order histories, and $90\%$ of them have $1.4<v_n/T_n<4.0$.
Baryogenesis itself lies beyond the scope of this work, since it would
also require a source of CP violation and slower bubble walls.

For the points with a detectable signal, the transition parameters cover
a wide range. The points detectable by DECIGO span
$0.039\le\alpha\le0.99$, $13\le\beta/H_*\le3.1\times10^4$, and
$31\GeV\le T_n\le84\GeV$, with median values $\alpha=0.076$ and
$\beta/H_*=248$. The points detectable by LISA require $\alpha\ge0.063$,
with a median of $0.13$.

A small group of points stands out in Fig.~\ref{fig:alpha_beta}, because
their values of $\beta/H_*$ are unusually large for their strength. About
$2\%$ of the DECIGO-detectable points, 24 of 1087, have $\beta/H_*>1500$.
In these cases $T_n$ lies close to the temperature at which the
metastable phase ceases to exist. This makes $\beta/H_*$ less certain,
but it does not affect the detectability of these
points.\footnote{For these points, $T_n$ lies within a few percent of the
temperature at which the barrier of the metastable phase disappears.
Close to this temperature $S_3/T$ varies rapidly, so the local slope that
defines $\beta/H_*$ in Eq.~\eqref{eq:beta} can differ from the rate at
which the transition actually proceeds. For four such points we computed
the duration from the mean bubble separation at percolation
(Sec.~\ref{subsec:percolation}). The resulting signal-to-noise ratios
differ from those based on $T_n$ by factors between $0.88$ and $2.4$, and
all four points remain detectable by DECIGO.}

\begin{figure}[t]
\includegraphics[width=\columnwidth]{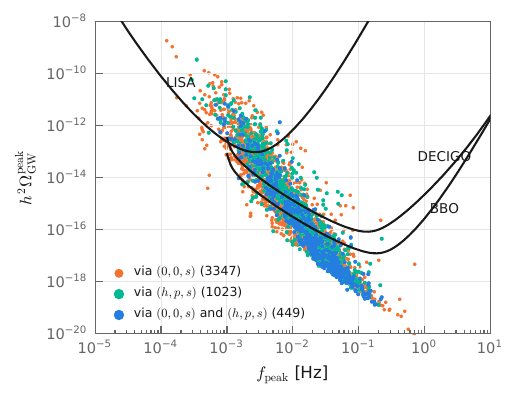}
\caption{\label{fig:gw_peaks}Peak frequency and peak amplitude of the
gravitational-wave spectra for $v_w=1$, colored according to the thermal
history. The black curves are the power-law-integrated sensitivity curves
of LISA, DECIGO, and BBO for ${\rm SNR}=10$. All 4819 first-order
histories are shown, from both the random scans and the targeted
sampling.}
\end{figure}

We now turn from the transition parameters to the spectra themselves.
Figure~\ref{fig:gw_peaks} shows the peak frequency and the peak amplitude
of each spectrum, together with the power-law-integrated sensitivity
curves of the three detectors. The peaks lie along a narrow band, which
extends from $f_{\rm peak}\sim10^{-4}\,{\rm Hz}$ with $\OmGW\sim10^{-9}$
to $f_{\rm peak}\sim0.2\,{\rm Hz}$ with amplitudes below $10^{-17}$. The
band reflects the fact that both quantities are controlled by the same
physics. A stronger transition is also a slower one, and it takes place
at a lower temperature. Both effects increase the amplitude and lower the
peak frequency.

The three classes of thermal histories populate the same band. As
Table~\ref{tab:vw} shows, the fraction of first-order histories with a
detectable signal is also comparable in the three classes, with
differences of less than a factor of 1.5. The intermediate phase
therefore affects which parameter points give a strong transition, but
it has little influence on the signal once the transition is strong.

All results so far assume $v_w=1$. Table~\ref{tab:vw} also gives the
numbers for $v_w=0.6$, a wall that moves just above the speed of sound.
For such slower walls, many more points are detectable: 3669 instead of
1087 by DECIGO, and 627 instead of 400 by LISA. Two effects contribute.
First, the efficiency factor $\kappa_{\rm sw}$ is much larger for the
moderate values of $\alpha$ found here, for example $0.33$ instead of
$0.06$ at $\alpha=0.05$. Second, the peak frequency scales as $1/v_w$
[Eq.~\eqref{eq:fsw}], which shifts the signal towards the frequencies at
which DECIGO and BBO are most sensitive. In this sense, our results for
$v_w=1$ are conservative.

It is useful to collect, in one place, the probabilities obtained from the
random scans. In the reference region, $1.14\%$ of the parameter points
give a first-order transition, and $0.46\%$, $0.23\%$, and $0.076\%$ give a
signal detectable by BBO, DECIGO, and LISA, respectively, for $v_w=1$.
Within the random samples with $\mSsq<0$, these fractions increase to
$6.4\%$ for first-order transitions and to $2.5\%$, $1.2\%$, and $0.42\%$
for the three detectors. For $v_w=0.6$, the corresponding detectable
fractions with $\mSsq<0$ are $6.2\%$, $4.9\%$, and $0.77\%$, where the
value for BBO is a lower bound.

\begin{table*}[t]
\caption{\label{tab:vw}Number of parameter points with a detectable signal
(${\rm SNR}>10$) for two bubble-wall velocities, by thermal history. The
counts include all first-order histories, from both the random scans and
the targeted sampling, and are therefore numbers of points rather than
probabilities. For $v_w=0.6$ the numbers of BBO-detectable points are lower
bounds (see Sec.~\ref{subsec:histories}).}
\begin{ruledtabular}
\begin{tabular}{lrrrrrrr}
 & & \multicolumn{3}{c}{$v_w=1$} & \multicolumn{3}{c}{$v_w=0.6$} \\
History & Points & LISA & DECIGO & BBO & LISA & DECIGO & BBO \\
\hline
All              & 4819 & 400 & 1087 & 1925 & 627 & 3669 & 4700 \\
Via $(0,0,s)$    & 3347 & 252 &  713 & 1296 & 426 & 2648 & 3281 \\
Via $(h,p,s)$    & 1023 & 110 &  285 &  468 & 151 &  745 & 1000 \\
Via both         &  449 &  38 &   89 &  161 &  50 &  276 &  419 \\
\end{tabular}
\end{ruledtabular}
\end{table*}

\subsection{The inert doublet is a spectator}
\label{subsec:res_inert}

The results presented so far point to the Higgs and singlet fields as the
drivers of the transition. The inert doublet, however, also enters the
effective potential, through its couplings to both fields, through its
thermal mass, and through the trilinear coupling $\kappa$. It is
therefore natural to ask whether the gravitational-wave signal depends on
its mass. The question matters beyond the transition itself, because the
inert doublet mediates the neutrino masses and determines much of the
dark-matter phenomenology discussed in Sec.~\ref{sec:dm_nu}.

\begin{figure}[t]
\includegraphics[width=\columnwidth]{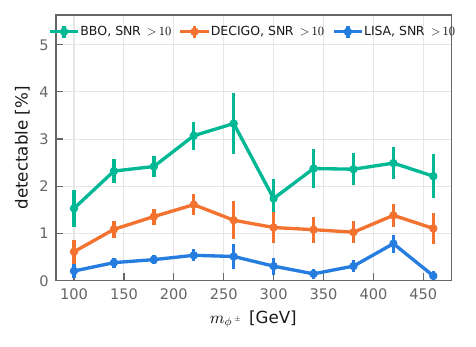}
\caption{\label{fig:inert_mass}Percentage of parameter points with a
signal detectable by BBO, DECIGO, and LISA for $v_w=1$, as a function of
the charged-scalar mass $m_{\phi^\pm}=m_A$. The sample consists of the
20\,705 points with $\mSsq<0$ from the random scans of the regions
``pert'' and ``heavy''; the targeted sampling, including the explore
points, is not included. The bins have width $40\GeV$, and the error bars
show the binomial statistical uncertainty.}
\end{figure}

Figure~\ref{fig:inert_mass} shows the fraction of detectable points as a
function of the charged-scalar mass $m_{\phi^\pm}$, which equals $m_A$ in
our setup. To cover a wide range of masses, the figure combines the random
scans of the reference region and of the region with a heavier inert
doublet, so that it extends from the LEP limit up to $480\GeV$. Above
$m_{\phi^\pm}\simeq120\GeV$, the detectable fractions show no trend. They
are consistent with being constant within their statistical
uncertainties, at about $2.4\%$ for BBO, $1.2\%$ for DECIGO, and $0.4\%$
for LISA. Only in the lowest bin, $m_{\phi^\pm}<120\GeV$, are the
detectable fractions smaller, by up to a factor of two, and the fraction
of first-order transitions is somewhat smaller there as well.

The two scan regions also agree as a whole. With $\mSsq<0$, the fractions
of points detectable by BBO, DECIGO, and LISA are $2.5\%$, $1.3\%$, and
$0.43\%$ in the reference region and $2.4\%$, $1.2\%$, and $0.41\%$ in the
heavy region. The median values of $\alpha$ and $T_n$ of the first-order
transitions in the two regions agree to about $10\%$ and $5\%$,
respectively.

The transition parameters themselves lead to the same conclusion. Among the first-order transitions of the random scans with $\mSsq<0$, the rank correlation of $\alpha$ with $\mPsq$ is $-0.02$, and that of $T_n$ with $\mPsq$ is $0.06$. For comparison, the corresponding correlations with the singlet mass parameter $\mSsq$ are $-0.17$ and $0.25$. The strength and timing of the
transition are thus set by the Higgs--singlet sector, while the inert
doublet acts as a spectator. Accordingly, points with a signal detectable
by DECIGO are found for charged-scalar masses from the LEP limit up to
$465\GeV$, and points detectable by LISA up to $457\GeV$, close to the
upper end of the scanned range.

Therefore, the mass of the inert
doublet has no measurable effect on the gravitational-wave signal, and
requiring a detectable signal places essentially no constraint on it.
This is important for the rest of our analysis, because the inert
doublet is the field that generates the neutrino masses and that shapes
much of the dark-matter phenomenology. The detectable points therefore
leave the parameter that matters most for these sectors largely free. 

\section{Robustness of the predictions}
\label{sec:robustness}

The results of Sec.~\ref{sec:results} rest on two approximations, and
before we turn to dark matter and neutrinos, we pause to quantify their
effect. The first concerns the temperature at which we evaluate the
transition. We computed the transition parameters at the nucleation
temperature, whereas the gravitational waves are produced somewhat
later, while the transition proceeds. The second concerns the effective
potential itself. At one loop it depends on the unphysical
renormalization scale $Q$, which we have set to $Q=v$. To test both
approximations, we repeat the full analysis of Sec.~\ref{sec:pt_gw} for
two samples of parameter points, which serve different purposes.

The first sample is a shortlist of 100 points, chosen to cover the variety
of our results. For each of the three classes of thermal histories, it
contains 12 points detectable by LISA, 10 points detectable by DECIGO but
not by LISA, and 8 points detectable only by BBO, chosen at evenly spaced
values of $\alpha$ within each group. It further contains 6 points whose
signal lies just below the BBO threshold, with $3<{\rm SNR}_{\rm BBO}<10$,
and 4 DECIGO-detectable points with $\beta/H_*>1500$ of the kind
discussed in Sec.~\ref{subsec:res_gw}. With this sample we test how the
predictions for individual points change.

The second sample is a population of 1000 points, drawn at random from
the points with $\mSsq<0$ and $0.1<r<0.95$, whatever their outcome at
$Q=v$. This range of $r$ contains about $98\%$ of the detectable points
(Fig.~\ref{fig:window}). With this sample we test how the overall
abundance of detectable points changes.\footnote{The population was drawn
from the random scans together with the explore points of the targeted
sampling, and 125 of its points are explore points. Since we compare the
same points at different scales, this does not affect our conclusions.
Removing these points changes the fractions quoted in
Sec.~\ref{subsec:scale} by less than their statistical uncertainties.}

\subsection{Percolation versus nucleation}
\label{subsec:percolation}

We begin with the choice of the reference temperature. For the shortlist
we compute the percolation temperature $T_p$ and the duration
$\beta_R/H_*$ obtained from the mean bubble separation, as described in
Sec.~\ref{subsec:nucleation}. We then evaluate $\alpha$ and the
gravitational-wave signal at $T_p$. The percolation analysis converges
for 97 of the 100 points. The remaining three are near-spinodal
transitions with $\beta/H_*$ between $6\times10^3$ and $2\times10^4$. In
these cases the transition proceeds within such a narrow temperature
interval that our temperature grid does not resolve it.

All 97 transitions complete: at $T_p$ the physical volume of the
metastable phase is already decreasing. Percolation also follows
nucleation closely. The median of $T_p/T_n$ is $0.982$, and $68\%$ of the
points lie between $0.977$ and $0.989$, so the Universe cools by only
about $2\%$ between the two temperatures. This small extra cooling makes
the transition slightly stronger, with a median ratio
$\alpha_p/\alpha_n=1.08$. The effect on the duration is less systematic:
$\beta_R/\beta$ has a median of $0.91$, but its $68\%$ range from $0.69$
to $1.14$ includes both faster and slower transitions. On average,
however, the transition at $T_p$ is somewhat stronger and somewhat
slower, and both changes increase the signal. The DECIGO signal-to-noise
ratio computed at $T_p$ is larger than the one computed at $T_n$ by a
median factor of $1.27$, with a $68\%$ range from $1.10$ to $1.41$.

These changes rarely move a point to a different detector class. Of the
97 points, 85 keep their class, and 11 move to a more sensitive class, 5
from BBO to DECIGO and 6 from DECIGO to LISA. Only 1 point moves in the
opposite direction, from LISA to DECIGO. The four points with large
$\beta/H_*$ remain detectable by DECIGO, with signal-to-noise ratios at
$T_p$ that differ from those at $T_n$ by factors between $0.88$ and $2.4$.
The results of Sec.~\ref{sec:results}, which are based on $T_n$, are
therefore robust against the choice of the reference temperature, and
they are slightly conservative.

\subsection{Renormalization-scale dependence}
\label{subsec:scale}

We now turn to the second and more important approximation. We vary the
renormalization scale by a factor of two in each direction, $Q=v/2$ and
$Q=2v$, and repeat the analysis. Part of the dependence on $Q$ is absorbed
by our renormalization conditions. The counterterms of
Sec.~\ref{subsec:cw} keep the position of the electroweak vacuum and the
curvatures of the potential in the $h$, $p$, and $s$ directions at their
tree-level values for every $Q$, so the couplings that determine them are
held fixed. The couplings $\lS$, $\lP$, $\lPS$, and $\kappa$ do not enter
these conditions at all, and we treat them in two ways. In the first,
labeled ``fixed'', they keep their values at $Q=v$. In the second, labeled
``running'', we evolve them from $v$ to $Q$ with their one-loop $\beta$
functions~\cite{Beniwal:2020hjc}. This partly compensates the explicit
logarithms of $Q$ in $V_{\rm CW}$, but part of this dependence is already
absorbed by the counterterms, so we use the running couplings only as a
cross-check of the fixed-coupling results.

\begin{figure*}[t]
\includegraphics[width=\textwidth]{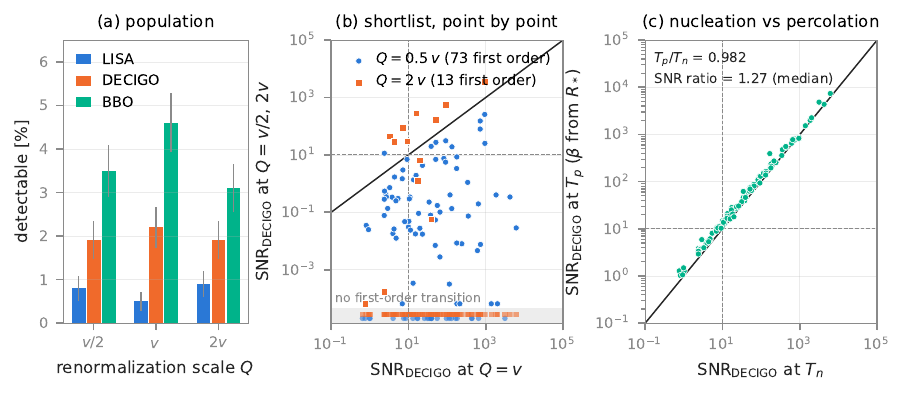}
\caption{\label{fig:robust}Robustness of the predictions. (a) Percentage
of the 1000 population points with a detectable signal at
$Q=v/2$, $v$, and $2v$, with fixed couplings; the error bars show the
Poisson uncertainty. (b) DECIGO signal-to-noise ratio of the 100
shortlisted points at $Q=v/2$ (circles) and $Q=2v$ (squares) versus its
value at $Q=v$, with fixed couplings. Points that lose the first-order
transition into the electroweak vacuum are shown in the gray strip at the
bottom. (c) DECIGO signal-to-noise ratio at the percolation temperature,
with $\beta$ obtained from the mean bubble separation, versus its value at
the nucleation temperature, for the shortlist at $Q=v$. Dashed lines mark
${\rm SNR}=10$, and solid diagonal lines mark equality. All signals are
computed for $v_w=1$.}
\end{figure*}

For individual parameter points, the scale dependence turns out to be
large. With fixed couplings, 73 of the 100 shortlisted points still
undergo a first-order transition into the electroweak vacuum at $Q=v/2$,
but the transition becomes much weaker. The median ratio of $\alpha$ to
its value at $Q=v$ is $0.21$, the median ratio of $\beta/H_*$ is $5.6$, and
the DECIGO signal-to-noise ratio drops by a median factor of about $150$.
At $Q=2v$ the change goes in the other direction. Only 13 points still
have such a transition, while 50 remain trapped and the others have no
first-order transition into the electroweak vacuum.
Figure~\ref{fig:robust}(b) shows the DECIGO signal-to-noise ratios point by
point. The running couplings give the same qualitative picture, with 57
first-order transitions at $Q=v/2$ and 31 at $Q=2v$. As a consequence, of
the 70 shortlisted points detectable by DECIGO at $Q=v$, namely the 36
points detectable by LISA, the 30 detectable by DECIGO but not by LISA,
and the 4 points with large $\beta/H_*$, only 8 remain detectable at
$Q=v/2$ and only 4 at $Q=2v$, with fixed couplings.

The origin of this sensitivity lies in the vacuum-depth window of
Sec.~\ref{subsec:res_window}. The counterterms fix the position and the
curvature of the electroweak vacuum, but not the depth of the singlet
vacuum relative to it. This relative depth therefore inherits the
explicit dependence of $V_{\rm CW}$ on $Q$. We quantify it with the
vacuum-depth ratio $r_{\rm 1loop}$, evaluated with the one-loop potential
at $T=0$. For the points of the population, its median is $0.34$, $0.50$,
and $0.75$ at $Q=v/2$, $v$, and $2v$, respectively. A lower scale thus
makes the singlet vacuum shallower, and a higher scale makes it deeper.
Since strong transitions occur only in a narrow range of vacuum depths,
even this moderate shift moves many points out of the window: at lower
$Q$ towards weak transitions, and at higher $Q$ towards trapping.

For the population as a whole, on the other hand, the scale dependence is
small. Figure~\ref{fig:robust}(a) shows the fractions of the 1000
population points with a detectable signal, computed with fixed
couplings. For LISA, DECIGO, and BBO they are $0.8\%$, $1.9\%$, and $3.5\%$
at $Q=v/2$; $0.5\%$, $2.2\%$, and $4.6\%$ at $Q=v$; and $0.9\%$, $1.9\%$,
and $3.1\%$ at $Q=2v$. The variations are compatible with the statistical
uncertainties, which are $0.4$--$0.7$ percentage points for DECIGO and
BBO, and they never exceed a factor of two.

This stability of the fractions hides a complete reshuffling of the
individual points. Of the 22 population points detectable by DECIGO at
$Q=v$, only 2 are also detectable at $Q=v/2$, only 2 at $Q=2v$, and only 1
at all three scales. Changing $Q$ thus moves the detectable region within
the parameter space, while its size remains nearly the same. The fraction
of trapped points, in contrast, grows with $Q$, from $31\%$ at $Q=v/2$ to
$45\%$ at $Q=v$ and $61\%$ at $Q=2v$, in line with the deepening of the
singlet vacuum.

The contrast between points and population has a simple reason. Since
the shift of the singlet vacuum is not fixed by our renormalization
conditions, a change of $Q$ mainly changes which Lagrangian parameters
describe a given potential, and hence which points end up inside the
window, but not how many. Additional conditions that also fix the depth
of the singlet vacuum would remove this part of the point-by-point
dependence. They would not, however, reduce the underlying uncertainty
from higher-order thermal corrections, which no choice of
zero-temperature counterterms can address. The population-level
fractions are therefore the more meaningful measure of the theoretical
uncertainty.

These findings are consistent with the known size of the theoretical
uncertainties of one-loop calculations of first-order transitions, which
can reach orders of magnitude in the gravitational-wave amplitude for a
given parameter point~\cite{Croon:2020cgk}. They also tell us how our
results should be read. The predictions for an individual parameter
point, including the benchmark points of Sec.~\ref{sec:benchmarks}, are
uncertain by large factors, and they serve as illustrations. The robust
results are those that refer to the population: the absence of strong
one-step transitions, the existence of the vacuum-depth window and the
mechanism behind it, and the probability of finding a detectable signal.
The position of the window in terms of the tree-level parameters,
however, depends on $Q$ and should not be taken literally.

\subsection{Other uncertainties}
\label{subsec:other_unc}

Several further approximations affect our results. We have not quantified
them, but we comment on each of them briefly.

The first is the choice of gauge. We work in the Landau gauge, and
quantities derived from the one-loop effective potential, such as $T_n$
and $\alpha$, are in general gauge dependent~\cite{Patel:2011th,Garny:2012cg}.
A gauge-independent treatment would require a systematic reorganization
of the perturbative expansion, which is beyond the scope of this work.

The second is the convergence of the perturbative expansion at high
temperature, which is known to be slow. Higher-order corrections can be
included systematically through dimensional reduction to a
three-dimensional effective
theory~\cite{Kajantie:1995dw,Croon:2020cgk,Gould:2021oba}. Our requirement
that all couplings remain perturbative up to $10\TeV$ limits the size of
these corrections, but it does not remove them. Both the gauge dependence
and the higher-order corrections are expected to modify individual
predictions, much as the scale variation of Sec.~\ref{subsec:scale} does.
Quantifying their effect on the population-level results would require a
dedicated study.

The remaining approximations concern the gravitational-wave signal
itself. The first is the bubble-wall velocity, which we do not compute.
Its effect is illustrated by the comparison of $v_w=1$ and $v_w=0.6$ in
Table~\ref{tab:vw}, which shows that slower walls give considerably more
detectable points, so that our default choice is conservative in this
respect. The second is the spectral template. The fits of
Sec.~\ref{subsec:gw_spectrum} are based on numerical simulations
performed for moderate values of
$\alpha$~\cite{Hindmarsh:2017gnf,Caprini:2019egz}. For the strongest
transitions in our sample, with $\alpha$ close to unity, they are applied
outside the range in which they were tested, and the predicted
amplitudes are correspondingly less certain. Two further simplifications
have already been discussed: the omission of the collision term, in
Sec.~\ref{subsec:gw_spectrum}, and that of the fermions $\psi_k$ from
the effective potential, in Sec.~\ref{subsec:psi_neglect}.

\section{Dark matter, neutrino masses and lepton flavor violation}
\label{sec:dm_nu}

The requirement of a detectable gravitational-wave signal selects a set
of points in the scalar parameter space. We now ask whether the same
points can also explain the dark matter and the neutrino masses, while
satisfying the bounds from lepton flavor violation. For this purpose we
use all 1925 points with a signal detectable by BBO for $v_w=1$. Since
the detectable sets are nested, they include all points detectable by
DECIGO and LISA.

For each of these points, the scalar masses, the mixing angle, and all
scalar couplings are fixed by the analysis of the previous sections. The
remaining free parameters belong to the fermion sector. They are the
masses $m_{\psi_1}$ and $m_{\psi_2}$, the complex angle $z$ of the
Casas--Ibarra parametrization, and the Majorana phase $\xi$
(Sec.~\ref{subsec:neutrino_masses}). The fermions do not affect the
thermal history (Sec.~\ref{subsec:psi_neglect}). Varying these parameters
therefore leaves the gravitational-wave signal unchanged, and the two
parts of the analysis can be carried out one after the other.

We compute the dark-matter observables with \texttt{micrOMEGAs}
version~7.1~\cite{Alguero:2023zol,Belanger:2026asz}, using a
\texttt{CalcHEP} implementation~\cite{Belyaev:2012qa} of the model. The
Yukawa couplings are constructed inside the model from the Casas--Ibarra
relation, Eq.~\eqref{eq:CI}, so that every parameter point reproduces the
oscillation data exactly. The relic density is obtained from the standard
freeze-out calculation, which includes all coannihilation channels among
the $\Ztwo$-odd particles. We compare it with the measured value
$\Omega h^2=0.120$~\cite{Planck:2018vyg}.

\subsection{Scalar dark matter in the detectable region}
\label{subsec:scalar_dm}

The model offers two kinds of dark-matter candidates, the lightest
$\Ztwo$-odd scalar and the lightest fermion. We first test whether the
scalar can play this role. To isolate the scalar sector, we set both
fermion masses to $5\TeV$, so that the fermions play no role in the
freeze-out.

Among the neutral scalars, two cases occur. For 1285 of the 1925 points,
the lightest odd scalar is $\eta_2$. For the other 640 points it is the
CP-odd state $A$, which is degenerate with $\phi^\pm$ at tree level for
our choice $\lHP3=\lHP2$. In this second case, radiative corrections make
the charged state slightly heavier~\cite{Cirelli:2005uq}. The state $A$ is
then the dark-matter candidate, and the two states coannihilate
efficiently in the early Universe.

Consider first the points on which $\eta_2$ is the lightest odd particle.
For all but one of the 1285 points, its relic abundance is too small. The
median value is $\Omega_{\eta_2}h^2=1.3\times10^{-4}$, about three orders
of magnitude below the observed value, and only 11 points exceed $0.01$.

Direct detection excludes these points independently of their abundance.
We compare the predicted spin-independent cross section with the limits
implemented in \texttt{micrOMEGAs}, which are dominated by the LZ result
based on an exposure of 4.2 tonne-years~\cite{LZ:2024zvo}. To account for
the smaller abundance, we rescale the local dark-matter density by
$\Omega_{\eta_2}h^2/0.12$. Even so, every one of the 1285 points is
excluded. The point closest to the limit is excluded by a factor of about
two, and the median point by a factor of about 100. The points with the
largest abundances, $\Omega_{\eta_2}h^2>0.01$, are those for which
$\eta_2$ is mostly doublet, with masses between about 60 and $100\GeV$.
They are excluded by factors of at least 140, so that a nearby point with
the observed abundance would be excluded as well.

The small abundance and the large scattering rate have the same origin. The points with a strong transition have portal couplings $\lHS$ of order one or larger: among the DECIGO-detectable points, the median is $\lHS=1.8$, and $95\%$ have $\lHS>0.9$. This coupling ties $\eta_2$ strongly to
the Higgs boson whenever $\eta_2$ has a sizable singlet component. When
$\eta_2$ is mostly doublet, its gauge interactions increase the
annihilation rate further.

The second case, in which $A$ is the lightest odd particle, fails for a
different reason. The dark-matter candidate is then essentially a
component of the inert doublet, with a mass between 81 and $259\GeV$. In
this mass range, inert-doublet dark matter annihilates very efficiently
into gauge bosons~\cite{LopezHonorez:2006gr}, and its abundance is too
small. We find $\Omega_A h^2\le0.010$ for all 640 points, with a median of
$0.002$, so the observed abundance is missed by at least a factor of 12.

We conclude that, for every parameter point with a detectable
gravitational-wave signal, no $\Ztwo$-odd scalar can account for the
observed dark matter in a standard thermal history. This conclusion
refers to the detectable region studied here, not to the model as a
whole. A nonthermal production mechanism could in principle raise the
abundance of $A$. It would not help in the case of $\eta_2$, however,
which is excluded by direct detection regardless of its abundance. Within
the minimal thermal scenario, the dark matter in the detectable region
must therefore be the lightest fermion $\psi_1$, which we study next.

\subsection{Fermion dark matter through coannihilation}
\label{subsec:fermion_dm}

We now take the lightest fermion $\psi_1$ as the dark-matter candidate.
This requires $m_{\psi_1}<m_S$, where $m_S$ denotes the mass of the
lightest $\Ztwo$-odd scalar. It is convenient to describe the mass of
$\psi_1$ through its relative splitting from this scalar,
\begin{equation}
\Delta \equiv \frac{m_S-m_{\psi_1}}{m_{\psi_1}} .
\label{eq:gap}
\end{equation}
For each of the 1925 points, we keep the scalar sector fixed and solve
for the value of $\Delta$ that gives $\Omega h^2=0.120$. The heavier
fermion is not meant to play a role in this calculation, so we set
$m_{\psi_2}\simeq1.5\,m_S$. Its abundance at freeze-out is then suppressed
by a Boltzmann factor of order $e^{-12}$, and it has no effect on the
result.

A solution exists for 1914 of the 1925 points, which is 99.4\% of the
sample. These include 399 of the 400 points detectable by LISA and 1082
of the 1087 points detectable by DECIGO. In every case, the required
splitting is small. Its median is $\Delta=7.9\%$, half of the points lie
between 6.7\% and 9.1\%, and the full range is 0.05--12.5\%. The
corresponding dark-matter masses lie between 57 and $248\GeV$, and
freeze-out occurs at $x_f\equiv m_{\psi_1}/T_f\simeq24$--26.

The reason for this small splitting is easy to understand. The Yukawa
couplings of $\psi_1$ are fixed by the neutrino masses through
Eq.~\eqref{eq:CI}. They are far too small for the annihilation
$\psi_1\psi_1\to\ell\bar\ell,\,\nu\nu$, whose rate scales as $y^4$, to
reduce the abundance appreciably. The observed abundance is reached
instead through coannihilation~\cite{Griest:1990kh,Edsjo:1997bg}. As long
as conversions between $\psi_1$ and the odd scalars keep them in chemical
equilibrium, the scalars annihilate with their full rate, and $\psi_1$ is
depleted together with them. The effective annihilation rate, however,
is reduced by the Boltzmann factor $e^{-x_f\Delta}$ of the scalar
population. Since the scalars alone annihilate too efficiently
(Sec.~\ref{subsec:scalar_dm}), this suppression is exactly what is
needed.

The dependence on $\Delta$ is steep. For $\Delta\to0$, the abundance of
$\psi_1$ exceeds the scalar-only abundance $\Omega_Sh^2$,
the value obtained in Sec.~\ref{subsec:scalar_dm} with the fermions
decoupled, by up to an order of magnitude, because $\psi_1$ adds degrees of freedom to the coannihilating system without adding to its annihilation rate. As $\Delta$ grows, the abundance rises approximately as
$e^{2x_f\Delta}$. With $x_f\simeq25$, a splitting of a few percent
therefore changes the abundance by more than an order of magnitude. This
explains why the required values of $\Delta$ fall into such a narrow
range. It also explains why the abundance does not depend on the size of
the Yukawa couplings. We checked this directly: changing $z_2$ from 0 to
7, which increases the Yukawa couplings by several orders of magnitude,
shifts $m_{\psi_1}$ by at most 0.12\%.

\begin{figure*}[t]
\includegraphics[width=\textwidth]{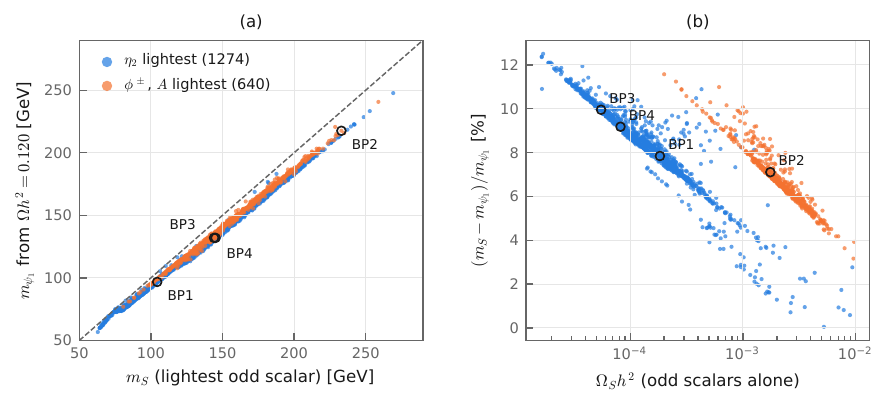}
\caption{\label{fig:dm}Fermion dark matter for the 1914 parameter points
that have a signal detectable by BBO ($v_w=1$) and reproduce
$\Omega h^2=0.120$. (a)~Dark-matter mass $m_{\psi_1}$ versus the mass
$m_S$ of the lightest $\Ztwo$-odd scalar. (b)~Relative splitting
$\Delta=(m_S-m_{\psi_1})/m_{\psi_1}$ versus the scalar-only relic
abundance $\Omega_Sh^2$, computed with the fermions decoupled. The two
colors distinguish points where the lightest odd scalar is $\eta_2$
(1274 points) from points where it is the doublet pair $A$, $\phi^\pm$
(640 points).}
\end{figure*}

Figure~\ref{fig:dm} summarizes these results. In panel~(a), the
dark-matter mass follows the mass of the lightest odd scalar closely.
Panel~(b) shows the required splitting as a function of $\Omega_Sh^2$,
separately for the two possible lightest scalars. The two quantities are
strongly anticorrelated: the larger the scalar-only abundance, the less
Boltzmann suppression is needed to reach the observed value.

The 11 points without a solution lie at the end of this trend. In all of
them, $\eta_2$ is the lightest odd scalar, it is mostly doublet
($0.80\le|\theta|\le1.14$), and its mass lies between 64 and $102\GeV$.
These points already have $\Omega_Sh^2=0.015$--0.20, and adding $\psi_1$
to the coannihilating system only increases the abundance. Even in the
degenerate limit, they remain overabundant.

The calculation above relies on three conditions, and we have verified
each of them for every accepted point. The first is that $\psi_1$ and the
odd scalars stay in chemical equilibrium until freeze-out, as the
coannihilation picture assumes. We estimate the conversion rate $\Gamma$
from the decays $S\to\psi_1\ell$ and $S\to\psi_1\nu$ and their inverse
processes. This estimate is conservative, since conversion through
scattering only increases the rate. For the Yukawa couplings of all
neutrino-sector configurations accepted in Sec.~\ref{subsec:nu_lfv}, we
find $\Gamma/H>1$ at $T_f$ for 99.9\% of them, and every point has
accepted configurations in which the condition holds. In the few
remaining configurations, the Yukawa couplings are so small that
conversion freezes out early. Their relic abundance would have to be
computed in the conversion-driven regime~\cite{Garny:2017rxs}, and we do
not consider these configurations further.

The second condition is that freeze-out takes place in the electroweak
vacuum. Freeze-out occurs at $T_f\simeq2$--$9\GeV$, well after the phase
transition, which takes place at $T_n\simeq31$--$93\GeV$ for the same
points, with $T_f/T_n\le0.18$. The relic calculation therefore starts
from the electroweak vacuum, and the transition does not affect it.

The third condition is that the odd scalars left over after freeze-out
disappear before big-bang nucleosynthesis. They decay into $\psi_1$ and a
lepton. The lifetime of the lightest odd scalar is at most
$5\times10^{-5}\,\mathrm{s}$, with a median of
$5\times10^{-12}\,\mathrm{s}$, so these decays are complete long before
nucleosynthesis begins.

\subsection{Neutrino masses and lepton flavor violation}
\label{subsec:nu_lfv}

With the dark-matter mass fixed by the relic abundance, we turn to the
neutrino sector. Here the neutrino masses themselves do not constrain the
model further. For any choice of $m_{\psi_2}$, $z$, and $\xi$, the
Casas--Ibarra relation, Eq.~\eqref{eq:CI}, gives a Yukawa matrix that
reproduces the oscillation data exactly. The relevant question is
therefore a different one: are these Yukawa couplings compatible with the
bounds on charged lepton flavor violation (LFV)? In the model, LFV arises
at one loop from diagrams with $\psi_k$ and $\phi^\pm$. Since the charged
scalar does not mix with the singlet, the LFV amplitudes have the same
form as in the scotogenic model, and we compute them with the expressions
of Ref.~\cite{Toma:2013zsa}.

To explore the fermion sector, we draw 2000 random configurations of its
free parameters for each of the 1914 points of
Sec.~\ref{subsec:fermion_dm}. The mass $m_{\psi_2}$ is sampled
log-uniformly between $1.5\,m_S$ and $3\TeV$. In this range $\psi_2$ is
too heavy to take part in coannihilation, so the relic abundance stays
unchanged. The real and imaginary parts of $z$ are sampled uniformly in
$0\le z_1<\pi$ and $-10\le z_2\le10$, and the Majorana phase uniformly in
$0\le\xi<2\pi$. A configuration is accepted if all Yukawa couplings
satisfy $|y_{k\alpha}|<\sqrt{4\pi}$ and all LFV observables lie below the
current limits listed in Table~\ref{tab:lfv}. We discuss $\mu$--$e$
conversion separately in Sec.~\ref{subsec:mue}.

The ranges of $z_1$ and $z_2$ deserve a short comment. Shifting $z_1$ by
$\pi$ only changes the sign of $R$, and therefore of $y$, so the interval
$[0,\pi)$ covers all physically distinct values. The magnitude of the
Yukawa couplings grows as $\cosh z_2$. The sign of $z_2$ is physical,
however, so negative values must also be sampled. In practice, large
values of $|z_2|$ are removed by the LFV bounds. Among the accepted
configurations, the density in $|z_2|$ is flat up to $|z_2|\simeq7$,
falls by a factor of three between 8 and 9, and almost vanishes above 9.
The largest accepted value is $|z_2|=9.3$, so our range covers the entire
allowed region.

This choice of prior differs from that of Ref.~\cite{Beniwal:2020hjc},
which samples both parts of $z$ logarithmically between $10^{-3}$ and
$10^{3}$. That choice is adequate for the profile likelihood used there,
which does not depend on the sampling density. For statements about the
fraction of allowed configurations, as made below, the prior matters, and
a uniform prior on the angle $z_1$ and on a symmetric interval of $z_2$
is the natural one.

\begin{table}[t]
\caption{\label{tab:lfv}Current upper limits (90\% CL) and projected
sensitivities of the LFV observables used in this work.}
\begin{ruledtabular}
\begin{tabular}{lcc}
Observable & Current limit & Projected reach \\
\hline
$\mathrm{BR}(\mu\to e\gamma)$ & $1.5\times10^{-13}$~\cite{MEGII:2025gzr}
  & $6\times10^{-14}$~\cite{MEGII:2018kmf} \\
$\mathrm{BR}(\tau\to e\gamma)$ & $3.3\times10^{-8}$~\cite{BaBar:2009hkt} & -- \\
$\mathrm{BR}(\tau\to\mu\gamma)$ & $4.2\times10^{-8}$~\cite{Belle:2021ysv} & -- \\
$\mathrm{BR}(\mu\to3e)$ & $1.0\times10^{-12}$~\cite{SINDRUM:1987nra}
  & $1\times10^{-16}$~\cite{Blondel:2013ia} \\
$\mathrm{BR}(\tau\to3e)$ & $2.7\times10^{-8}$~\cite{Hayasaka:2010np} & -- \\
$\mathrm{BR}(\tau\to3\mu)$ & $2.1\times10^{-8}$~\cite{Hayasaka:2010np} & -- \\
$\mathrm{CR}(\mu\text{--}e,\ \mathrm{Ti})$ & $4.3\times10^{-12}$~\cite{SINDRUMII:1993gxf} & -- \\
$\mathrm{CR}(\mu\text{--}e,\ \mathrm{Au})$ & $7.0\times10^{-13}$~\cite{SINDRUMII:2006dvw} & -- \\
$\mathrm{CR}(\mu\text{--}e,\ \mathrm{Al})$ & -- & $8\times10^{-17}$~\cite{Mu2e:2014fns} \\
\end{tabular}
\end{ruledtabular}
\end{table}

The result of this exploration is encouraging. Every one of the 1914
points has allowed configurations. For the median point, 84\% of the
sampled configurations pass all constraints, and even for the most
constrained point the fraction is 49\%. The configurations that fail are
excluded by $\mu\to e\gamma$. This decay is the binding constraint
throughout: among the accepted configurations, all other observables stay
below 0.2\% of their limits, and the perturbativity bound
$|y|<\sqrt{4\pi}$ is never reached.

The size of the Yukawa couplings varies widely across the allowed
configurations. For real $z$ they are of the order $10^{-5}$, the value
expected from $m_\nu\sim y^2\Lambda_k$ with weak-scale masses in the loop.
They grow with $|z_2|$ until $\mu\to e\gamma$ stops them, and the largest
allowed coupling lies between 0.02 and 0.2, depending on the point.

Figure~\ref{fig:lfv}(a) shows the resulting branching ratio of
$\mu\to e\gamma$ as a function of the largest Yukawa coupling. The
allowed values span an enormous range. At the lower end, the branching
ratio has no lower bound: for every point there are allowed
configurations with $\mathrm{BR}(\mu\to e\gamma)\lesssim10^{-22}$, far
below any foreseeable sensitivity. At the upper end, it reaches the
present MEG~II limit~\cite{MEGII:2025gzr}, and part of the allowed space lies within reach of
the coming experiments. For the median point, about 3\% of the allowed
configurations exceed the final MEG~II sensitivity~\cite{MEGII:2018kmf}, and about 6\% exceed
the reach of Mu3e~\cite{Blondel:2013ia} (not shown in the figure). An observation of lepton flavor violation is
therefore possible, but it is not guaranteed. The quoted fractions depend
on the sampling prior, and they indicate that the region can be probed
rather than predict how likely a signal is.

Beyond these probabilistic statements, the neutrino sector makes two
firm predictions. Since only two fermions contribute, the lightest
neutrino is massless, and the sum of the neutrino masses is fixed at
$\sum m_\nu=0.059\,\mathrm{eV}$ for normal ordering. The effective mass
for neutrinoless double-beta decay then depends only on the Majorana
phase $\xi$, and it lies between 1.5 and $3.7\,\mathrm{meV}$. This is below
the sensitivity of the next generation of experiments, which aim at about
5--20\,meV~\cite{LEGEND:2021bnm,nEXO:2021ujk}.

\subsection{Suppression of $\mu$--$e$ conversion}
\label{subsec:mue}

Coherent $\mu$--$e$ conversion in nuclei is often regarded as the most
sensitive probe of LFV in the muon sector. The reason is that the Mu2e
and COMET experiments~\cite{Mu2e:2014fns,COMET:2018auw} aim at conversion
rates about four orders of magnitude below the current limits. In the
present model, however, the conversion rate turns out to be strongly
suppressed relative to $\mathrm{BR}(\mu\to e\gamma)$. In this subsection
we explain the origin of this suppression.

Since the new fields do not couple to quarks, conversion proceeds only
through photon and $Z$ exchange, and the $Z$ contribution is negligible.
The photon couples to the $\mu$--$e$ current in two ways. The first is
the dipole form factor, which also gives rise to $\mu\to e\gamma$. The
second is the non-dipole, or charge-radius, form factor. In the notation
of Ref.~\cite{Toma:2013zsa}, the two are described by
\begin{equation}
\begin{aligned}
A_D &\propto \sum_{k}\frac{y_{ke}^*\,y_{k\mu}}{m_{\phi^\pm}^2}\,
\frac{F_2(x_k)}{2},
\\
A_{ND} &\propto \sum_{k}\frac{y_{ke}^*\,y_{k\mu}}{m_{\phi^\pm}^2}\,
\frac{G_2(x_k)}{6},
\end{aligned}
\label{eq:AD_AND}
\end{equation}
with a common prefactor. Here $x_k=m_{\psi_k}^2/m_{\phi^\pm}^2$, and the
loop functions are
\begin{align}
F_2(x) &= \frac{1-6x+3x^2+2x^3-6x^2\ln x}{6(1-x)^4},\\
G_2(x) &= \frac{2-9x+18x^2-11x^3+6x^3\ln x}{6(1-x)^4}.
\end{align}

We compute the conversion rate with the formalism of Kitano, Koike, and
Okada (KKO)~\cite{Kitano:2002mt}. In this formalism, the conversion
amplitude is the sum of two terms. The dipole form factor $A_D$ enters
with the overlap integral $D$ of the muon and electron wave functions
with the electric field of the nucleus, and the non-dipole form factor
$A_{ND}$ enters as a vector coupling to protons, with the overlap
integral $V^{(p)}$ with the proton density. We use the values of these
integrals given in Ref.~\cite{Kitano:2002mt} for Al, Ti, and Au, and the
resulting rates are the ones compared with the limits of
Table~\ref{tab:lfv} in Sec.~\ref{subsec:nu_lfv}. The KKO formalism does
not fix the relative sign of the two terms by itself. We take it from
Ref.~\cite{Toma:2013zsa}, where the two form factors enter the conversion
amplitude in the combination $A_{ND}-A_D$.

This combination is the origin of the suppression. Both form factors in
Eq.~\eqref{eq:AD_AND} carry the same Yukawa structure and have the same
sign, and their loop functions are of similar size whenever the fermion
in the loop is not much heavier than $\phi^\pm$. The two terms therefore
interfere destructively. In the approximation of
Ref.~\cite{Toma:2013zsa}, in which the dipole term is absorbed into the
vector coupling, they even cancel exactly at $x_k=1$, since
$F_2(1)/2=G_2(1)/6=1/24$. In the KKO treatment the dipole term has its
own overlap integral, which is not exactly proportional to the vector
one, so this exact zero is lifted. A strong partial cancellation
nevertheless remains over a wide range of masses. For a single fermion,
the ratio $\mathrm{CR}(\mu\text{--}e,\mathrm{Al})/\mathrm{BR}(\mu\to
e\gamma)$ stays between $10^{-6}$ and $2\times10^{-4}$ for
$0.01\le x\le1$. If only the dipole contributed, the ratio would be
$2.7\times10^{-3}$, independently of the masses.

\begin{figure*}[t]
\includegraphics[width=\textwidth]{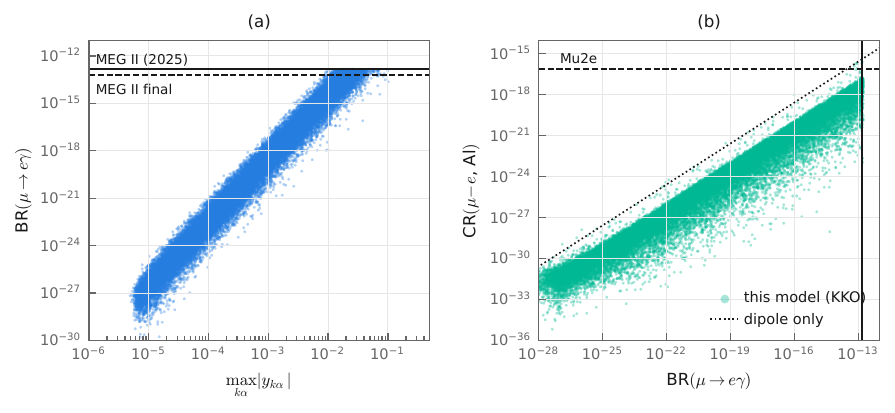}
\caption{\label{fig:lfv}Lepton flavor violation for the allowed
configurations of the fermion sector, shown for a random subset of
40\,000 configurations. (a)~Branching ratio of $\mu\to e\gamma$ versus
the largest Yukawa coupling. The solid and dashed lines show the current
MEG~II limit and the final MEG~II sensitivity. (b)~Rate of $\mu$--$e$
conversion in aluminium, computed with the KKO formalism, versus
$\mathrm{BR}(\mu\to e\gamma)$. The dotted line shows the rate expected if
only the dipole contributed, the dashed line the Mu2e sensitivity, and
the vertical line the current MEG~II limit.}
\end{figure*}

The dark-matter requirement places the model in exactly this regime.
Since $\psi_1$ must be lighter than all odd scalars, $x_1<1$ always holds,
with values between 0.02 and 0.94 in our sample. Over all accepted
configurations of Sec.~\ref{subsec:nu_lfv}, the median of
$\mathrm{CR}(\mu\text{--}e,\mathrm{Al})/\mathrm{BR}(\mu\to e\gamma)$ is
$2.8\times10^{-5}$, about 100 times below the dipole-only value, and 90\%
of the configurations lie between $4\times10^{-7}$ and $1\times10^{-4}$.
This suppression is shown in Fig.~\ref{fig:lfv}(b).

The consequences for the experiments are direct. Configurations at the
present MEG~II bound typically predict conversion rates of order
$10^{-18}$, well below the Mu2e sensitivity of $8\times10^{-17}$. Only 29
of the 382\,800 allowed configurations that we stored reach this
sensitivity. They share a common feature: the heavier fermion is much
heavier than $\phi^\pm$, with $x_2=9$--170. For such large values of $x$
the cancellation of Eq.~\eqref{eq:AD_AND} no longer occurs, and the
contribution of $\psi_2$ lifts the conversion rate. Even these
configurations predict a large $\mathrm{BR}(\mu\to e\gamma)$, above
$10^{-14}$, and 27 of them lie within the reach of Mu3e and 21 within
that of MEG~II. In the model, therefore, a signal at Mu2e would almost
always be accompanied by a signal in the radiative or three-body muon
decays. Conversely, in most of the allowed space a positive signal at
MEG~II or Mu3e would not be accompanied by a measurable conversion rate.

\subsection{Direct detection}
\label{subsec:dd}

Finally, we consider the direct detection of $\psi_1$. Since $\psi_1$ is a
gauge-singlet Majorana fermion, it scatters off nuclei only at one loop,
and we first ask which loop-induced interaction dominates. The
loop-induced photon coupling of a Majorana fermion reduces to an anapole
moment, whose contribution to the scattering rate is suppressed by the
small dark-matter velocity. The loop-induced coupling to the $Z$ boson is
of axial-vector type, and it leads to spin-dependent scattering only. The
leading spin-independent interaction therefore arises from the Higgs
penguin. In this diagram $\psi_1$ couples to a lepton and an odd scalar,
and the scalar line emits a Higgs boson that couples to the quarks of the
nucleon.

The resulting effective interaction is
$\mathcal{L}_{\rm eff}=c_{SS}\sum_q m_q\,\overline{\psi_1}\psi_1\,\overline{q}q$,
with $\psi_1$ the Majorana field. Neglecting the lepton masses in the
loop, we find the Wilson coefficient
\begin{align}
c_{SS} = -\frac{Y_1^2}{32\pi^2 m_h^2 m_{\psi_1}}
\Big[\,&\lHP1\, g(x_{\phi^\pm})
+\tfrac12\lambda_A\, g(x_A)
\nonumber\\
&+\tfrac12 c_\theta^2\lambda_{\eta_1}\, g(x_{\eta_1})
+\tfrac12 s_\theta^2\lambda_{\eta_2}\, g(x_{\eta_2})
\nonumber\\
&- s_\theta c_\theta\,\lambda_{12}\, g(x_{\eta_1},x_{\eta_2})\Big],
\label{eq:css}
\end{align}
where $Y_1^2=\sum_\alpha|y_{1\alpha}|^2$, $x_S=m_{\psi_1}^2/m_S^2$ for each
odd scalar $S$, and $s_\theta=\sin\theta$, $c_\theta=\cos\theta$. The couplings in Eq.~\eqref{eq:css} are those of the Higgs boson to the
odd scalars, which we define through the trilinear terms of the
potential,
\begin{align}
V\supset v\,h\Big[\,&\lHP1\,\phi^+\phi^-
+\tfrac12\lambda_A\,A^2
+\tfrac12\lambda_{\eta_1}\,\eta_1^2
\nonumber\\
&+\tfrac12\lambda_{\eta_2}\,\eta_2^2
+\lambda_{12}\,\eta_1\eta_2\Big].
\label{eq:hSS}
\end{align}
From Eq.~\eqref{eq:potential} and the mixing of Eq.~\eqref{eq:eta}, we find
$\lambda_A=\lHP1+\lHP2-\lHP3$ and
\begin{align}
\lambda_{\eta_1} &= \lambda_R c_\theta^2 + \lHS s_\theta^2
  + \frac{2\kappa}{v}s_\theta c_\theta, \\
\lambda_{\eta_2} &= \lambda_R s_\theta^2 + \lHS c_\theta^2
  - \frac{2\kappa}{v}s_\theta c_\theta, \\
\lambda_{12} &= -s_\theta c_\theta\left(\lambda_R-\lHS\right)
  + \frac{\kappa}{v}\cos2\theta ,
\end{align}
with $\lambda_R=\lHP1+\lHP2+\lHP3$. The loop function for a single
scalar is
\begin{equation}
g(x) = \frac{x+(1-x)\ln(1-x)}{x},
\label{eq:gloop}
\end{equation}
and the off-diagonal term involves the two-mass function
\begin{equation}
g(x_{\eta_1},x_{\eta_2}) = m_{\psi_1}^2\,
\frac{\mathcal{L}(m_{\eta_1}^2)-\mathcal{L}(m_{\eta_2}^2)}
{m_{\eta_1}^2-m_{\eta_2}^2},
\end{equation}
where $\mathcal{L}(m^2)=\int_0^1 dz\,z\ln\!\left[m^2-(1-z)m_{\psi_1}^2\right]$.
It reduces to the single-scalar function for equal masses,
$g(x,x)=g(x)$. The spin-independent cross section on protons is then
\begin{equation}
\sigSI = \frac{4\mu_{\psi_1p}^2}{\pi}\,m_p^2 f_p^2\,|c_{SS}|^2 ,
\qquad
\mu_{\psi_1p}=\frac{m_{\psi_1}m_p}{m_{\psi_1}+m_p},
\label{eq:sigmaSI}
\end{equation}
where we use the nucleon form factor $f_p=0.30$~\cite{Cline:2013gha}.

The off-diagonal term in Eq.~\eqref{eq:css} deserves a comment. It arises
because the Higgs boson couples to the mixed pair $\eta_1\eta_2$ as well
as to each mass eigenstate, and it is needed for the result to be
independent of the basis chosen for the CP-even odd scalars. As a check,
consider the limit in which all components of $\Phi$ and $\varphi$ are
degenerate and $\kappa=0$. With the off-diagonal term included, the
bracket in Eq.~\eqref{eq:css} reduces to $(2\lHP1+\lHP2)\,g(x)$ for any
value of $\theta$. This is the known result for the scotogenic
model~\cite{Herrero-Garcia:2018koq}, whose Eq.~(40) we have also used to
verify the normalization of Eq.~\eqref{eq:css}. Without the off-diagonal
term, this limit is reproduced only for $\theta=0$. In our sample the
term is not a small correction. Its size relative to the full bracket has
a median of 6\%, but it exceeds 78\% for one point in ten, namely where
the diagonal contributions largely cancel.

With these ingredients, we find that the cross section is very small
throughout the detectable region. It scales as $Y_1^4$, and the Yukawa
couplings are bounded from above by $\mu\to e\gamma$
(Sec.~\ref{subsec:nu_lfv}). For the smallest Yukawa couplings compatible
with the neutrino data, the median cross section is
$3\times10^{-69}\,\mathrm{cm}^2$. Even for the largest couplings that LFV
allows, it does not exceed $1.7\times10^{-52}\,\mathrm{cm}^2$, with a median
of $2\times10^{-54}\,\mathrm{cm}^2$. These values lie more than two orders
of magnitude below the neutrino fog of xenon
detectors~\cite{OHare:2021utq} in the mass range
$m_{\psi_1}=57$--$248\GeV$.

Direct detection therefore neither constrains the fermion dark matter of
the model nor offers a realistic prospect of observing it. The main
experimental tests of this scenario are the gravitational-wave signal
itself and, in part of the parameter space, the searches for
$\mu\to e\gamma$ and $\mu\to3e$.

\section{Benchmark points}
\label{sec:benchmarks}

We close the presentation of our results with four benchmark points. Their
purpose is to show how the different parts of the analysis fit together
for individual parameter choices. All four are taken from the shortlist
of Sec.~\ref{sec:robustness}, so that the percolation analysis and the
variation of the renormalization scale are available for them. Their
parameters and predictions are collected in Table~\ref{tab:benchmarks}.
Figure~\ref{fig:phases} shows the thermal history of one of them in
detail, and Fig.~\ref{fig:bp_gw} shows the gravitational-wave spectra of
all four. In line with the discussion of Sec.~\ref{subsec:scale}, the
predictions for each point should be read as illustrations of the typical
behavior in the detectable region, not as precise predictions.

The four points were chosen to cover the main features found in the
previous sections. They differ in the phase through which the Universe
passes before the electroweak transition, and in the type of the lightest
$\Ztwo$-odd scalar.
The first, BP1, follows the history
$(0,0,0)\rightsquigarrow(0,0,s)\to(h,0,0)$, the most common history in
the detectable region, and its lightest odd scalar is $\eta_2$. The
second, BP2, follows $(0,0,0)\rightsquigarrow(h,p,s)\to(h,0,0)$. Here the
fields begin to turn on continuously at $T\simeq138\GeV$ and reach the
mixed phase before the first-order transition, and the lightest odd
scalars are the degenerate states $A$ and $\phi^\pm$. The third, BP3,
passes through both intermediate phases,
$(0,0,0)\to(0,0,s)\rightsquigarrow(h,p,s)\to(h,0,0)$. The fourth, BP4, has
a heavy inert doublet, with $m_{\phi^\pm}=355\GeV$, and its history is
$(0,0,0)\rightsquigarrow(0,0,s)\to(0,0,s)\to(h,0,0)$. The middle step of
BP4, at $T\simeq204\GeV$, is a first-order jump of the singlet field from
about 34 to $75\GeV$ within the singlet phase.

\subsection{A multistep history}
\label{subsec:bp_history}

\begin{figure}[t]
\includegraphics[width=\columnwidth]{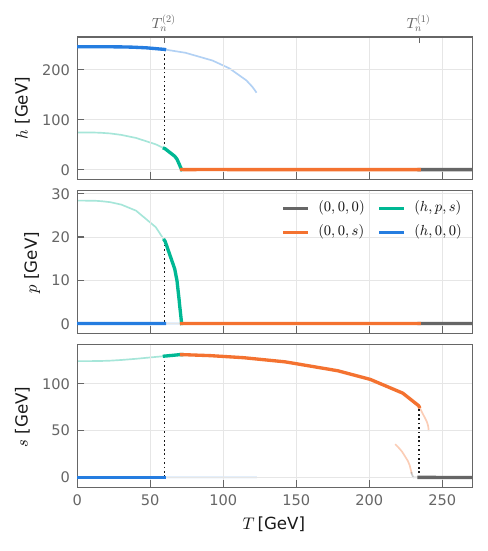}
\caption{\label{fig:phases}Thermal history of BP3. The panels show the
field values $h$, $p$, and $s$ of the phases traced numerically as
functions of the temperature, colored by the type of phase. Thick lines
follow the phases occupied by the Universe, and thin, faded lines show the
other phases. The dotted lines mark the two first-order transitions at the
nucleation temperatures $T_n^{(1)}=234\GeV$ and $T_n^{(2)}=59.8\GeV$.}
\end{figure}

Figure~\ref{fig:phases} illustrates such a multistep history for BP3. It
shows the field values of all phases found by the numerical analysis as
functions of the temperature, and it is worth following the history step
by step. Above $T\simeq235\GeV$ the Universe is in the symmetric phase. At
$T_n^{(1)}=234\GeV$ it tunnels into a singlet phase with $s\simeq76\GeV$.
As the temperature drops further, $s$ grows to about $130\GeV$. At
$T\simeq71\GeV$ the fields $h$ and $p$ turn on continuously, so that the
singlet phase turns into a mixed phase $(h,p,s)$. The strong transition
then takes place at $T_n^{(2)}=59.8\GeV$. The Higgs field jumps from about
42 to $241\GeV$, while $p$ and $s$ drop to zero.

The faded lines in the figure show phases that the Universe does not
occupy, and one of them is instructive. The mixed phase survives as a
local minimum down to $T=0$. Had the final transition failed to nucleate,
the Universe would have remained in this phase. This is precisely the
fate of the trapped points of Sec.~\ref{subsec:res_window}.

The early first-order steps of BP3 and BP4 are extremely weak, with
$\alpha\simeq1\times10^{-4}$. In both cases bubbles nucleate less than
$1.5\GeV$ below the critical temperature, where the two phases are nearly
degenerate and little energy is released. As stated in
Sec.~\ref{subsec:res_histories}, the final transition into the electroweak
phase is by far the strongest step in every case, and it alone determines
the gravitational-wave signal. All transition quantities in
Table~\ref{tab:benchmarks} therefore refer to this final step.

\begin{table*}[t]
\caption{\label{tab:benchmarks}Parameters and predictions of the benchmark
points. The Higgs quartic coupling is fixed by $m_h$ (Sec.~\ref{sec:model}),
and $\lHP3=\lHP2$. The transition quantities refer to the final transition
into the electroweak phase, and the signal-to-noise ratios are for $v_w=1$.
Trapped means that the Universe remains in a phase other than the
electroweak one. The scale variation uses fixed couplings
(Sec.~\ref{subsec:scale}). The relic abundance is $\Omega h^2=0.120$ for
all four points, and $\Omega_Sh^2$ is the abundance that the lightest odd
scalar would have on its own. The ranges of the Yukawa couplings, of
$\mathrm{BR}(\mu\to e\gamma)$, and of $\sigSI$ cover the allowed
configurations of the fermion sector (Sec.~\ref{subsec:nu_lfv}).}
\begin{ruledtabular}
\begin{tabular}{lcccc}
 & BP1 & BP2 & BP3 & BP4 \\
\hline
$\lP,\ \lS$ & 0.37, 1.72 & 1.17, 0.16 & 1.01, 1.06 & 0.81, 1.01 \\
$\lHP1,\ \lHP2$ & $-0.42$, 0.51 & 0.33, 1.64 & $-0.01$, 1.21 & 0.18, 0.40 \\
$\lHS,\ \lPS$ & 1.12, 2.15 & 4.21, 0.28 & 1.54, $-1.45$ & 1.33, $-1.42$ \\
$\kappa$ [GeV] & $-23.1$ & 315.6 & $-110.2$ & 87.9 \\
$\mPsq,\ \mSsq$ [$10^4\,\mathrm{GeV}^2$] & 4.17, $-2.24$ & 4.43, $-0.12$ & 3.94, $-1.74$ & 12.06, $-1.59$ \\
$m_{\eta_1},\ m_{\eta_2}$ [GeV] & 246, 104 & 468, 247 & 347, 145 & 392, 144 \\
$m_A=m_{\phi^\pm}$ [GeV] & 170 & 233 & 197 & 355 \\
$\sin\theta$ & $-0.11$ & 0.64 & $-0.29$ & 0.17 \\
$\Lcut$ [TeV] & 12 & 12 & 81 & 199 \\
\hline
$\Tc,\ \Tn,\ \Tp$ [GeV] & 89.4, 39.3, 38.6 & 127.9, 53.8, 52.8 & 94.4, 59.8, 58.7 & 108.8, 69.9, 68.2 \\
$\alpha$ & 0.42 & 0.27 & 0.10 & 0.067 \\
$\betaH,\ \beta_R/H_*$ & 193, 212 & 112, 138 & 258, 399 & 187, 171 \\
$v_n/T_n$ & 6.2 & 4.3 & 3.3 & 3.4 \\
$f_{\rm peak}$ [mHz] & 1.5 & 1.2 & 3.0 & 2.5 \\
$\OmGW$ at $f_{\rm peak}$ & $7.1\times10^{-12}$ & $7.7\times10^{-12}$ & $1.2\times10^{-13}$ & $6.6\times10^{-14}$ \\
$\SNR$: LISA, DECIGO, BBO & 437, 1857, 7860 & 371, 1395, 5906 & 10, 93, 392 & 6, 40, 168 \\
$\SNR_{\rm DECIGO}$ at $\Tp$ & 1995 & 1534 & 94 & 54 \\
$\SNR_{\rm DECIGO}$ at $Q=v/2$ & 0.4 & $6\times10^{-16}$ & 31 & trapped \\
$\SNR_{\rm DECIGO}$ at $Q=2v$ & trapped & trapped & 560 & 0.06 \\
\hline
lightest odd scalar & $\eta_2$ & $A$, $\phi^\pm$ & $\eta_2$ & $\eta_2$ \\
$m_{\psi_1}$ [GeV], $\Delta$ [\%] & 96.8, 7.8 & 217.6, 7.1 & 132.00, 10.0 & 131.99, 9.2 \\
$\Omega_Sh^2$ & $1.8\times10^{-4}$ & $1.8\times10^{-3}$ & $5.5\times10^{-5}$ & $8.2\times10^{-5}$ \\
$\max|y_{k\alpha}|$ & $1.0\times10^{-5}$--$0.022$ & $8.4\times10^{-6}$--$0.035$ & $7.6\times10^{-6}$--$0.028$ & $1.5\times10^{-5}$--$0.053$ \\
$\mathrm{BR}(\mu\to e\gamma)$ & $5\times10^{-28}$--$1.2\times10^{-13}$ & $3\times10^{-29}$--$9.9\times10^{-14}$ & $2\times10^{-28}$--$1.1\times10^{-13}$ & $1\times10^{-27}$--$1.5\times10^{-13}$ \\
$\sigSI$ [cm$^2$] & $1\times10^{-68}$--$5\times10^{-55}$ & $2\times10^{-68}$--$6\times10^{-53}$ & $1\times10^{-69}$--$1\times10^{-54}$ & $1\times10^{-68}$--$4\times10^{-54}$ \\
\end{tabular}
\end{ruledtabular}
\end{table*}

\subsection{The transition and its robustness}
\label{subsec:bp_transition}

The second block of Table~\ref{tab:benchmarks} lists the properties of
this final transition. BP1 and BP2 are strong transitions, with
$\alpha=0.42$ and $0.27$. They show strong supercooling, with
$\Tn/\Tc\simeq0.4$, and their signal-to-noise ratios at LISA are of
several hundred. BP3 and BP4 are weaker, with $\alpha=0.10$ and $0.067$.
BP3 lies at the edge of the LISA sensitivity, and BP4 is detectable only
by DECIGO and BBO.

The percolation analysis changes these numbers only moderately. The
percolation temperature lies less than $2\GeV$ below $\Tn$ for all four
points, and $\beta_R/H_*$ differs from $\betaH$ by at most $55\%$. As a
result, the DECIGO signal-to-noise ratio at $\Tp$ stays within about
$40\%$ of its value at $\Tn$.

The dependence on the renormalization scale is much stronger. BP1 and BP2
become trapped at $Q=2v$, and at $Q=v/2$ their transitions become too weak
to be detected. This behavior is typical of the strongest signals. Of the
36 shortlisted points detectable by LISA at $Q=v$, 22 are trapped at
$Q=2v$ with fixed couplings, and none keeps a LISA signal at $Q=v/2$. The
reason is that strong supercooling, as in BP1 and BP2, occurs close to
the trapping edge of the vacuum-depth window of
Sec.~\ref{subsec:res_window}. A higher scale makes the singlet vacuum
deeper and pushes such points across this edge, so that they end up
trapped in the way illustrated by Fig.~\ref{fig:phases}. A lower scale
moves them towards weak transitions instead.

The other two points behave differently. BP4 shows the opposite pattern:
it is trapped at $Q=v/2$ and too weak at $Q=2v$. BP3 is the most stable
of our benchmarks. With fixed couplings, it is one of only three
shortlisted points that remain detectable by DECIGO at all three scales,
and the only one of them with a LISA signal at $Q=v$. Its
signal-to-noise ratio at DECIGO still varies strongly, from 31 at
$Q=v/2$ to 560 at $Q=2v$. Even this point, however, is not robust
against the treatment of the couplings: with running couplings, it
becomes trapped at both $Q=v/2$ and $Q=2v$.

These examples make the lesson of Sec.~\ref{subsec:scale} concrete. A
given benchmark point does not keep its signal under a change of scale,
whereas the fraction of parameter points with a detectable signal does.
The benchmarks therefore illustrate what a detectable point looks like
at our reference scale, not where in parameter space such points are
located.

\subsection{Gravitational-wave spectra}
\label{subsec:bp_spectra}

\begin{figure}[t]
\includegraphics[width=\columnwidth]{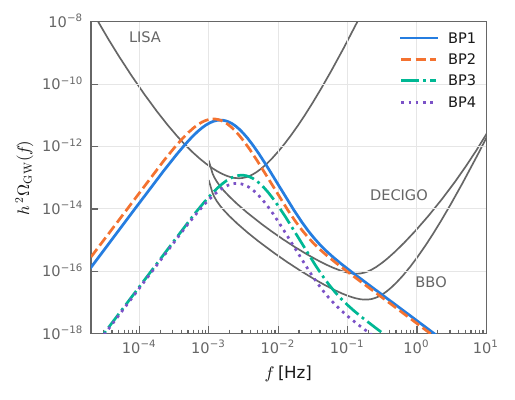}
\caption{\label{fig:bp_gw}Gravitational-wave spectra of the four
benchmark points for $v_w=1$, including sound waves and turbulence and
evaluated at $\Tn$ with $\betaH$ from Eq.~\eqref{eq:beta}. The gray curves
are the power-law-integrated sensitivity curves for $\SNR=10$ of LISA
(3~yr) and of DECIGO and BBO (4~yr each), drawn over the frequency ranges
used in the signal-to-noise calculation.}
\end{figure}

The resulting spectra are shown in Fig.~\ref{fig:bp_gw}. All four are
dominated by sound waves, and they peak at frequencies of a few mHz,
close to the region of best LISA sensitivity. Their peak frequencies
follow from $\betaH$ and $\Tn$ through Eq.~\eqref{eq:fsw}, and their
amplitudes scale as $K^2/(\betaH)$ times the suppression factor $\Upsilon$
of Eq.~\eqref{eq:Upsilon}.

A comparison of BP1 and BP2 is instructive. Their spectra nearly
coincide, although the two points have different histories, different
inert spectra, and different values of $\alpha$. The smaller $\alpha$ of
BP2 is compensated by its slower transition, with $\betaH=112$ instead of
193. This illustrates that the signal depends on the history only through
$\alpha$, $\betaH$, and $\Tn$.

\subsection{Dark matter and lepton flavor violation}
\label{subsec:bp_dm}

The last block of Table~\ref{tab:benchmarks} summarizes the dark-matter
and neutrino sectors. For each point, the relic abundance fixes the mass
of $\psi_1$ a few percent below the lightest odd scalar, with
$\Delta=7$--$10\%$, as found in Sec.~\ref{subsec:fermion_dm}. The
scalar-only abundance $\Omega_Sh^2$ lies between $5\times10^{-5}$ and
$2\times10^{-3}$, far below the observed value. This shows once more that
none of the odd scalars can be the dark matter in this region.

For every point, $\mathrm{BR}(\mu\to e\gamma)$ can lie anywhere from far
below any future sensitivity up to the current MEG~II limit, depending on
the configuration of the fermion sector. The direct-detection cross
section, in contrast, stays below $10^{-52}\,\mathrm{cm}^2$ in all cases.

The benchmarks thus reproduce, point by point, the picture of
Sec.~\ref{sec:dm_nu}. A detectable gravitational-wave signal and the
observed dark-matter abundance are compatible. Among the observables
studied here, lepton flavor violation is the only other one that may
reveal the model.

\section{Summary and conclusions}
\label{sec:conclusions}

In this work we asked whether the scoto-singlet model, which generates
neutrino masses at one loop and contains dark-matter candidates, can also
produce a first-order electroweak phase transition strong enough to leave
an observable gravitational-wave background. To answer this question, we
computed the thermal history with the one-loop effective potential at
finite temperature for a large set of parameter points. Throughout, we
required all couplings to remain perturbative up to $10\TeV$, and we
supplemented random scans with a targeted sampling of the rare region of
strong transitions. For every point with a detectable signal, we then
asked whether the same parameters can account for the dark matter and the
neutrino data, while respecting the bounds from lepton flavor violation.

Our first result concerns the type of transition. Once the couplings are
required to stay perturbative up to $10\TeV$, a direct transition from
the symmetric phase to the electroweak phase is never strong. Every
strong transition that we find proceeds in at least two steps. The
singlet first develops an expectation value, alone or together with the
Higgs field and the neutral component of the inert doublet, and only then
does the Universe tunnel into the electroweak phase. The barrier between
the two minima is already present at tree level. The transition therefore
does not rely on the small cubic terms generated by thermal loops, and it
can be strong for moderate values of the couplings.

The strength of this transition is controlled, to a large extent, by a
single tree-level quantity: the ratio $r$ of the depth of the singlet
vacuum to that of the electroweak vacuum. Strong transitions occur only
within a window of intermediate depths, and $90\%$ of the
DECIGO-detectable points have $0.20<r<0.71$. A shallower singlet vacuum
leads to weak or continuous transitions, while a deeper one traps the
Universe in the intermediate phase.

The random scans also tell us how often such signals occur. In the scans
with a negative singlet mass parameter, about $2.5\%$, $1.2\%$, and
$0.4\%$ of the parameter points give a signal detectable by BBO, DECIGO,
and LISA, respectively, for a wall velocity $v_w=1$. For walls moving
just above the speed of sound, the detectable region grows substantially,
so our default results are conservative in this respect. The properties
of the signal depend neither on which intermediate phase the Universe
passes through nor, on the mass of the inert
doublet, which acts as a spectator during the transition.

We tested these conclusions against the two main approximations of the
calculation. Evaluating the transition at the percolation temperature
instead of the nucleation temperature changes the signal of individual
points only moderately, and it leaves most of them in the same class of
detectability. The dependence on the renormalization scale is much
larger. For individual points, a change of the scale by a factor of two
can strengthen, weaken, or entirely remove the transition. The fraction
of parameter points with a detectable signal, however, changes by less
than a factor of two, while the detectable region moves within the
parameter space. Statements about individual parameter points, including
our benchmark points, are therefore illustrative. The existence of a
detectable region, its size, and the mechanism behind it are robust.

The requirement of a detectable signal has a direct consequence for the
dark matter. In the detectable region, none of the $\Ztwo$-odd scalars
can account for the observed abundance in a standard thermal history.
Their annihilation is too efficient, and when the lightest of them is the
CP-even state $\eta_2$, direct detection excludes it independently of its
abundance. The dark matter must therefore be the lightest fermion
$\psi_1$. Its relic abundance is set by coannihilation with the odd
scalars. This works for 1914 of the 1925 detectable points, and it
requires $\psi_1$ to lie a few percent below the lightest odd scalar,
with a median splitting of $8\%$. Since $\psi_1$ couples to the Standard
Model only through the small Yukawa couplings fixed by the neutrino
masses, its direct-detection cross section is below
$2\times10^{-52}\,\mathrm{cm}^2$, far beyond the reach of any planned
experiment.

The neutrino sector is compatible with every one of these points. The
oscillation data can always be reproduced, and for each point a large
part of the remaining fermion parameters satisfies all bounds on lepton
flavor violation. The decay $\mu\to e\gamma$ provides the strongest
constraint, and it is also the most promising probe of the model. Its
branching ratio can reach the present MEG~II limit, although it has no
lower bound.

Coherent $\mu$--$e$ conversion, by contrast, is suppressed by about two
orders of magnitude relative to the dipole expectation. The suppression
arises because the dipole and non-dipole photon contributions interfere
destructively when the fermion in the loop is lighter than the charged
scalar, which is exactly what the dark-matter requirement enforces. As a
result, a signal in the conversion experiments would require
$\mathrm{BR}(\mu\to e\gamma)$ above $10^{-14}$, while large parts of the
space accessible to MEG~II and Mu3e predict no observable conversion
rate. Finally, the lightest neutrino is massless, the sum of the neutrino
masses is $0.059\,\mathrm{eV}$, and the effective mass for neutrinoless
double-beta decay lies between 1.5 and $3.7\,\mathrm{meV}$, below the
reach of the next generation of experiments.

Taken together, our results show that the scoto-singlet model can connect
three open problems, the origin of neutrino masses, the nature of dark
matter, and the dynamics of the electroweak phase transition, in a
parameter region that future gravitational-wave observatories will
explore.

Several directions would sharpen this picture. A computation of the
bubble-wall velocity would remove a major uncertainty in the predicted
amplitude. A treatment beyond one loop, for example by dimensional
reduction to a three-dimensional effective theory, would reduce the
dependence on the renormalization scale and allow reliable predictions
for individual parameter points. The compressed spectrum required by the
dark matter, with odd scalars only a few percent heavier than $\psi_1$,
suggests searches for soft leptons and missing energy at colliders as a
complementary test. Finally, the strong transitions found here satisfy
$v_n/T_n>1$, so the model is also a natural framework for electroweak
baryogenesis, provided that a sufficient source of CP violation can be
identified.

\begin{acknowledgments}
The work of R.S. is fully supported by the Anusandhan National Research Foundation, Advanced Research Grant (ANRF/ARG/2025/005801/PS). The authors acknowledge the use of Claude Opus 5.5 by Anthropic for assistance with coding and to edit the manuscript for clarity. The contributions have been thoroughly verified by the authors, and the authors take full responsibility for the content of this article.

\end{acknowledgments}

\bibliography{references}

\begin{thebibliography}{100}%
\makeatletter
\providecommand \@ifxundefined [1]{%
 \@ifx{#1\undefined}
}%
\providecommand \@ifnum [1]{%
 \ifnum #1\expandafter \@firstoftwo
 \else \expandafter \@secondoftwo
 \fi
}%
\providecommand \@ifx [1]{%
 \ifx #1\expandafter \@firstoftwo
 \else \expandafter \@secondoftwo
 \fi
}%
\providecommand \natexlab [1]{#1}%
\providecommand \enquote  [1]{``#1''}%
\providecommand \bibnamefont  [1]{#1}%
\providecommand \bibfnamefont [1]{#1}%
\providecommand \citenamefont [1]{#1}%
\providecommand \href@noop [0]{\@secondoftwo}%
\providecommand \href [0]{\begingroup \@sanitize@url \@href}%
\providecommand \@href[1]{\@@startlink{#1}\@@href}%
\providecommand \@@href[1]{\endgroup#1\@@endlink}%
\providecommand \@sanitize@url [0]{\catcode `\\12\catcode `\$12\catcode
  `\&12\catcode `\#12\catcode `\^12\catcode `\_12\catcode `\%12\relax}%
\providecommand \@@startlink[1]{}%
\providecommand \@@endlink[0]{}%
\providecommand \url  [0]{\begingroup\@sanitize@url \@url }%
\providecommand \@url [1]{\endgroup\@href {#1}{\urlprefix }}%
\providecommand \urlprefix  [0]{URL }%
\providecommand \Eprint [0]{\href }%
\providecommand \doibase [0]{https://doi.org/}%
\providecommand \selectlanguage [0]{\@gobble}%
\providecommand \bibinfo  [0]{\@secondoftwo}%
\providecommand \bibfield  [0]{\@secondoftwo}%
\providecommand \translation [1]{[#1]}%
\providecommand \BibitemOpen [0]{}%
\providecommand \bibitemStop [0]{}%
\providecommand \bibitemNoStop [0]{.\EOS\space}%
\providecommand \EOS [0]{\spacefactor3000\relax}%
\providecommand \BibitemShut  [1]{\csname bibitem#1\endcsname}%
\let\auto@bib@innerbib\@empty
\bibitem [{\citenamefont {Kajantie}\ \emph
  {et~al.}(1996{\natexlab{a}})\citenamefont {Kajantie}, \citenamefont {Laine},
  \citenamefont {Rummukainen},\ and\ \citenamefont
  {Shaposhnikov}}]{Kajantie:1996mn}%
  \BibitemOpen
  \bibfield  {author} {\bibinfo {author} {\bibfnamefont {K.}~\bibnamefont
  {Kajantie}}, \bibinfo {author} {\bibfnamefont {M.}~\bibnamefont {Laine}},
  \bibinfo {author} {\bibfnamefont {K.}~\bibnamefont {Rummukainen}},\ and\
  \bibinfo {author} {\bibfnamefont {M.~E.}\ \bibnamefont {Shaposhnikov}},\
  }\bibfield  {title} {\bibinfo {title} {{Is there a~ hot electroweak phase
  transition at $m_H \gtrsim m_W$?}},\ }\href
  {https://doi.org/10.1103/PhysRevLett.77.2887} {\bibfield  {journal} {\bibinfo
   {journal} {Phys. Rev. Lett.}\ }\textbf {\bibinfo {volume} {77}},\ \bibinfo
  {pages} {2887} (\bibinfo {year} {1996}{\natexlab{a}})},\ \Eprint
  {https://arxiv.org/abs/hep-ph/9605288} {arXiv:hep-ph/9605288} \BibitemShut
  {NoStop}%
\bibitem [{\citenamefont {D'Onofrio}\ and\ \citenamefont
  {Rummukainen}(2016)}]{DOnofrio:2015gop}%
  \BibitemOpen
  \bibfield  {author} {\bibinfo {author} {\bibfnamefont {M.}~\bibnamefont
  {D'Onofrio}}\ and\ \bibinfo {author} {\bibfnamefont {K.}~\bibnamefont
  {Rummukainen}},\ }\bibfield  {title} {\bibinfo {title} {{Standard model
  cross-over on the lattice}},\ }\href
  {https://doi.org/10.1103/PhysRevD.93.025003} {\bibfield  {journal} {\bibinfo
  {journal} {Phys. Rev. D}\ }\textbf {\bibinfo {volume} {93}},\ \bibinfo
  {pages} {025003} (\bibinfo {year} {2016})},\ \Eprint
  {https://arxiv.org/abs/1508.07161} {arXiv:1508.07161 [hep-ph]} \BibitemShut
  {NoStop}%
\bibitem [{\citenamefont {Morrissey}\ and\ \citenamefont
  {Ramsey-Musolf}(2012)}]{Morrissey:2012db}%
  \BibitemOpen
  \bibfield  {author} {\bibinfo {author} {\bibfnamefont {D.~E.}\ \bibnamefont
  {Morrissey}}\ and\ \bibinfo {author} {\bibfnamefont {M.~J.}\ \bibnamefont
  {Ramsey-Musolf}},\ }\bibfield  {title} {\bibinfo {title} {{Electroweak
  baryogenesis}},\ }\href {https://doi.org/10.1088/1367-2630/14/12/125003}
  {\bibfield  {journal} {\bibinfo  {journal} {New J. Phys.}\ }\textbf {\bibinfo
  {volume} {14}},\ \bibinfo {pages} {125003} (\bibinfo {year} {2012})},\
  \Eprint {https://arxiv.org/abs/1206.2942} {arXiv:1206.2942 [hep-ph]}
  \BibitemShut {NoStop}%
\bibitem [{\citenamefont {Caprini}\ \emph {et~al.}(2016)\citenamefont {Caprini}
  \emph {et~al.}}]{Caprini:2015zlo}%
  \BibitemOpen
  \bibfield  {author} {\bibinfo {author} {\bibfnamefont {C.}~\bibnamefont
  {Caprini}} \emph {et~al.},\ }\bibfield  {title} {\bibinfo {title} {{Science
  with the space-based interferometer eLISA. II: Gravitational waves from
  cosmological phase transitions}},\ }\href
  {https://doi.org/10.1088/1475-7516/2016/04/001} {\bibfield  {journal}
  {\bibinfo  {journal} {JCAP}\ }\textbf {\bibinfo {volume} {04}},\ \bibinfo
  {pages} {001}},\ \Eprint {https://arxiv.org/abs/1512.06239} {arXiv:1512.06239
  [astro-ph.CO]} \BibitemShut {NoStop}%
\bibitem [{\citenamefont {Caprini}\ \emph {et~al.}(2020)\citenamefont {Caprini}
  \emph {et~al.}}]{Caprini:2019egz}%
  \BibitemOpen
  \bibfield  {author} {\bibinfo {author} {\bibfnamefont {C.}~\bibnamefont
  {Caprini}} \emph {et~al.},\ }\bibfield  {title} {\bibinfo {title} {{Detecting
  gravitational waves from cosmological phase transitions with LISA: an
  update}},\ }\href {https://doi.org/10.1088/1475-7516/2020/03/024} {\bibfield
  {journal} {\bibinfo  {journal} {JCAP}\ }\textbf {\bibinfo {volume} {03}},\
  \bibinfo {pages} {024}},\ \Eprint {https://arxiv.org/abs/1910.13125}
  {arXiv:1910.13125 [astro-ph.CO]} \BibitemShut {NoStop}%
\bibitem [{\citenamefont {Athron}\ \emph {et~al.}(2024)\citenamefont {Athron},
  \citenamefont {Bal{\'a}zs}, \citenamefont {Fowlie}, \citenamefont {Morris},\
  and\ \citenamefont {Wu}}]{Athron:2023xlk}%
  \BibitemOpen
  \bibfield  {author} {\bibinfo {author} {\bibfnamefont {P.}~\bibnamefont
  {Athron}}, \bibinfo {author} {\bibfnamefont {C.}~\bibnamefont {Bal{\'a}zs}},
  \bibinfo {author} {\bibfnamefont {A.}~\bibnamefont {Fowlie}}, \bibinfo
  {author} {\bibfnamefont {L.}~\bibnamefont {Morris}},\ and\ \bibinfo {author}
  {\bibfnamefont {L.}~\bibnamefont {Wu}},\ }\bibfield  {title} {\bibinfo
  {title} {{Cosmological phase transitions: From perturbative particle physics
  to gravitational waves}},\ }\href
  {https://doi.org/10.1016/j.ppnp.2023.104094} {\bibfield  {journal} {\bibinfo
  {journal} {Prog. Part. Nucl. Phys.}\ }\textbf {\bibinfo {volume} {135}},\
  \bibinfo {pages} {104094} (\bibinfo {year} {2024})},\ \Eprint
  {https://arxiv.org/abs/2305.02357} {arXiv:2305.02357 [hep-ph]} \BibitemShut
  {NoStop}%
\bibitem [{\citenamefont {Amaro-Seoane}\ \emph {et~al.}(2017)\citenamefont
  {Amaro-Seoane} \emph {et~al.}}]{LISA:2017pwj}%
  \BibitemOpen
  \bibfield  {author} {\bibinfo {author} {\bibfnamefont {P.}~\bibnamefont
  {Amaro-Seoane}} \emph {et~al.} (\bibinfo {collaboration} {LISA}),\ }\bibfield
   {title} {\bibinfo {title} {{Laser Interferometer Space Antenna}},\
  }\href@noop {} {\  (\bibinfo {year} {2017})},\ \Eprint
  {https://arxiv.org/abs/1702.00786} {arXiv:1702.00786 [astro-ph.IM]}
  \BibitemShut {NoStop}%
\bibitem [{\citenamefont {Seto}\ \emph {et~al.}(2001)\citenamefont {Seto},
  \citenamefont {Kawamura},\ and\ \citenamefont {Nakamura}}]{Seto:2001qf}%
  \BibitemOpen
  \bibfield  {author} {\bibinfo {author} {\bibfnamefont {N.}~\bibnamefont
  {Seto}}, \bibinfo {author} {\bibfnamefont {S.}~\bibnamefont {Kawamura}},\
  and\ \bibinfo {author} {\bibfnamefont {T.}~\bibnamefont {Nakamura}},\
  }\bibfield  {title} {\bibinfo {title} {{Possibility of direct measurement of
  the acceleration of the universe using 0.1-Hz band laser interferometer
  gravitational wave antenna in space}},\ }\href
  {https://doi.org/10.1103/PhysRevLett.87.221103} {\bibfield  {journal}
  {\bibinfo  {journal} {Phys. Rev. Lett.}\ }\textbf {\bibinfo {volume} {87}},\
  \bibinfo {pages} {221103} (\bibinfo {year} {2001})},\ \Eprint
  {https://arxiv.org/abs/astro-ph/0108011} {arXiv:astro-ph/0108011}
  \BibitemShut {NoStop}%
\bibitem [{\citenamefont {Kawamura}\ \emph {et~al.}(2021)\citenamefont
  {Kawamura} \emph {et~al.}}]{Kawamura:2020pcg}%
  \BibitemOpen
  \bibfield  {author} {\bibinfo {author} {\bibfnamefont {S.}~\bibnamefont
  {Kawamura}} \emph {et~al.},\ }\bibfield  {title} {\bibinfo {title} {{Current
  status of space gravitational wave antenna DECIGO and B-DECIGO}},\ }\href
  {https://doi.org/10.1093/ptep/ptab019} {\bibfield  {journal} {\bibinfo
  {journal} {PTEP}\ }\textbf {\bibinfo {volume} {2021}},\ \bibinfo {pages}
  {05A105} (\bibinfo {year} {2021})},\ \Eprint
  {https://arxiv.org/abs/2006.13545} {arXiv:2006.13545 [gr-qc]} \BibitemShut
  {NoStop}%
\bibitem [{\citenamefont {Crowder}\ and\ \citenamefont
  {Cornish}(2005)}]{Crowder:2005nr}%
  \BibitemOpen
  \bibfield  {author} {\bibinfo {author} {\bibfnamefont {J.}~\bibnamefont
  {Crowder}}\ and\ \bibinfo {author} {\bibfnamefont {N.~J.}\ \bibnamefont
  {Cornish}},\ }\bibfield  {title} {\bibinfo {title} {{Beyond LISA: Exploring
  future gravitational wave missions}},\ }\href
  {https://doi.org/10.1103/PhysRevD.72.083005} {\bibfield  {journal} {\bibinfo
  {journal} {Phys. Rev. D}\ }\textbf {\bibinfo {volume} {72}},\ \bibinfo
  {pages} {083005} (\bibinfo {year} {2005})},\ \Eprint
  {https://arxiv.org/abs/gr-qc/0506015} {arXiv:gr-qc/0506015} \BibitemShut
  {NoStop}%
\bibitem [{\citenamefont {Ma}(2006)}]{Ma:2006km}%
  \BibitemOpen
  \bibfield  {author} {\bibinfo {author} {\bibfnamefont {E.}~\bibnamefont
  {Ma}},\ }\bibfield  {title} {\bibinfo {title} {{Verifiable radiative seesaw
  mechanism of neutrino mass and dark matter}},\ }\href
  {https://doi.org/10.1103/PhysRevD.73.077301} {\bibfield  {journal} {\bibinfo
  {journal} {Phys. Rev. D}\ }\textbf {\bibinfo {volume} {73}},\ \bibinfo
  {pages} {077301} (\bibinfo {year} {2006})},\ \Eprint
  {https://arxiv.org/abs/hep-ph/0601225} {arXiv:hep-ph/0601225} \BibitemShut
  {NoStop}%
\bibitem [{\citenamefont {Deshpande}\ and\ \citenamefont
  {Ma}(1978)}]{Deshpande:1977rw}%
  \BibitemOpen
  \bibfield  {author} {\bibinfo {author} {\bibfnamefont {N.~G.}\ \bibnamefont
  {Deshpande}}\ and\ \bibinfo {author} {\bibfnamefont {E.}~\bibnamefont {Ma}},\
  }\bibfield  {title} {\bibinfo {title} {{Pattern of Symmetry Breaking with Two
  Higgs Doublets}},\ }\href {https://doi.org/10.1103/PhysRevD.18.2574}
  {\bibfield  {journal} {\bibinfo  {journal} {Phys. Rev. D}\ }\textbf {\bibinfo
  {volume} {18}},\ \bibinfo {pages} {2574} (\bibinfo {year}
  {1978})}\BibitemShut {NoStop}%
\bibitem [{\citenamefont {Barbieri}\ \emph {et~al.}(2006)\citenamefont
  {Barbieri}, \citenamefont {Hall},\ and\ \citenamefont
  {Rychkov}}]{Barbieri:2006dq}%
  \BibitemOpen
  \bibfield  {author} {\bibinfo {author} {\bibfnamefont {R.}~\bibnamefont
  {Barbieri}}, \bibinfo {author} {\bibfnamefont {L.~J.}\ \bibnamefont {Hall}},\
  and\ \bibinfo {author} {\bibfnamefont {V.~S.}\ \bibnamefont {Rychkov}},\
  }\bibfield  {title} {\bibinfo {title} {{Improved naturalness with a heavy
  Higgs: An Alternative road to LHC physics}},\ }\href
  {https://doi.org/10.1103/PhysRevD.74.015007} {\bibfield  {journal} {\bibinfo
  {journal} {Phys. Rev. D}\ }\textbf {\bibinfo {volume} {74}},\ \bibinfo
  {pages} {015007} (\bibinfo {year} {2006})},\ \Eprint
  {https://arxiv.org/abs/hep-ph/0603188} {arXiv:hep-ph/0603188} \BibitemShut
  {NoStop}%
\bibitem [{\citenamefont {Lopez~Honorez}\ \emph {et~al.}(2007)\citenamefont
  {Lopez~Honorez}, \citenamefont {Nezri}, \citenamefont {Oliver},\ and\
  \citenamefont {Tytgat}}]{LopezHonorez:2006gr}%
  \BibitemOpen
  \bibfield  {author} {\bibinfo {author} {\bibfnamefont {L.}~\bibnamefont
  {Lopez~Honorez}}, \bibinfo {author} {\bibfnamefont {E.}~\bibnamefont
  {Nezri}}, \bibinfo {author} {\bibfnamefont {J.~F.}\ \bibnamefont {Oliver}},\
  and\ \bibinfo {author} {\bibfnamefont {M.~H.~G.}\ \bibnamefont {Tytgat}},\
  }\bibfield  {title} {\bibinfo {title} {{The Inert Doublet Model: An Archetype
  for Dark Matter}},\ }\href {https://doi.org/10.1088/1475-7516/2007/02/028}
  {\bibfield  {journal} {\bibinfo  {journal} {JCAP}\ }\textbf {\bibinfo
  {volume} {02}},\ \bibinfo {pages} {028}},\ \Eprint
  {https://arxiv.org/abs/hep-ph/0612275} {arXiv:hep-ph/0612275} \BibitemShut
  {NoStop}%
\bibitem [{\citenamefont {Beniwal}\ \emph {et~al.}(2020)\citenamefont
  {Beniwal}, \citenamefont {Herrero-Garc{\'\i}a}, \citenamefont {Leerdam},
  \citenamefont {White},\ and\ \citenamefont {Williams}}]{Beniwal:2020hjc}%
  \BibitemOpen
  \bibfield  {author} {\bibinfo {author} {\bibfnamefont {A.}~\bibnamefont
  {Beniwal}}, \bibinfo {author} {\bibfnamefont {J.}~\bibnamefont
  {Herrero-Garc{\'\i}a}}, \bibinfo {author} {\bibfnamefont {N.}~\bibnamefont
  {Leerdam}}, \bibinfo {author} {\bibfnamefont {M.}~\bibnamefont {White}},\
  and\ \bibinfo {author} {\bibfnamefont {A.~G.}\ \bibnamefont {Williams}},\
  }\bibfield  {title} {\bibinfo {title} {{The ScotoSinglet Model: a scalar
  singlet extension of the Scotogenic Model}},\ }\href
  {https://doi.org/10.1007/JHEP06(2021)136} {\bibfield  {journal} {\bibinfo
  {journal} {JHEP}\ }\textbf {\bibinfo {volume} {21}},\ \bibinfo {pages}
  {136}},\ \Eprint {https://arxiv.org/abs/2010.05937} {arXiv:2010.05937
  [hep-ph]} \BibitemShut {NoStop}%
\bibitem [{\citenamefont {Chowdhury}\ \emph {et~al.}(2012)\citenamefont
  {Chowdhury}, \citenamefont {Nemevsek}, \citenamefont {Senjanovic},\ and\
  \citenamefont {Zhang}}]{Chowdhury:2011ga}%
  \BibitemOpen
  \bibfield  {author} {\bibinfo {author} {\bibfnamefont {T.~A.}\ \bibnamefont
  {Chowdhury}}, \bibinfo {author} {\bibfnamefont {M.}~\bibnamefont {Nemevsek}},
  \bibinfo {author} {\bibfnamefont {G.}~\bibnamefont {Senjanovic}},\ and\
  \bibinfo {author} {\bibfnamefont {Y.}~\bibnamefont {Zhang}},\ }\bibfield
  {title} {\bibinfo {title} {{Dark Matter as the Trigger of Strong Electroweak
  Phase Transition}},\ }\href {https://doi.org/10.1088/1475-7516/2012/02/029}
  {\bibfield  {journal} {\bibinfo  {journal} {JCAP}\ }\textbf {\bibinfo
  {volume} {02}},\ \bibinfo {pages} {029}},\ \Eprint
  {https://arxiv.org/abs/1110.5334} {arXiv:1110.5334 [hep-ph]} \BibitemShut
  {NoStop}%
\bibitem [{\citenamefont {Blinov}\ \emph {et~al.}(2015)\citenamefont {Blinov},
  \citenamefont {Profumo},\ and\ \citenamefont {Stefaniak}}]{Blinov:2015vma}%
  \BibitemOpen
  \bibfield  {author} {\bibinfo {author} {\bibfnamefont {N.}~\bibnamefont
  {Blinov}}, \bibinfo {author} {\bibfnamefont {S.}~\bibnamefont {Profumo}},\
  and\ \bibinfo {author} {\bibfnamefont {T.}~\bibnamefont {Stefaniak}},\
  }\bibfield  {title} {\bibinfo {title} {{The Electroweak Phase Transition in
  the Inert Doublet Model}},\ }\href
  {https://doi.org/10.1088/1475-7516/2015/07/028} {\bibfield  {journal}
  {\bibinfo  {journal} {JCAP}\ }\textbf {\bibinfo {volume} {07}},\ \bibinfo
  {pages} {028}},\ \Eprint {https://arxiv.org/abs/1504.05949} {arXiv:1504.05949
  [hep-ph]} \BibitemShut {NoStop}%
\bibitem [{\citenamefont {Benincasa}\ \emph {et~al.}(2022)\citenamefont
  {Benincasa}, \citenamefont {Delle~Rose}, \citenamefont {Kannike},\ and\
  \citenamefont {Marzola}}]{Benincasa:2022elt}%
  \BibitemOpen
  \bibfield  {author} {\bibinfo {author} {\bibfnamefont {N.}~\bibnamefont
  {Benincasa}}, \bibinfo {author} {\bibfnamefont {L.}~\bibnamefont
  {Delle~Rose}}, \bibinfo {author} {\bibfnamefont {K.}~\bibnamefont
  {Kannike}},\ and\ \bibinfo {author} {\bibfnamefont {L.}~\bibnamefont
  {Marzola}},\ }\bibfield  {title} {\bibinfo {title} {{Multi-step phase
  transitions and gravitational waves in the inert doublet model}},\ }\href
  {https://doi.org/10.1088/1475-7516/2022/12/025} {\bibfield  {journal}
  {\bibinfo  {journal} {JCAP}\ }\textbf {\bibinfo {volume} {12}},\ \bibinfo
  {pages} {025}},\ \Eprint {https://arxiv.org/abs/2205.06669} {arXiv:2205.06669
  [hep-ph]} \BibitemShut {NoStop}%
\bibitem [{\citenamefont {Profumo}\ \emph {et~al.}(2007)\citenamefont
  {Profumo}, \citenamefont {Ramsey-Musolf},\ and\ \citenamefont
  {Shaughnessy}}]{Profumo:2007wc}%
  \BibitemOpen
  \bibfield  {author} {\bibinfo {author} {\bibfnamefont {S.}~\bibnamefont
  {Profumo}}, \bibinfo {author} {\bibfnamefont {M.~J.}\ \bibnamefont
  {Ramsey-Musolf}},\ and\ \bibinfo {author} {\bibfnamefont {G.}~\bibnamefont
  {Shaughnessy}},\ }\bibfield  {title} {\bibinfo {title} {{Singlet Higgs
  phenomenology and the electroweak phase transition}},\ }\href
  {https://doi.org/10.1088/1126-6708/2007/08/010} {\bibfield  {journal}
  {\bibinfo  {journal} {JHEP}\ }\textbf {\bibinfo {volume} {08}},\ \bibinfo
  {pages} {010}},\ \Eprint {https://arxiv.org/abs/0705.2425} {arXiv:0705.2425
  [hep-ph]} \BibitemShut {NoStop}%
\bibitem [{\citenamefont {Espinosa}\ \emph {et~al.}(2012)\citenamefont
  {Espinosa}, \citenamefont {Konstandin},\ and\ \citenamefont
  {Riva}}]{Espinosa:2011ax}%
  \BibitemOpen
  \bibfield  {author} {\bibinfo {author} {\bibfnamefont {J.~R.}\ \bibnamefont
  {Espinosa}}, \bibinfo {author} {\bibfnamefont {T.}~\bibnamefont
  {Konstandin}},\ and\ \bibinfo {author} {\bibfnamefont {F.}~\bibnamefont
  {Riva}},\ }\bibfield  {title} {\bibinfo {title} {{Strong Electroweak Phase
  Transitions in the Standard Model with a Singlet}},\ }\href
  {https://doi.org/10.1016/j.nuclphysb.2011.09.010} {\bibfield  {journal}
  {\bibinfo  {journal} {Nucl. Phys. B}\ }\textbf {\bibinfo {volume} {854}},\
  \bibinfo {pages} {592} (\bibinfo {year} {2012})},\ \Eprint
  {https://arxiv.org/abs/1107.5441} {arXiv:1107.5441 [hep-ph]} \BibitemShut
  {NoStop}%
\bibitem [{\citenamefont {Curtin}\ \emph {et~al.}(2014)\citenamefont {Curtin},
  \citenamefont {Meade},\ and\ \citenamefont {Yu}}]{Curtin:2014jma}%
  \BibitemOpen
  \bibfield  {author} {\bibinfo {author} {\bibfnamefont {D.}~\bibnamefont
  {Curtin}}, \bibinfo {author} {\bibfnamefont {P.}~\bibnamefont {Meade}},\ and\
  \bibinfo {author} {\bibfnamefont {C.-T.}\ \bibnamefont {Yu}},\ }\bibfield
  {title} {\bibinfo {title} {{Testing Electroweak Baryogenesis with Future
  Colliders}},\ }\href {https://doi.org/10.1007/JHEP11(2014)127} {\bibfield
  {journal} {\bibinfo  {journal} {JHEP}\ }\textbf {\bibinfo {volume} {11}},\
  \bibinfo {pages} {127}},\ \Eprint {https://arxiv.org/abs/1409.0005}
  {arXiv:1409.0005 [hep-ph]} \BibitemShut {NoStop}%
\bibitem [{\citenamefont {Vaskonen}(2017)}]{Vaskonen:2016yiu}%
  \BibitemOpen
  \bibfield  {author} {\bibinfo {author} {\bibfnamefont {V.}~\bibnamefont
  {Vaskonen}},\ }\bibfield  {title} {\bibinfo {title} {{Electroweak
  baryogenesis and gravitational waves from a real scalar singlet}},\ }\href
  {https://doi.org/10.1103/PhysRevD.95.123515} {\bibfield  {journal} {\bibinfo
  {journal} {Phys. Rev. D}\ }\textbf {\bibinfo {volume} {95}},\ \bibinfo
  {pages} {123515} (\bibinfo {year} {2017})},\ \Eprint
  {https://arxiv.org/abs/1611.02073} {arXiv:1611.02073 [hep-ph]} \BibitemShut
  {NoStop}%
\bibitem [{\citenamefont {Kurup}\ and\ \citenamefont
  {Perelstein}(2017)}]{Kurup:2017dzf}%
  \BibitemOpen
  \bibfield  {author} {\bibinfo {author} {\bibfnamefont {G.}~\bibnamefont
  {Kurup}}\ and\ \bibinfo {author} {\bibfnamefont {M.}~\bibnamefont
  {Perelstein}},\ }\bibfield  {title} {\bibinfo {title} {{Dynamics of
  Electroweak Phase Transition In Singlet-Scalar Extension of the Standard
  Model}},\ }\href {https://doi.org/10.1103/PhysRevD.96.015036} {\bibfield
  {journal} {\bibinfo  {journal} {Phys. Rev. D}\ }\textbf {\bibinfo {volume}
  {96}},\ \bibinfo {pages} {015036} (\bibinfo {year} {2017})},\ \Eprint
  {https://arxiv.org/abs/1704.03381} {arXiv:1704.03381 [hep-ph]} \BibitemShut
  {NoStop}%
\bibitem [{\citenamefont {Beniwal}\ \emph {et~al.}(2017)\citenamefont
  {Beniwal}, \citenamefont {Lewicki}, \citenamefont {Wells}, \citenamefont
  {White},\ and\ \citenamefont {Williams}}]{Beniwal:2017eik}%
  \BibitemOpen
  \bibfield  {author} {\bibinfo {author} {\bibfnamefont {A.}~\bibnamefont
  {Beniwal}}, \bibinfo {author} {\bibfnamefont {M.}~\bibnamefont {Lewicki}},
  \bibinfo {author} {\bibfnamefont {J.~D.}\ \bibnamefont {Wells}}, \bibinfo
  {author} {\bibfnamefont {M.}~\bibnamefont {White}},\ and\ \bibinfo {author}
  {\bibfnamefont {A.~G.}\ \bibnamefont {Williams}},\ }\bibfield  {title}
  {\bibinfo {title} {{Gravitational wave, collider and dark matter signals from
  a scalar singlet electroweak baryogenesis}},\ }\href
  {https://doi.org/10.1007/JHEP08(2017)108} {\bibfield  {journal} {\bibinfo
  {journal} {JHEP}\ }\textbf {\bibinfo {volume} {08}},\ \bibinfo {pages}
  {108}},\ \Eprint {https://arxiv.org/abs/1702.06124} {arXiv:1702.06124
  [hep-ph]} \BibitemShut {NoStop}%
\bibitem [{\citenamefont {Patel}\ and\ \citenamefont
  {Ramsey-Musolf}(2013)}]{Patel:2012pi}%
  \BibitemOpen
  \bibfield  {author} {\bibinfo {author} {\bibfnamefont {H.~H.}\ \bibnamefont
  {Patel}}\ and\ \bibinfo {author} {\bibfnamefont {M.~J.}\ \bibnamefont
  {Ramsey-Musolf}},\ }\bibfield  {title} {\bibinfo {title} {{Stepping Into
  Electroweak Symmetry Breaking: Phase Transitions and Higgs Phenomenology}},\
  }\href {https://doi.org/10.1103/PhysRevD.88.035013} {\bibfield  {journal}
  {\bibinfo  {journal} {Phys. Rev. D}\ }\textbf {\bibinfo {volume} {88}},\
  \bibinfo {pages} {035013} (\bibinfo {year} {2013})},\ \Eprint
  {https://arxiv.org/abs/1212.5652} {arXiv:1212.5652 [hep-ph]} \BibitemShut
  {NoStop}%
\bibitem [{\citenamefont {Borah}\ \emph {et~al.}(2020)\citenamefont {Borah},
  \citenamefont {Dasgupta}, \citenamefont {Fujikura}, \citenamefont {Kang},\
  and\ \citenamefont {Mahanta}}]{Borah:2020wut}%
  \BibitemOpen
  \bibfield  {author} {\bibinfo {author} {\bibfnamefont {D.}~\bibnamefont
  {Borah}}, \bibinfo {author} {\bibfnamefont {A.}~\bibnamefont {Dasgupta}},
  \bibinfo {author} {\bibfnamefont {K.}~\bibnamefont {Fujikura}}, \bibinfo
  {author} {\bibfnamefont {S.~K.}\ \bibnamefont {Kang}},\ and\ \bibinfo
  {author} {\bibfnamefont {D.}~\bibnamefont {Mahanta}},\ }\bibfield  {title}
  {\bibinfo {title} {{Observable Gravitational Waves in Minimal Scotogenic
  Model}},\ }\href {https://doi.org/10.1088/1475-7516/2020/08/046} {\bibfield
  {journal} {\bibinfo  {journal} {JCAP}\ }\textbf {\bibinfo {volume} {08}},\
  \bibinfo {pages} {046}},\ \Eprint {https://arxiv.org/abs/2003.02276}
  {arXiv:2003.02276 [hep-ph]} \BibitemShut {NoStop}%
\bibitem [{\citenamefont {Bian}\ and\ \citenamefont
  {Liu}(2019)}]{Bian:2018bxr}%
  \BibitemOpen
  \bibfield  {author} {\bibinfo {author} {\bibfnamefont {L.}~\bibnamefont
  {Bian}}\ and\ \bibinfo {author} {\bibfnamefont {X.}~\bibnamefont {Liu}},\
  }\bibfield  {title} {\bibinfo {title} {{Two-step strongly first-order
  electroweak phase transition modified FIMP dark matter, gravitational wave
  signals, and the neutrino mass}},\ }\href
  {https://doi.org/10.1103/PhysRevD.99.055003} {\bibfield  {journal} {\bibinfo
  {journal} {Phys. Rev. D}\ }\textbf {\bibinfo {volume} {99}},\ \bibinfo
  {pages} {055003} (\bibinfo {year} {2019})},\ \Eprint
  {https://arxiv.org/abs/1811.03279} {arXiv:1811.03279 [hep-ph]} \BibitemShut
  {NoStop}%
\bibitem [{\citenamefont {Bonilla}\ \emph {et~al.}(2024)\citenamefont
  {Bonilla}, \citenamefont {Carcamo~Hernandez}, \citenamefont {Goncalves},
  \citenamefont {K.~N.}, \citenamefont {Morais},\ and\ \citenamefont
  {Pasechnik}}]{Bonilla:2023aij}%
  \BibitemOpen
  \bibfield  {author} {\bibinfo {author} {\bibfnamefont {C.}~\bibnamefont
  {Bonilla}}, \bibinfo {author} {\bibfnamefont {A.~E.}\ \bibnamefont
  {Carcamo~Hernandez}}, \bibinfo {author} {\bibfnamefont {J.}~\bibnamefont
  {Goncalves}}, \bibinfo {author} {\bibfnamefont {V.}~\bibnamefont {K.~N.}},
  \bibinfo {author} {\bibfnamefont {A.~P.}\ \bibnamefont {Morais}},\ and\
  \bibinfo {author} {\bibfnamefont {R.}~\bibnamefont {Pasechnik}},\ }\bibfield
  {title} {\bibinfo {title} {{Gravitational waves from a scotogenic two-loop
  neutrino mass model}},\ }\href {https://doi.org/10.1103/PhysRevD.109.095022}
  {\bibfield  {journal} {\bibinfo  {journal} {Phys. Rev. D}\ }\textbf {\bibinfo
  {volume} {109}},\ \bibinfo {pages} {095022} (\bibinfo {year} {2024})},\
  \Eprint {https://arxiv.org/abs/2305.01964} {arXiv:2305.01964 [hep-ph]}
  \BibitemShut {NoStop}%
\bibitem [{\citenamefont {Naik}\ and\ \citenamefont
  {Chaudhuri}(2026)}]{Naik:2026nyz}%
  \BibitemOpen
  \bibfield  {author} {\bibinfo {author} {\bibfnamefont {D.~D.}\ \bibnamefont
  {Naik}}\ and\ \bibinfo {author} {\bibfnamefont {A.}~\bibnamefont
  {Chaudhuri}},\ }\bibfield  {title} {\bibinfo {title} {{Two-Component Dark
  Matter and Strongly First-Order Electroweak Phase Transition via a Two-Step
  Mechanism in the Inert Doublet plus Real Singlet Model}},\ }\href@noop {} {\
  (\bibinfo {year} {2026})},\ \Eprint {https://arxiv.org/abs/2610.28014}
  {arXiv:2610.28014 [hep-ph]} \BibitemShut {NoStop}%
\bibitem [{\citenamefont {Croon}\ \emph {et~al.}(2021)\citenamefont {Croon},
  \citenamefont {Gould}, \citenamefont {Schicho}, \citenamefont {Tenkanen},\
  and\ \citenamefont {White}}]{Croon:2020cgk}%
  \BibitemOpen
  \bibfield  {author} {\bibinfo {author} {\bibfnamefont {D.}~\bibnamefont
  {Croon}}, \bibinfo {author} {\bibfnamefont {O.}~\bibnamefont {Gould}},
  \bibinfo {author} {\bibfnamefont {P.}~\bibnamefont {Schicho}}, \bibinfo
  {author} {\bibfnamefont {T.~V.~I.}\ \bibnamefont {Tenkanen}},\ and\ \bibinfo
  {author} {\bibfnamefont {G.}~\bibnamefont {White}},\ }\bibfield  {title}
  {\bibinfo {title} {{Theoretical uncertainties for cosmological first-order
  phase transitions}},\ }\href {https://doi.org/10.1007/JHEP04(2021)055}
  {\bibfield  {journal} {\bibinfo  {journal} {JHEP}\ }\textbf {\bibinfo
  {volume} {04}},\ \bibinfo {pages} {055}},\ \Eprint
  {https://arxiv.org/abs/2009.10080} {arXiv:2009.10080 [hep-ph]} \BibitemShut
  {NoStop}%
\bibitem [{\citenamefont {Caron}\ \emph {et~al.}(2019)\citenamefont {Caron},
  \citenamefont {Heskes}, \citenamefont {Otten},\ and\ \citenamefont
  {Stienen}}]{Caron:2019xkx}%
  \BibitemOpen
  \bibfield  {author} {\bibinfo {author} {\bibfnamefont {S.}~\bibnamefont
  {Caron}}, \bibinfo {author} {\bibfnamefont {T.}~\bibnamefont {Heskes}},
  \bibinfo {author} {\bibfnamefont {S.}~\bibnamefont {Otten}},\ and\ \bibinfo
  {author} {\bibfnamefont {B.}~\bibnamefont {Stienen}},\ }\bibfield  {title}
  {\bibinfo {title} {{Constraining the Parameters of High-Dimensional Models
  with Active Learning}},\ }\href
  {https://doi.org/10.1140/epjc/s10052-019-7437-5} {\bibfield  {journal}
  {\bibinfo  {journal} {Eur. Phys. J. C}\ }\textbf {\bibinfo {volume} {79}},\
  \bibinfo {pages} {944} (\bibinfo {year} {2019})},\ \Eprint
  {https://arxiv.org/abs/1905.08628} {arXiv:1905.08628 [cs.LG]} \BibitemShut
  {NoStop}%
\bibitem [{\citenamefont {Casas}\ and\ \citenamefont
  {Ibarra}(2001)}]{Casas:2001sr}%
  \BibitemOpen
  \bibfield  {author} {\bibinfo {author} {\bibfnamefont {J.~A.}\ \bibnamefont
  {Casas}}\ and\ \bibinfo {author} {\bibfnamefont {A.}~\bibnamefont {Ibarra}},\
  }\bibfield  {title} {\bibinfo {title} {{Oscillating neutrinos and $\mu \to e,
  \gamma$}},\ }\href {https://doi.org/10.1016/S0550-3213(01)00475-8} {\bibfield
   {journal} {\bibinfo  {journal} {Nucl. Phys. B}\ }\textbf {\bibinfo {volume}
  {618}},\ \bibinfo {pages} {171} (\bibinfo {year} {2001})},\ \Eprint
  {https://arxiv.org/abs/hep-ph/0103065} {arXiv:hep-ph/0103065} \BibitemShut
  {NoStop}%
\bibitem [{\citenamefont {Navas}\ \emph {et~al.}(2024)\citenamefont {Navas}
  \emph {et~al.}}]{ParticleDataGroup:2024cfk}%
  \BibitemOpen
  \bibfield  {author} {\bibinfo {author} {\bibfnamefont {S.}~\bibnamefont
  {Navas}} \emph {et~al.} (\bibinfo {collaboration} {Particle Data Group}),\
  }\bibfield  {title} {\bibinfo {title} {{Review of particle physics}},\ }\href
  {https://doi.org/10.1103/PhysRevD.110.030001} {\bibfield  {journal} {\bibinfo
   {journal} {Phys. Rev. D}\ }\textbf {\bibinfo {volume} {110}},\ \bibinfo
  {pages} {030001} (\bibinfo {year} {2024})}\BibitemShut {NoStop}%
\bibitem [{\citenamefont {Esteban}\ \emph {et~al.}(2024)\citenamefont
  {Esteban}, \citenamefont {Gonzalez-Garcia}, \citenamefont {Maltoni},
  \citenamefont {Martinez-Soler}, \citenamefont {Pinheiro},\ and\ \citenamefont
  {Schwetz}}]{Esteban:2024eli}%
  \BibitemOpen
  \bibfield  {author} {\bibinfo {author} {\bibfnamefont {I.}~\bibnamefont
  {Esteban}}, \bibinfo {author} {\bibfnamefont {M.~C.}\ \bibnamefont
  {Gonzalez-Garcia}}, \bibinfo {author} {\bibfnamefont {M.}~\bibnamefont
  {Maltoni}}, \bibinfo {author} {\bibfnamefont {I.}~\bibnamefont
  {Martinez-Soler}}, \bibinfo {author} {\bibfnamefont {J.~P.}\ \bibnamefont
  {Pinheiro}},\ and\ \bibinfo {author} {\bibfnamefont {T.}~\bibnamefont
  {Schwetz}},\ }\bibfield  {title} {\bibinfo {title} {{NuFit-6.0: updated
  global analysis of three-flavor neutrino oscillations}},\ }\href
  {https://doi.org/10.1007/JHEP12(2024)216} {\bibfield  {journal} {\bibinfo
  {journal} {JHEP}\ }\textbf {\bibinfo {volume} {12}},\ \bibinfo {pages}
  {216}},\ \Eprint {https://arxiv.org/abs/2410.05380} {arXiv:2410.05380
  [hep-ph]} \BibitemShut {NoStop}%
\bibitem [{\citenamefont {Kannike}(2012)}]{Kannike:2012pe}%
  \BibitemOpen
  \bibfield  {author} {\bibinfo {author} {\bibfnamefont {K.}~\bibnamefont
  {Kannike}},\ }\bibfield  {title} {\bibinfo {title} {{Vacuum Stability
  Conditions From Copositivity Criteria}},\ }\href
  {https://doi.org/10.1140/epjc/s10052-012-2093-z} {\bibfield  {journal}
  {\bibinfo  {journal} {Eur. Phys. J. C}\ }\textbf {\bibinfo {volume} {72}},\
  \bibinfo {pages} {2093} (\bibinfo {year} {2012})},\ \Eprint
  {https://arxiv.org/abs/1205.3781} {arXiv:1205.3781 [hep-ph]} \BibitemShut
  {NoStop}%
\bibitem [{\citenamefont {Lee}\ \emph {et~al.}(1977)\citenamefont {Lee},
  \citenamefont {Quigg},\ and\ \citenamefont {Thacker}}]{Lee:1977eg}%
  \BibitemOpen
  \bibfield  {author} {\bibinfo {author} {\bibfnamefont {B.~W.}\ \bibnamefont
  {Lee}}, \bibinfo {author} {\bibfnamefont {C.}~\bibnamefont {Quigg}},\ and\
  \bibinfo {author} {\bibfnamefont {H.~B.}\ \bibnamefont {Thacker}},\
  }\bibfield  {title} {\bibinfo {title} {{Weak Interactions at Very
  High-Energies: The Role of the Higgs Boson Mass}},\ }\href
  {https://doi.org/10.1103/PhysRevD.16.1519} {\bibfield  {journal} {\bibinfo
  {journal} {Phys. Rev. D}\ }\textbf {\bibinfo {volume} {16}},\ \bibinfo
  {pages} {1519} (\bibinfo {year} {1977})}\BibitemShut {NoStop}%
\bibitem [{\citenamefont {Ginzburg}\ and\ \citenamefont
  {Ivanov}(2005)}]{Ginzburg:2005dt}%
  \BibitemOpen
  \bibfield  {author} {\bibinfo {author} {\bibfnamefont {I.~F.}\ \bibnamefont
  {Ginzburg}}\ and\ \bibinfo {author} {\bibfnamefont {I.~P.}\ \bibnamefont
  {Ivanov}},\ }\bibfield  {title} {\bibinfo {title} {{Tree-level unitarity
  constraints in the most general 2HDM}},\ }\href
  {https://doi.org/10.1103/PhysRevD.72.115010} {\bibfield  {journal} {\bibinfo
  {journal} {Phys. Rev. D}\ }\textbf {\bibinfo {volume} {72}},\ \bibinfo
  {pages} {115010} (\bibinfo {year} {2005})},\ \Eprint
  {https://arxiv.org/abs/hep-ph/0508020} {arXiv:hep-ph/0508020} \BibitemShut
  {NoStop}%
\bibitem [{\citenamefont {Buttazzo}\ \emph {et~al.}(2013)\citenamefont
  {Buttazzo}, \citenamefont {Degrassi}, \citenamefont {Giardino}, \citenamefont
  {Giudice}, \citenamefont {Sala}, \citenamefont {Salvio},\ and\ \citenamefont
  {Strumia}}]{Buttazzo:2013uya}%
  \BibitemOpen
  \bibfield  {author} {\bibinfo {author} {\bibfnamefont {D.}~\bibnamefont
  {Buttazzo}}, \bibinfo {author} {\bibfnamefont {G.}~\bibnamefont {Degrassi}},
  \bibinfo {author} {\bibfnamefont {P.~P.}\ \bibnamefont {Giardino}}, \bibinfo
  {author} {\bibfnamefont {G.~F.}\ \bibnamefont {Giudice}}, \bibinfo {author}
  {\bibfnamefont {F.}~\bibnamefont {Sala}}, \bibinfo {author} {\bibfnamefont
  {A.}~\bibnamefont {Salvio}},\ and\ \bibinfo {author} {\bibfnamefont
  {A.}~\bibnamefont {Strumia}},\ }\bibfield  {title} {\bibinfo {title}
  {{Investigating the near-criticality of the Higgs boson}},\ }\href
  {https://doi.org/10.1007/JHEP12(2013)089} {\bibfield  {journal} {\bibinfo
  {journal} {JHEP}\ }\textbf {\bibinfo {volume} {12}},\ \bibinfo {pages}
  {089}},\ \Eprint {https://arxiv.org/abs/1307.3536} {arXiv:1307.3536 [hep-ph]}
  \BibitemShut {NoStop}%
\bibitem [{\citenamefont {Pierce}\ and\ \citenamefont
  {Thaler}(2007)}]{Pierce:2007ut}%
  \BibitemOpen
  \bibfield  {author} {\bibinfo {author} {\bibfnamefont {A.}~\bibnamefont
  {Pierce}}\ and\ \bibinfo {author} {\bibfnamefont {J.}~\bibnamefont
  {Thaler}},\ }\bibfield  {title} {\bibinfo {title} {{Natural Dark Matter from
  an Unnatural Higgs Boson and New Colored Particles at the TeV Scale}},\
  }\href {https://doi.org/10.1088/1126-6708/2007/08/026} {\bibfield  {journal}
  {\bibinfo  {journal} {JHEP}\ }\textbf {\bibinfo {volume} {08}},\ \bibinfo
  {pages} {026}},\ \Eprint {https://arxiv.org/abs/hep-ph/0703056}
  {arXiv:hep-ph/0703056} \BibitemShut {NoStop}%
\bibitem [{\citenamefont {Lundstrom}\ \emph {et~al.}(2009)\citenamefont
  {Lundstrom}, \citenamefont {Gustafsson},\ and\ \citenamefont
  {Edsjo}}]{Lundstrom:2008ai}%
  \BibitemOpen
  \bibfield  {author} {\bibinfo {author} {\bibfnamefont {E.}~\bibnamefont
  {Lundstrom}}, \bibinfo {author} {\bibfnamefont {M.}~\bibnamefont
  {Gustafsson}},\ and\ \bibinfo {author} {\bibfnamefont {J.}~\bibnamefont
  {Edsjo}},\ }\bibfield  {title} {\bibinfo {title} {{The Inert Doublet Model
  and LEP II Limits}},\ }\href {https://doi.org/10.1103/PhysRevD.79.035013}
  {\bibfield  {journal} {\bibinfo  {journal} {Phys. Rev. D}\ }\textbf {\bibinfo
  {volume} {79}},\ \bibinfo {pages} {035013} (\bibinfo {year} {2009})},\
  \Eprint {https://arxiv.org/abs/0810.3924} {arXiv:0810.3924 [hep-ph]}
  \BibitemShut {NoStop}%
\bibitem [{\citenamefont {Aad}\ \emph {et~al.}(2023)\citenamefont {Aad} \emph
  {et~al.}}]{ATLAS:2023tkt}%
  \BibitemOpen
  \bibfield  {author} {\bibinfo {author} {\bibfnamefont {G.}~\bibnamefont
  {Aad}} \emph {et~al.} (\bibinfo {collaboration} {ATLAS}),\ }\bibfield
  {title} {\bibinfo {title} {{Combination of searches for invisible decays of
  the Higgs boson using 139 fb{\ensuremath{-}}1 of proton-proton collision data
  at s=13 TeV collected with the ATLAS experiment}},\ }\href
  {https://doi.org/10.1016/j.physletb.2023.137963} {\bibfield  {journal}
  {\bibinfo  {journal} {Phys. Lett. B}\ }\textbf {\bibinfo {volume} {842}},\
  \bibinfo {pages} {137963} (\bibinfo {year} {2023})},\ \Eprint
  {https://arxiv.org/abs/2301.10731} {arXiv:2301.10731 [hep-ex]} \BibitemShut
  {NoStop}%
\bibitem [{\citenamefont {Djouadi}(2008)}]{Djouadi:2005gi}%
  \BibitemOpen
  \bibfield  {author} {\bibinfo {author} {\bibfnamefont {A.}~\bibnamefont
  {Djouadi}},\ }\bibfield  {title} {\bibinfo {title} {{The Anatomy of
  electro-weak symmetry breaking. I: The Higgs boson in the standard model}},\
  }\href {https://doi.org/10.1016/j.physrep.2007.10.004} {\bibfield  {journal}
  {\bibinfo  {journal} {Phys. Rept.}\ }\textbf {\bibinfo {volume} {457}},\
  \bibinfo {pages} {1} (\bibinfo {year} {2008})},\ \Eprint
  {https://arxiv.org/abs/hep-ph/0503172} {arXiv:hep-ph/0503172} \BibitemShut
  {NoStop}%
\bibitem [{\citenamefont {Peskin}\ and\ \citenamefont
  {Takeuchi}(1992)}]{Peskin:1991sw}%
  \BibitemOpen
  \bibfield  {author} {\bibinfo {author} {\bibfnamefont {M.~E.}\ \bibnamefont
  {Peskin}}\ and\ \bibinfo {author} {\bibfnamefont {T.}~\bibnamefont
  {Takeuchi}},\ }\bibfield  {title} {\bibinfo {title} {{Estimation of oblique
  electroweak corrections}},\ }\href {https://doi.org/10.1103/PhysRevD.46.381}
  {\bibfield  {journal} {\bibinfo  {journal} {Phys. Rev. D}\ }\textbf {\bibinfo
  {volume} {46}},\ \bibinfo {pages} {381} (\bibinfo {year} {1992})}\BibitemShut
  {NoStop}%
\bibitem [{\citenamefont {Fischer}\ \emph {et~al.}(2026)\citenamefont
  {Fischer}, \citenamefont {Haller}, \citenamefont {Hoecker}, \citenamefont
  {Kogler}, \citenamefont {Labe}, \citenamefont {M{\"o}nig}, \citenamefont
  {Schwarz},\ and\ \citenamefont {Stelzer}}]{Fischer:2026bka}%
  \BibitemOpen
  \bibfield  {author} {\bibinfo {author} {\bibfnamefont {Y.}~\bibnamefont
  {Fischer}}, \bibinfo {author} {\bibfnamefont {J.}~\bibnamefont {Haller}},
  \bibinfo {author} {\bibfnamefont {A.}~\bibnamefont {Hoecker}}, \bibinfo
  {author} {\bibfnamefont {R.}~\bibnamefont {Kogler}}, \bibinfo {author}
  {\bibfnamefont {F.}~\bibnamefont {Labe}}, \bibinfo {author} {\bibfnamefont
  {K.}~\bibnamefont {M{\"o}nig}}, \bibinfo {author} {\bibfnamefont
  {D.}~\bibnamefont {Schwarz}},\ and\ \bibinfo {author} {\bibfnamefont
  {J.}~\bibnamefont {Stelzer}} (\bibinfo {collaboration} {Gfitter Group}),\
  }\bibfield  {title} {\bibinfo {title} {{The Higgs boson through the lens of
  electroweak precision data}},\ }\href@noop {} {\  (\bibinfo {year} {2026})},\
  \Eprint {https://arxiv.org/abs/2607.09861} {arXiv:2607.09861 [hep-ph]}
  \BibitemShut {NoStop}%
\bibitem [{\citenamefont {Coleman}\ and\ \citenamefont
  {Weinberg}(1973)}]{Coleman:1973jx}%
  \BibitemOpen
  \bibfield  {author} {\bibinfo {author} {\bibfnamefont {S.~R.}\ \bibnamefont
  {Coleman}}\ and\ \bibinfo {author} {\bibfnamefont {E.~J.}\ \bibnamefont
  {Weinberg}},\ }\bibfield  {title} {\bibinfo {title} {{Radiative Corrections
  as the Origin of Spontaneous Symmetry Breaking}},\ }\href
  {https://doi.org/10.1103/PhysRevD.7.1888} {\bibfield  {journal} {\bibinfo
  {journal} {Phys. Rev. D}\ }\textbf {\bibinfo {volume} {7}},\ \bibinfo {pages}
  {1888} (\bibinfo {year} {1973})}\BibitemShut {NoStop}%
\bibitem [{\citenamefont {Dolan}\ and\ \citenamefont
  {Jackiw}(1974)}]{Dolan:1973qd}%
  \BibitemOpen
  \bibfield  {author} {\bibinfo {author} {\bibfnamefont {L.}~\bibnamefont
  {Dolan}}\ and\ \bibinfo {author} {\bibfnamefont {R.}~\bibnamefont {Jackiw}},\
  }\bibfield  {title} {\bibinfo {title} {{Symmetry Behavior at Finite
  Temperature}},\ }\href {https://doi.org/10.1103/PhysRevD.9.3320} {\bibfield
  {journal} {\bibinfo  {journal} {Phys. Rev. D}\ }\textbf {\bibinfo {volume}
  {9}},\ \bibinfo {pages} {3320} (\bibinfo {year} {1974})}\BibitemShut
  {NoStop}%
\bibitem [{\citenamefont {Quiros}(1999)}]{Quiros:1999jp}%
  \BibitemOpen
  \bibfield  {author} {\bibinfo {author} {\bibfnamefont {M.}~\bibnamefont
  {Quiros}},\ }\bibfield  {title} {\bibinfo {title} {{Finite temperature field
  theory and phase transitions}},\ }in\ \href@noop {} {\emph {\bibinfo
  {booktitle} {{ICTP Summer School in High-Energy Physics and Cosmology}}}}\
  (\bibinfo {year} {1999})\ pp.\ \bibinfo {pages} {187--259},\ \Eprint
  {https://arxiv.org/abs/hep-ph/9901312} {arXiv:hep-ph/9901312} \BibitemShut
  {NoStop}%
\bibitem [{\citenamefont {Martin}(2014)}]{Martin:2014bca}%
  \BibitemOpen
  \bibfield  {author} {\bibinfo {author} {\bibfnamefont {S.~P.}\ \bibnamefont
  {Martin}},\ }\bibfield  {title} {\bibinfo {title} {{Taming the Goldstone
  contributions to the effective potential}},\ }\href
  {https://doi.org/10.1103/PhysRevD.90.016013} {\bibfield  {journal} {\bibinfo
  {journal} {Phys. Rev. D}\ }\textbf {\bibinfo {volume} {90}},\ \bibinfo
  {pages} {016013} (\bibinfo {year} {2014})},\ \Eprint
  {https://arxiv.org/abs/1406.2355} {arXiv:1406.2355 [hep-ph]} \BibitemShut
  {NoStop}%
\bibitem [{\citenamefont {Elias-Miro}\ \emph {et~al.}(2014)\citenamefont
  {Elias-Miro}, \citenamefont {Espinosa},\ and\ \citenamefont
  {Konstandin}}]{Elias-Miro:2014pca}%
  \BibitemOpen
  \bibfield  {author} {\bibinfo {author} {\bibfnamefont {J.}~\bibnamefont
  {Elias-Miro}}, \bibinfo {author} {\bibfnamefont {J.~R.}\ \bibnamefont
  {Espinosa}},\ and\ \bibinfo {author} {\bibfnamefont {T.}~\bibnamefont
  {Konstandin}},\ }\bibfield  {title} {\bibinfo {title} {{Taming Infrared
  Divergences in the Effective Potential}},\ }\href
  {https://doi.org/10.1007/JHEP08(2014)034} {\bibfield  {journal} {\bibinfo
  {journal} {JHEP}\ }\textbf {\bibinfo {volume} {08}},\ \bibinfo {pages}
  {034}},\ \Eprint {https://arxiv.org/abs/1406.2652} {arXiv:1406.2652 [hep-ph]}
  \BibitemShut {NoStop}%
\bibitem [{\citenamefont {Parwani}(1992)}]{Parwani:1991gq}%
  \BibitemOpen
  \bibfield  {author} {\bibinfo {author} {\bibfnamefont {R.~R.}\ \bibnamefont
  {Parwani}},\ }\bibfield  {title} {\bibinfo {title} {{Resummation in a hot
  scalar field theory}},\ }\href {https://doi.org/10.1103/PhysRevD.45.4695}
  {\bibfield  {journal} {\bibinfo  {journal} {Phys. Rev. D}\ }\textbf {\bibinfo
  {volume} {45}},\ \bibinfo {pages} {4695} (\bibinfo {year} {1992})},\ \bibinfo
  {note} {[Erratum: Phys.Rev.D 48, 5965 (1993)]},\ \Eprint
  {https://arxiv.org/abs/hep-ph/9204216} {arXiv:hep-ph/9204216} \BibitemShut
  {NoStop}%
\bibitem [{\citenamefont {Arnold}\ and\ \citenamefont
  {Espinosa}(1993)}]{Arnold:1992rz}%
  \BibitemOpen
  \bibfield  {author} {\bibinfo {author} {\bibfnamefont {P.~B.}\ \bibnamefont
  {Arnold}}\ and\ \bibinfo {author} {\bibfnamefont {O.}~\bibnamefont
  {Espinosa}},\ }\bibfield  {title} {\bibinfo {title} {{The Effective potential
  and first order phase transitions: Beyond leading-order}},\ }\href
  {https://doi.org/10.1103/PhysRevD.47.3546} {\bibfield  {journal} {\bibinfo
  {journal} {Phys. Rev. D}\ }\textbf {\bibinfo {volume} {47}},\ \bibinfo
  {pages} {3546} (\bibinfo {year} {1993})},\ \bibinfo {note} {[Erratum:
  Phys.Rev.D 50, 6662 (1994)]},\ \Eprint {https://arxiv.org/abs/hep-ph/9212235}
  {arXiv:hep-ph/9212235} \BibitemShut {NoStop}%
\bibitem [{\citenamefont {Curtin}\ \emph {et~al.}(2018)\citenamefont {Curtin},
  \citenamefont {Meade},\ and\ \citenamefont {Ramani}}]{Curtin:2016urg}%
  \BibitemOpen
  \bibfield  {author} {\bibinfo {author} {\bibfnamefont {D.}~\bibnamefont
  {Curtin}}, \bibinfo {author} {\bibfnamefont {P.}~\bibnamefont {Meade}},\ and\
  \bibinfo {author} {\bibfnamefont {H.}~\bibnamefont {Ramani}},\ }\bibfield
  {title} {\bibinfo {title} {{Thermal Resummation and Phase Transitions}},\
  }\href {https://doi.org/10.1140/epjc/s10052-018-6268-0} {\bibfield  {journal}
  {\bibinfo  {journal} {Eur. Phys. J. C}\ }\textbf {\bibinfo {volume} {78}},\
  \bibinfo {pages} {787} (\bibinfo {year} {2018})},\ \Eprint
  {https://arxiv.org/abs/1612.00466} {arXiv:1612.00466 [hep-ph]} \BibitemShut
  {NoStop}%
\bibitem [{\citenamefont {Patel}\ and\ \citenamefont
  {Ramsey-Musolf}(2011)}]{Patel:2011th}%
  \BibitemOpen
  \bibfield  {author} {\bibinfo {author} {\bibfnamefont {H.~H.}\ \bibnamefont
  {Patel}}\ and\ \bibinfo {author} {\bibfnamefont {M.~J.}\ \bibnamefont
  {Ramsey-Musolf}},\ }\bibfield  {title} {\bibinfo {title} {{Baryon Washout,
  Electroweak Phase Transition, and Perturbation Theory}},\ }\href
  {https://doi.org/10.1007/JHEP07(2011)029} {\bibfield  {journal} {\bibinfo
  {journal} {JHEP}\ }\textbf {\bibinfo {volume} {07}},\ \bibinfo {pages}
  {029}},\ \Eprint {https://arxiv.org/abs/1101.4665} {arXiv:1101.4665 [hep-ph]}
  \BibitemShut {NoStop}%
\bibitem [{\citenamefont {Wainwright}(2012)}]{Wainwright:2011kj}%
  \BibitemOpen
  \bibfield  {author} {\bibinfo {author} {\bibfnamefont {C.~L.}\ \bibnamefont
  {Wainwright}},\ }\bibfield  {title} {\bibinfo {title} {{CosmoTransitions:
  Computing Cosmological Phase Transition Temperatures and Bubble Profiles with
  Multiple Fields}},\ }\href {https://doi.org/10.1016/j.cpc.2012.04.004}
  {\bibfield  {journal} {\bibinfo  {journal} {Comput. Phys. Commun.}\ }\textbf
  {\bibinfo {volume} {183}},\ \bibinfo {pages} {2006} (\bibinfo {year}
  {2012})},\ \Eprint {https://arxiv.org/abs/1109.4189} {arXiv:1109.4189
  [hep-ph]} \BibitemShut {NoStop}%
\bibitem [{\citenamefont {Blasi}\ and\ \citenamefont
  {Mariotti}(2022)}]{Blasi:2022woz}%
  \BibitemOpen
  \bibfield  {author} {\bibinfo {author} {\bibfnamefont {S.}~\bibnamefont
  {Blasi}}\ and\ \bibinfo {author} {\bibfnamefont {A.}~\bibnamefont
  {Mariotti}},\ }\bibfield  {title} {\bibinfo {title} {{Domain Walls Seeding
  the Electroweak Phase Transition}},\ }\href
  {https://doi.org/10.1103/PhysRevLett.129.261303} {\bibfield  {journal}
  {\bibinfo  {journal} {Phys. Rev. Lett.}\ }\textbf {\bibinfo {volume} {129}},\
  \bibinfo {pages} {261303} (\bibinfo {year} {2022})},\ \Eprint
  {https://arxiv.org/abs/2203.16450} {arXiv:2203.16450 [hep-ph]} \BibitemShut
  {NoStop}%
\bibitem [{\citenamefont {Linde}(1983)}]{Linde:1981zj}%
  \BibitemOpen
  \bibfield  {author} {\bibinfo {author} {\bibfnamefont {A.~D.}\ \bibnamefont
  {Linde}},\ }\bibfield  {title} {\bibinfo {title} {{Decay of the False Vacuum
  at Finite Temperature}},\ }\href
  {https://doi.org/10.1016/0550-3213(83)90072-X} {\bibfield  {journal}
  {\bibinfo  {journal} {Nucl. Phys. B}\ }\textbf {\bibinfo {volume} {216}},\
  \bibinfo {pages} {421} (\bibinfo {year} {1983})},\ \bibinfo {note} {[Erratum:
  Nucl.Phys.B 223, 544 (1983)]}\BibitemShut {NoStop}%
\bibitem [{\citenamefont {Giese}\ \emph {et~al.}(2020)\citenamefont {Giese},
  \citenamefont {Konstandin},\ and\ \citenamefont {van~de
  Vis}}]{Giese:2020rtr}%
  \BibitemOpen
  \bibfield  {author} {\bibinfo {author} {\bibfnamefont {F.}~\bibnamefont
  {Giese}}, \bibinfo {author} {\bibfnamefont {T.}~\bibnamefont {Konstandin}},\
  and\ \bibinfo {author} {\bibfnamefont {J.}~\bibnamefont {van~de Vis}},\
  }\bibfield  {title} {\bibinfo {title} {{Model-independent energy budget of
  cosmological first-order phase transitions{\textemdash}A sound argument to go
  beyond the bag model}},\ }\href
  {https://doi.org/10.1088/1475-7516/2020/07/057} {\bibfield  {journal}
  {\bibinfo  {journal} {JCAP}\ }\textbf {\bibinfo {volume} {07}}\bibfield
  {number} {\bibinfo  {number} { (07)},\ \bibinfo {pages} {057}},\ }\Eprint
  {https://arxiv.org/abs/2004.06995} {arXiv:2004.06995 [astro-ph.CO]}
  \BibitemShut {NoStop}%
\bibitem [{\citenamefont {Ellis}\ \emph {et~al.}(2019)\citenamefont {Ellis},
  \citenamefont {Lewicki},\ and\ \citenamefont {No}}]{Ellis:2018mja}%
  \BibitemOpen
  \bibfield  {author} {\bibinfo {author} {\bibfnamefont {J.}~\bibnamefont
  {Ellis}}, \bibinfo {author} {\bibfnamefont {M.}~\bibnamefont {Lewicki}},\
  and\ \bibinfo {author} {\bibfnamefont {J.~M.}\ \bibnamefont {No}},\
  }\bibfield  {title} {\bibinfo {title} {{On the Maximal Strength of a
  First-Order Electroweak Phase Transition and its Gravitational Wave
  Signal}},\ }\href {https://doi.org/10.1088/1475-7516/2019/04/003} {\bibfield
  {journal} {\bibinfo  {journal} {JCAP}\ }\textbf {\bibinfo {volume} {04}},\
  \bibinfo {pages} {003}},\ \Eprint {https://arxiv.org/abs/1809.08242}
  {arXiv:1809.08242 [hep-ph]} \BibitemShut {NoStop}%
\bibitem [{\citenamefont {Bodeker}\ and\ \citenamefont
  {Moore}(2009)}]{Bodeker:2009qy}%
  \BibitemOpen
  \bibfield  {author} {\bibinfo {author} {\bibfnamefont {D.}~\bibnamefont
  {Bodeker}}\ and\ \bibinfo {author} {\bibfnamefont {G.~D.}\ \bibnamefont
  {Moore}},\ }\bibfield  {title} {\bibinfo {title} {{Can electroweak bubble
  walls run away?}},\ }\href {https://doi.org/10.1088/1475-7516/2009/05/009}
  {\bibfield  {journal} {\bibinfo  {journal} {JCAP}\ }\textbf {\bibinfo
  {volume} {05}},\ \bibinfo {pages} {009}},\ \Eprint
  {https://arxiv.org/abs/0903.4099} {arXiv:0903.4099 [hep-ph]} \BibitemShut
  {NoStop}%
\bibitem [{\citenamefont {Bodeker}\ and\ \citenamefont
  {Moore}(2017)}]{Bodeker:2017cim}%
  \BibitemOpen
  \bibfield  {author} {\bibinfo {author} {\bibfnamefont {D.}~\bibnamefont
  {Bodeker}}\ and\ \bibinfo {author} {\bibfnamefont {G.~D.}\ \bibnamefont
  {Moore}},\ }\bibfield  {title} {\bibinfo {title} {{Electroweak Bubble Wall
  Speed Limit}},\ }\href {https://doi.org/10.1088/1475-7516/2017/05/025}
  {\bibfield  {journal} {\bibinfo  {journal} {JCAP}\ }\textbf {\bibinfo
  {volume} {05}},\ \bibinfo {pages} {025}},\ \Eprint
  {https://arxiv.org/abs/1703.08215} {arXiv:1703.08215 [hep-ph]} \BibitemShut
  {NoStop}%
\bibitem [{\citenamefont {Espinosa}\ \emph {et~al.}(2010)\citenamefont
  {Espinosa}, \citenamefont {Konstandin}, \citenamefont {No},\ and\
  \citenamefont {Servant}}]{Espinosa:2010hh}%
  \BibitemOpen
  \bibfield  {author} {\bibinfo {author} {\bibfnamefont {J.~R.}\ \bibnamefont
  {Espinosa}}, \bibinfo {author} {\bibfnamefont {T.}~\bibnamefont
  {Konstandin}}, \bibinfo {author} {\bibfnamefont {J.~M.}\ \bibnamefont {No}},\
  and\ \bibinfo {author} {\bibfnamefont {G.}~\bibnamefont {Servant}},\
  }\bibfield  {title} {\bibinfo {title} {{Energy Budget of Cosmological
  First-order Phase Transitions}},\ }\href
  {https://doi.org/10.1088/1475-7516/2010/06/028} {\bibfield  {journal}
  {\bibinfo  {journal} {JCAP}\ }\textbf {\bibinfo {volume} {06}},\ \bibinfo
  {pages} {028}},\ \Eprint {https://arxiv.org/abs/1004.4187} {arXiv:1004.4187
  [hep-ph]} \BibitemShut {NoStop}%
\bibitem [{\citenamefont {Kamionkowski}\ \emph {et~al.}(1994)\citenamefont
  {Kamionkowski}, \citenamefont {Kosowsky},\ and\ \citenamefont
  {Turner}}]{Kamionkowski:1993fg}%
  \BibitemOpen
  \bibfield  {author} {\bibinfo {author} {\bibfnamefont {M.}~\bibnamefont
  {Kamionkowski}}, \bibinfo {author} {\bibfnamefont {A.}~\bibnamefont
  {Kosowsky}},\ and\ \bibinfo {author} {\bibfnamefont {M.~S.}\ \bibnamefont
  {Turner}},\ }\bibfield  {title} {\bibinfo {title} {{Gravitational radiation
  from first order phase transitions}},\ }\href
  {https://doi.org/10.1103/PhysRevD.49.2837} {\bibfield  {journal} {\bibinfo
  {journal} {Phys. Rev. D}\ }\textbf {\bibinfo {volume} {49}},\ \bibinfo
  {pages} {2837} (\bibinfo {year} {1994})},\ \Eprint
  {https://arxiv.org/abs/astro-ph/9310044} {arXiv:astro-ph/9310044}
  \BibitemShut {NoStop}%
\bibitem [{\citenamefont {Hindmarsh}\ \emph {et~al.}(2014)\citenamefont
  {Hindmarsh}, \citenamefont {Huber}, \citenamefont {Rummukainen},\ and\
  \citenamefont {Weir}}]{Hindmarsh:2013xza}%
  \BibitemOpen
  \bibfield  {author} {\bibinfo {author} {\bibfnamefont {M.}~\bibnamefont
  {Hindmarsh}}, \bibinfo {author} {\bibfnamefont {S.~J.}\ \bibnamefont
  {Huber}}, \bibinfo {author} {\bibfnamefont {K.}~\bibnamefont {Rummukainen}},\
  and\ \bibinfo {author} {\bibfnamefont {D.~J.}\ \bibnamefont {Weir}},\
  }\bibfield  {title} {\bibinfo {title} {{Gravitational waves from the sound of
  a first order phase transition}},\ }\href
  {https://doi.org/10.1103/PhysRevLett.112.041301} {\bibfield  {journal}
  {\bibinfo  {journal} {Phys. Rev. Lett.}\ }\textbf {\bibinfo {volume} {112}},\
  \bibinfo {pages} {041301} (\bibinfo {year} {2014})},\ \Eprint
  {https://arxiv.org/abs/1304.2433} {arXiv:1304.2433 [hep-ph]} \BibitemShut
  {NoStop}%
\bibitem [{\citenamefont {Guo}\ \emph {et~al.}(2021)\citenamefont {Guo},
  \citenamefont {Sinha}, \citenamefont {Vagie},\ and\ \citenamefont
  {White}}]{Guo:2020grp}%
  \BibitemOpen
  \bibfield  {author} {\bibinfo {author} {\bibfnamefont {H.-K.}\ \bibnamefont
  {Guo}}, \bibinfo {author} {\bibfnamefont {K.}~\bibnamefont {Sinha}}, \bibinfo
  {author} {\bibfnamefont {D.}~\bibnamefont {Vagie}},\ and\ \bibinfo {author}
  {\bibfnamefont {G.}~\bibnamefont {White}},\ }\bibfield  {title} {\bibinfo
  {title} {{Phase Transitions in an Expanding Universe: Stochastic
  Gravitational Waves in Standard and Non-Standard Histories}},\ }\href
  {https://doi.org/10.1088/1475-7516/2021/01/001} {\bibfield  {journal}
  {\bibinfo  {journal} {JCAP}\ }\textbf {\bibinfo {volume} {01}},\ \bibinfo
  {pages} {001}},\ \Eprint {https://arxiv.org/abs/2007.08537} {arXiv:2007.08537
  [hep-ph]} \BibitemShut {NoStop}%
\bibitem [{\citenamefont {Caprini}\ \emph {et~al.}(2009)\citenamefont
  {Caprini}, \citenamefont {Durrer},\ and\ \citenamefont
  {Servant}}]{Caprini:2009yp}%
  \BibitemOpen
  \bibfield  {author} {\bibinfo {author} {\bibfnamefont {C.}~\bibnamefont
  {Caprini}}, \bibinfo {author} {\bibfnamefont {R.}~\bibnamefont {Durrer}},\
  and\ \bibinfo {author} {\bibfnamefont {G.}~\bibnamefont {Servant}},\
  }\bibfield  {title} {\bibinfo {title} {{The stochastic gravitational wave
  background from turbulence and magnetic fields generated by a first-order
  phase transition}},\ }\href {https://doi.org/10.1088/1475-7516/2009/12/024}
  {\bibfield  {journal} {\bibinfo  {journal} {JCAP}\ }\textbf {\bibinfo
  {volume} {12}},\ \bibinfo {pages} {024}},\ \Eprint
  {https://arxiv.org/abs/0909.0622} {arXiv:0909.0622 [astro-ph.CO]}
  \BibitemShut {NoStop}%
\bibitem [{\citenamefont {Robson}\ \emph {et~al.}(2019)\citenamefont {Robson},
  \citenamefont {Cornish},\ and\ \citenamefont {Liu}}]{Robson:2018ifk}%
  \BibitemOpen
  \bibfield  {author} {\bibinfo {author} {\bibfnamefont {T.}~\bibnamefont
  {Robson}}, \bibinfo {author} {\bibfnamefont {N.~J.}\ \bibnamefont
  {Cornish}},\ and\ \bibinfo {author} {\bibfnamefont {C.}~\bibnamefont {Liu}},\
  }\bibfield  {title} {\bibinfo {title} {{The construction and use of LISA
  sensitivity curves}},\ }\href {https://doi.org/10.1088/1361-6382/ab1101}
  {\bibfield  {journal} {\bibinfo  {journal} {Class. Quant. Grav.}\ }\textbf
  {\bibinfo {volume} {36}},\ \bibinfo {pages} {105011} (\bibinfo {year}
  {2019})},\ \Eprint {https://arxiv.org/abs/1803.01944} {arXiv:1803.01944
  [astro-ph.HE]} \BibitemShut {NoStop}%
\bibitem [{\citenamefont {Yagi}\ and\ \citenamefont
  {Seto}(2011)}]{Yagi:2011wg}%
  \BibitemOpen
  \bibfield  {author} {\bibinfo {author} {\bibfnamefont {K.}~\bibnamefont
  {Yagi}}\ and\ \bibinfo {author} {\bibfnamefont {N.}~\bibnamefont {Seto}},\
  }\bibfield  {title} {\bibinfo {title} {{Detector configuration of DECIGO/BBO
  and identification of cosmological neutron-star binaries}},\ }\href
  {https://doi.org/10.1103/PhysRevD.83.044011} {\bibfield  {journal} {\bibinfo
  {journal} {Phys. Rev. D}\ }\textbf {\bibinfo {volume} {83}},\ \bibinfo
  {pages} {044011} (\bibinfo {year} {2011})},\ \bibinfo {note} {[Erratum:
  Phys.Rev.D 95, 109901 (2017)]},\ \Eprint {https://arxiv.org/abs/1101.3940}
  {arXiv:1101.3940 [astro-ph.CO]} \BibitemShut {NoStop}%
\bibitem [{\citenamefont {Thrane}\ and\ \citenamefont
  {Romano}(2013)}]{Thrane:2013oya}%
  \BibitemOpen
  \bibfield  {author} {\bibinfo {author} {\bibfnamefont {E.}~\bibnamefont
  {Thrane}}\ and\ \bibinfo {author} {\bibfnamefont {J.~D.}\ \bibnamefont
  {Romano}},\ }\bibfield  {title} {\bibinfo {title} {{Sensitivity curves for
  searches for gravitational-wave backgrounds}},\ }\href
  {https://doi.org/10.1103/PhysRevD.88.124032} {\bibfield  {journal} {\bibinfo
  {journal} {Phys. Rev. D}\ }\textbf {\bibinfo {volume} {88}},\ \bibinfo
  {pages} {124032} (\bibinfo {year} {2013})},\ \Eprint
  {https://arxiv.org/abs/1310.5300} {arXiv:1310.5300 [astro-ph.IM]}
  \BibitemShut {NoStop}%
\bibitem [{\citenamefont {Pedregosa}\ \emph {et~al.}(2011)\citenamefont
  {Pedregosa} \emph {et~al.}}]{Pedregosa:2011ork}%
  \BibitemOpen
  \bibfield  {author} {\bibinfo {author} {\bibfnamefont {F.}~\bibnamefont
  {Pedregosa}} \emph {et~al.},\ }\bibfield  {title} {\bibinfo {title}
  {{Scikit-learn: Machine Learning in Python}},\ }\href@noop {} {\bibfield
  {journal} {\bibinfo  {journal} {J. Machine Learning Res.}\ }\textbf {\bibinfo
  {volume} {12}},\ \bibinfo {pages} {2825} (\bibinfo {year} {2011})},\ \Eprint
  {https://arxiv.org/abs/1201.0490} {arXiv:1201.0490 [cs.LG]} \BibitemShut
  {NoStop}%
\bibitem [{\citenamefont {Garny}\ and\ \citenamefont
  {Konstandin}(2012)}]{Garny:2012cg}%
  \BibitemOpen
  \bibfield  {author} {\bibinfo {author} {\bibfnamefont {M.}~\bibnamefont
  {Garny}}\ and\ \bibinfo {author} {\bibfnamefont {T.}~\bibnamefont
  {Konstandin}},\ }\bibfield  {title} {\bibinfo {title} {{On the gauge
  dependence of vacuum transitions at finite temperature}},\ }\href
  {https://doi.org/10.1007/JHEP07(2012)189} {\bibfield  {journal} {\bibinfo
  {journal} {JHEP}\ }\textbf {\bibinfo {volume} {07}},\ \bibinfo {pages}
  {189}},\ \Eprint {https://arxiv.org/abs/1205.3392} {arXiv:1205.3392 [hep-ph]}
  \BibitemShut {NoStop}%
\bibitem [{\citenamefont {Kajantie}\ \emph
  {et~al.}(1996{\natexlab{b}})\citenamefont {Kajantie}, \citenamefont {Laine},
  \citenamefont {Rummukainen},\ and\ \citenamefont
  {Shaposhnikov}}]{Kajantie:1995dw}%
  \BibitemOpen
  \bibfield  {author} {\bibinfo {author} {\bibfnamefont {K.}~\bibnamefont
  {Kajantie}}, \bibinfo {author} {\bibfnamefont {M.}~\bibnamefont {Laine}},
  \bibinfo {author} {\bibfnamefont {K.}~\bibnamefont {Rummukainen}},\ and\
  \bibinfo {author} {\bibfnamefont {M.~E.}\ \bibnamefont {Shaposhnikov}},\
  }\bibfield  {title} {\bibinfo {title} {{Generic rules for high temperature
  dimensional reduction and their application to the standard model}},\ }\href
  {https://doi.org/10.1016/0550-3213(95)00549-8} {\bibfield  {journal}
  {\bibinfo  {journal} {Nucl. Phys. B}\ }\textbf {\bibinfo {volume} {458}},\
  \bibinfo {pages} {90} (\bibinfo {year} {1996}{\natexlab{b}})},\ \Eprint
  {https://arxiv.org/abs/hep-ph/9508379} {arXiv:hep-ph/9508379} \BibitemShut
  {NoStop}%
\bibitem [{\citenamefont {Gould}\ and\ \citenamefont
  {Tenkanen}(2021)}]{Gould:2021oba}%
  \BibitemOpen
  \bibfield  {author} {\bibinfo {author} {\bibfnamefont {O.}~\bibnamefont
  {Gould}}\ and\ \bibinfo {author} {\bibfnamefont {T.~V.~I.}\ \bibnamefont
  {Tenkanen}},\ }\bibfield  {title} {\bibinfo {title} {{On the perturbative
  expansion at high temperature and implications for cosmological phase
  transitions}},\ }\href {https://doi.org/10.1007/JHEP06(2021)069} {\bibfield
  {journal} {\bibinfo  {journal} {JHEP}\ }\textbf {\bibinfo {volume} {06}},\
  \bibinfo {pages} {069}},\ \Eprint {https://arxiv.org/abs/2104.04399}
  {arXiv:2104.04399 [hep-ph]} \BibitemShut {NoStop}%
\bibitem [{\citenamefont {Hindmarsh}\ \emph {et~al.}(2017)\citenamefont
  {Hindmarsh}, \citenamefont {Huber}, \citenamefont {Rummukainen},\ and\
  \citenamefont {Weir}}]{Hindmarsh:2017gnf}%
  \BibitemOpen
  \bibfield  {author} {\bibinfo {author} {\bibfnamefont {M.}~\bibnamefont
  {Hindmarsh}}, \bibinfo {author} {\bibfnamefont {S.~J.}\ \bibnamefont
  {Huber}}, \bibinfo {author} {\bibfnamefont {K.}~\bibnamefont {Rummukainen}},\
  and\ \bibinfo {author} {\bibfnamefont {D.~J.}\ \bibnamefont {Weir}},\
  }\bibfield  {title} {\bibinfo {title} {{Shape of the acoustic gravitational
  wave power spectrum from a first order phase transition}},\ }\href
  {https://doi.org/10.1103/PhysRevD.96.103520} {\bibfield  {journal} {\bibinfo
  {journal} {Phys. Rev. D}\ }\textbf {\bibinfo {volume} {96}},\ \bibinfo
  {pages} {103520} (\bibinfo {year} {2017})},\ \bibinfo {note} {[Erratum:
  Phys.Rev.D 101, 089902 (2020)]},\ \Eprint {https://arxiv.org/abs/1704.05871}
  {arXiv:1704.05871 [astro-ph.CO]} \BibitemShut {NoStop}%
\bibitem [{\citenamefont {Alguero}\ \emph {et~al.}(2024)\citenamefont
  {Alguero}, \citenamefont {Belanger}, \citenamefont {Boudjema}, \citenamefont
  {Chakraborti}, \citenamefont {Goudelis}, \citenamefont {Kraml}, \citenamefont
  {Mjallal},\ and\ \citenamefont {Pukhov}}]{Alguero:2023zol}%
  \BibitemOpen
  \bibfield  {author} {\bibinfo {author} {\bibfnamefont {G.}~\bibnamefont
  {Alguero}}, \bibinfo {author} {\bibfnamefont {G.}~\bibnamefont {Belanger}},
  \bibinfo {author} {\bibfnamefont {F.}~\bibnamefont {Boudjema}}, \bibinfo
  {author} {\bibfnamefont {S.}~\bibnamefont {Chakraborti}}, \bibinfo {author}
  {\bibfnamefont {A.}~\bibnamefont {Goudelis}}, \bibinfo {author}
  {\bibfnamefont {S.}~\bibnamefont {Kraml}}, \bibinfo {author} {\bibfnamefont
  {A.}~\bibnamefont {Mjallal}},\ and\ \bibinfo {author} {\bibfnamefont
  {A.}~\bibnamefont {Pukhov}},\ }\bibfield  {title} {\bibinfo {title}
  {{micrOMEGAs 6.0: N-component dark matter}},\ }\href
  {https://doi.org/10.1016/j.cpc.2024.109133} {\bibfield  {journal} {\bibinfo
  {journal} {Comput. Phys. Commun.}\ }\textbf {\bibinfo {volume} {299}},\
  \bibinfo {pages} {109133} (\bibinfo {year} {2024})},\ \Eprint
  {https://arxiv.org/abs/2312.14894} {arXiv:2312.14894 [hep-ph]} \BibitemShut
  {NoStop}%
\bibitem [{\citenamefont {Belanger}\ \emph {et~al.}(2027)\citenamefont
  {Belanger}, \citenamefont {Belyaev}, \citenamefont {Bernal}, \citenamefont
  {Boudjema}, \citenamefont {Chakraborti}, \citenamefont {Goudelis},\ and\
  \citenamefont {Pukhov}}]{Belanger:2026asz}%
  \BibitemOpen
  \bibfield  {author} {\bibinfo {author} {\bibfnamefont {G.}~\bibnamefont
  {Belanger}}, \bibinfo {author} {\bibfnamefont {A.}~\bibnamefont {Belyaev}},
  \bibinfo {author} {\bibfnamefont {N.}~\bibnamefont {Bernal}}, \bibinfo
  {author} {\bibfnamefont {F.}~\bibnamefont {Boudjema}}, \bibinfo {author}
  {\bibfnamefont {S.}~\bibnamefont {Chakraborti}}, \bibinfo {author}
  {\bibfnamefont {A.}~\bibnamefont {Goudelis}},\ and\ \bibinfo {author}
  {\bibfnamefont {A.}~\bibnamefont {Pukhov}},\ }\bibfield  {title} {\bibinfo
  {title} {{micrOMEGAs 7: Beyond standard cosmology}},\ }\href
  {https://doi.org/10.1016/j.cpc.2026.110557} {\bibfield  {journal} {\bibinfo
  {journal} {Comput. Phys. Commun.}\ }\textbf {\bibinfo {volume} {332}},\
  \bibinfo {pages} {110557} (\bibinfo {year} {2027})},\ \Eprint
  {https://arxiv.org/abs/2606.06645} {arXiv:2606.06645 [hep-ph]} \BibitemShut
  {NoStop}%
\bibitem [{\citenamefont {Belyaev}\ \emph {et~al.}(2013)\citenamefont
  {Belyaev}, \citenamefont {Christensen},\ and\ \citenamefont
  {Pukhov}}]{Belyaev:2012qa}%
  \BibitemOpen
  \bibfield  {author} {\bibinfo {author} {\bibfnamefont {A.}~\bibnamefont
  {Belyaev}}, \bibinfo {author} {\bibfnamefont {N.~D.}\ \bibnamefont
  {Christensen}},\ and\ \bibinfo {author} {\bibfnamefont {A.}~\bibnamefont
  {Pukhov}},\ }\bibfield  {title} {\bibinfo {title} {{CalcHEP 3.4 for collider
  physics within and beyond the Standard Model}},\ }\href
  {https://doi.org/10.1016/j.cpc.2013.01.014} {\bibfield  {journal} {\bibinfo
  {journal} {Comput. Phys. Commun.}\ }\textbf {\bibinfo {volume} {184}},\
  \bibinfo {pages} {1729} (\bibinfo {year} {2013})},\ \Eprint
  {https://arxiv.org/abs/1207.6082} {arXiv:1207.6082 [hep-ph]} \BibitemShut
  {NoStop}%
\bibitem [{\citenamefont {Aghanim}\ \emph {et~al.}(2020)\citenamefont {Aghanim}
  \emph {et~al.}}]{Planck:2018vyg}%
  \BibitemOpen
  \bibfield  {author} {\bibinfo {author} {\bibfnamefont {N.}~\bibnamefont
  {Aghanim}} \emph {et~al.} (\bibinfo {collaboration} {Planck}),\ }\bibfield
  {title} {\bibinfo {title} {{Planck 2018 results. VI. Cosmological
  parameters}},\ }\href {https://doi.org/10.1051/0004-6361/201833910}
  {\bibfield  {journal} {\bibinfo  {journal} {Astron. Astrophys.}\ }\textbf
  {\bibinfo {volume} {641}},\ \bibinfo {pages} {A6} (\bibinfo {year} {2020})},\
  \bibinfo {note} {[Erratum: Astron.Astrophys. 652, C4 (2021)]},\ \Eprint
  {https://arxiv.org/abs/1807.06209} {arXiv:1807.06209 [astro-ph.CO]}
  \BibitemShut {NoStop}%
\bibitem [{\citenamefont {Cirelli}\ \emph {et~al.}(2006)\citenamefont
  {Cirelli}, \citenamefont {Fornengo},\ and\ \citenamefont
  {Strumia}}]{Cirelli:2005uq}%
  \BibitemOpen
  \bibfield  {author} {\bibinfo {author} {\bibfnamefont {M.}~\bibnamefont
  {Cirelli}}, \bibinfo {author} {\bibfnamefont {N.}~\bibnamefont {Fornengo}},\
  and\ \bibinfo {author} {\bibfnamefont {A.}~\bibnamefont {Strumia}},\
  }\bibfield  {title} {\bibinfo {title} {{Minimal dark matter}},\ }\href
  {https://doi.org/10.1016/j.nuclphysb.2006.07.012} {\bibfield  {journal}
  {\bibinfo  {journal} {Nucl. Phys. B}\ }\textbf {\bibinfo {volume} {753}},\
  \bibinfo {pages} {178} (\bibinfo {year} {2006})},\ \Eprint
  {https://arxiv.org/abs/hep-ph/0512090} {arXiv:hep-ph/0512090} \BibitemShut
  {NoStop}%
\bibitem [{\citenamefont {Aalbers}\ \emph {et~al.}(2025)\citenamefont {Aalbers}
  \emph {et~al.}}]{LZ:2024zvo}%
  \BibitemOpen
  \bibfield  {author} {\bibinfo {author} {\bibfnamefont {J.}~\bibnamefont
  {Aalbers}} \emph {et~al.} (\bibinfo {collaboration} {LZ}),\ }\bibfield
  {title} {\bibinfo {title} {{Dark Matter Search Results from
  4.2{\,}{\,}Tonne-Years of Exposure of the LUX-ZEPLIN (LZ) Experiment}},\
  }\href {https://doi.org/10.1103/4dyc-z8zf} {\bibfield  {journal} {\bibinfo
  {journal} {Phys. Rev. Lett.}\ }\textbf {\bibinfo {volume} {135}},\ \bibinfo
  {pages} {011802} (\bibinfo {year} {2025})},\ \Eprint
  {https://arxiv.org/abs/2410.17036} {arXiv:2410.17036 [hep-ex]} \BibitemShut
  {NoStop}%
\bibitem [{\citenamefont {Griest}\ and\ \citenamefont
  {Seckel}(1991)}]{Griest:1990kh}%
  \BibitemOpen
  \bibfield  {author} {\bibinfo {author} {\bibfnamefont {K.}~\bibnamefont
  {Griest}}\ and\ \bibinfo {author} {\bibfnamefont {D.}~\bibnamefont
  {Seckel}},\ }\bibfield  {title} {\bibinfo {title} {{Three exceptions in the
  calculation of relic abundances}},\ }\href
  {https://doi.org/10.1103/PhysRevD.43.3191} {\bibfield  {journal} {\bibinfo
  {journal} {Phys. Rev. D}\ }\textbf {\bibinfo {volume} {43}},\ \bibinfo
  {pages} {3191} (\bibinfo {year} {1991})}\BibitemShut {NoStop}%
\bibitem [{\citenamefont {Edsjo}\ and\ \citenamefont
  {Gondolo}(1997)}]{Edsjo:1997bg}%
  \BibitemOpen
  \bibfield  {author} {\bibinfo {author} {\bibfnamefont {J.}~\bibnamefont
  {Edsjo}}\ and\ \bibinfo {author} {\bibfnamefont {P.}~\bibnamefont
  {Gondolo}},\ }\bibfield  {title} {\bibinfo {title} {{Neutralino relic density
  including coannihilations}},\ }\href
  {https://doi.org/10.1103/PhysRevD.56.1879} {\bibfield  {journal} {\bibinfo
  {journal} {Phys. Rev. D}\ }\textbf {\bibinfo {volume} {56}},\ \bibinfo
  {pages} {1879} (\bibinfo {year} {1997})},\ \Eprint
  {https://arxiv.org/abs/hep-ph/9704361} {arXiv:hep-ph/9704361} \BibitemShut
  {NoStop}%
\bibitem [{\citenamefont {Garny}\ \emph {et~al.}(2017)\citenamefont {Garny},
  \citenamefont {Heisig}, \citenamefont {L{\"u}lf},\ and\ \citenamefont
  {Vogl}}]{Garny:2017rxs}%
  \BibitemOpen
  \bibfield  {author} {\bibinfo {author} {\bibfnamefont {M.}~\bibnamefont
  {Garny}}, \bibinfo {author} {\bibfnamefont {J.}~\bibnamefont {Heisig}},
  \bibinfo {author} {\bibfnamefont {B.}~\bibnamefont {L{\"u}lf}},\ and\
  \bibinfo {author} {\bibfnamefont {S.}~\bibnamefont {Vogl}},\ }\bibfield
  {title} {\bibinfo {title} {{Coannihilation without chemical equilibrium}},\
  }\href {https://doi.org/10.1103/PhysRevD.96.103521} {\bibfield  {journal}
  {\bibinfo  {journal} {Phys. Rev. D}\ }\textbf {\bibinfo {volume} {96}},\
  \bibinfo {pages} {103521} (\bibinfo {year} {2017})},\ \Eprint
  {https://arxiv.org/abs/1705.09292} {arXiv:1705.09292 [hep-ph]} \BibitemShut
  {NoStop}%
\bibitem [{\citenamefont {Toma}\ and\ \citenamefont
  {Vicente}(2014)}]{Toma:2013zsa}%
  \BibitemOpen
  \bibfield  {author} {\bibinfo {author} {\bibfnamefont {T.}~\bibnamefont
  {Toma}}\ and\ \bibinfo {author} {\bibfnamefont {A.}~\bibnamefont {Vicente}},\
  }\bibfield  {title} {\bibinfo {title} {{Lepton Flavor Violation in the
  Scotogenic Model}},\ }\href {https://doi.org/10.1007/JHEP01(2014)160}
  {\bibfield  {journal} {\bibinfo  {journal} {JHEP}\ }\textbf {\bibinfo
  {volume} {01}},\ \bibinfo {pages} {160}},\ \Eprint
  {https://arxiv.org/abs/1312.2840} {arXiv:1312.2840 [hep-ph]} \BibitemShut
  {NoStop}%
\bibitem [{\citenamefont {Afanaciev}\ \emph {et~al.}(2025)\citenamefont
  {Afanaciev} \emph {et~al.}}]{MEGII:2025gzr}%
  \BibitemOpen
  \bibfield  {author} {\bibinfo {author} {\bibfnamefont {K.}~\bibnamefont
  {Afanaciev}} \emph {et~al.} (\bibinfo {collaboration} {MEG II}),\ }\bibfield
  {title} {\bibinfo {title} {{New limit on the $\mu^+ \to e^+ \gamma$ decay
  with the MEG II experiment}},\ }\href
  {https://doi.org/10.1140/epjc/s10052-025-14906-3} {\bibfield  {journal}
  {\bibinfo  {journal} {Eur. Phys. J. C}\ }\textbf {\bibinfo {volume} {85}},\
  \bibinfo {pages} {1177} (\bibinfo {year} {2025})},\ \bibinfo {note}
  {[Erratum: Eur.Phys.J.C 85, 1317 (2025)]},\ \Eprint
  {https://arxiv.org/abs/2504.15711} {arXiv:2504.15711 [hep-ex]} \BibitemShut
  {NoStop}%
\bibitem [{\citenamefont {Baldini}\ \emph {et~al.}(2018)\citenamefont {Baldini}
  \emph {et~al.}}]{MEGII:2018kmf}%
  \BibitemOpen
  \bibfield  {author} {\bibinfo {author} {\bibfnamefont {A.~M.}\ \bibnamefont
  {Baldini}} \emph {et~al.} (\bibinfo {collaboration} {MEG II}),\ }\bibfield
  {title} {\bibinfo {title} {{The design of the MEG II experiment}},\ }\href
  {https://doi.org/10.1140/epjc/s10052-018-5845-6} {\bibfield  {journal}
  {\bibinfo  {journal} {Eur. Phys. J. C}\ }\textbf {\bibinfo {volume} {78}},\
  \bibinfo {pages} {380} (\bibinfo {year} {2018})},\ \Eprint
  {https://arxiv.org/abs/1801.04688} {arXiv:1801.04688 [physics.ins-det]}
  \BibitemShut {NoStop}%
\bibitem [{\citenamefont {Aubert}\ \emph {et~al.}(2010)\citenamefont {Aubert}
  \emph {et~al.}}]{BaBar:2009hkt}%
  \BibitemOpen
  \bibfield  {author} {\bibinfo {author} {\bibfnamefont {B.}~\bibnamefont
  {Aubert}} \emph {et~al.} (\bibinfo {collaboration} {BaBar}),\ }\bibfield
  {title} {\bibinfo {title} {{Searches for Lepton Flavor Violation in the
  Decays $\tau^\pm \to e^\pm \gamma$ and $\tau^\pm \to \mu^\pm \gamma$}},\
  }\href {https://doi.org/10.1103/PhysRevLett.104.021802} {\bibfield  {journal}
  {\bibinfo  {journal} {Phys. Rev. Lett.}\ }\textbf {\bibinfo {volume} {104}},\
  \bibinfo {pages} {021802} (\bibinfo {year} {2010})},\ \Eprint
  {https://arxiv.org/abs/0908.2381} {arXiv:0908.2381 [hep-ex]} \BibitemShut
  {NoStop}%
\bibitem [{\citenamefont {Abdesselam}\ \emph {et~al.}(2021)\citenamefont
  {Abdesselam} \emph {et~al.}}]{Belle:2021ysv}%
  \BibitemOpen
  \bibfield  {author} {\bibinfo {author} {\bibfnamefont {A.}~\bibnamefont
  {Abdesselam}} \emph {et~al.} (\bibinfo {collaboration} {Belle}),\ }\bibfield
  {title} {\bibinfo {title} {{Search for lepton-flavor-violating tau-lepton
  decays to $\ell\gamma$ at Belle}},\ }\href
  {https://doi.org/10.1007/JHEP10(2021)019} {\bibfield  {journal} {\bibinfo
  {journal} {JHEP}\ }\textbf {\bibinfo {volume} {10}},\ \bibinfo {pages}
  {19}},\ \Eprint {https://arxiv.org/abs/2103.12994} {arXiv:2103.12994
  [hep-ex]} \BibitemShut {NoStop}%
\bibitem [{\citenamefont {Bellgardt}\ \emph {et~al.}(1988)\citenamefont
  {Bellgardt} \emph {et~al.}}]{SINDRUM:1987nra}%
  \BibitemOpen
  \bibfield  {author} {\bibinfo {author} {\bibfnamefont {U.}~\bibnamefont
  {Bellgardt}} \emph {et~al.} (\bibinfo {collaboration} {SINDRUM}),\ }\bibfield
   {title} {\bibinfo {title} {{Search for the Decay $\mu^+ \to e^+ e^+ e^-$}},\
  }\href {https://doi.org/10.1016/0550-3213(88)90462-2} {\bibfield  {journal}
  {\bibinfo  {journal} {Nucl. Phys. B}\ }\textbf {\bibinfo {volume} {299}},\
  \bibinfo {pages} {1} (\bibinfo {year} {1988})}\BibitemShut {NoStop}%
\bibitem [{\citenamefont {Blondel}\ \emph {et~al.}(2013)\citenamefont {Blondel}
  \emph {et~al.}}]{Blondel:2013ia}%
  \BibitemOpen
  \bibfield  {author} {\bibinfo {author} {\bibfnamefont {A.}~\bibnamefont
  {Blondel}} \emph {et~al.},\ }\bibfield  {title} {\bibinfo {title} {{Research
  Proposal for an Experiment to Search for the Decay $\mu \to eee$}},\
  }\href@noop {} {\  (\bibinfo {year} {2013})},\ \Eprint
  {https://arxiv.org/abs/1301.6113} {arXiv:1301.6113 [physics.ins-det]}
  \BibitemShut {NoStop}%
\bibitem [{\citenamefont {Hayasaka}\ \emph {et~al.}(2010)\citenamefont
  {Hayasaka} \emph {et~al.}}]{Hayasaka:2010np}%
  \BibitemOpen
  \bibfield  {author} {\bibinfo {author} {\bibfnamefont {K.}~\bibnamefont
  {Hayasaka}} \emph {et~al.},\ }\bibfield  {title} {\bibinfo {title} {{Search
  for Lepton Flavor Violating Tau Decays into Three Leptons with 719 Million
  Produced Tau+Tau- Pairs}},\ }\href
  {https://doi.org/10.1016/j.physletb.2010.03.037} {\bibfield  {journal}
  {\bibinfo  {journal} {Phys. Lett. B}\ }\textbf {\bibinfo {volume} {687}},\
  \bibinfo {pages} {139} (\bibinfo {year} {2010})},\ \Eprint
  {https://arxiv.org/abs/1001.3221} {arXiv:1001.3221 [hep-ex]} \BibitemShut
  {NoStop}%
\bibitem [{\citenamefont {Dohmen}\ \emph {et~al.}(1993)\citenamefont {Dohmen}
  \emph {et~al.}}]{SINDRUMII:1993gxf}%
  \BibitemOpen
  \bibfield  {author} {\bibinfo {author} {\bibfnamefont {C.}~\bibnamefont
  {Dohmen}} \emph {et~al.} (\bibinfo {collaboration} {SINDRUM II}),\ }\bibfield
   {title} {\bibinfo {title} {{Test of lepton flavor conservation in mu
  ---{\ensuremath{>}} e conversion on titanium}},\ }\href
  {https://doi.org/10.1016/0370-2693(93)91383-X} {\bibfield  {journal}
  {\bibinfo  {journal} {Phys. Lett. B}\ }\textbf {\bibinfo {volume} {317}},\
  \bibinfo {pages} {631} (\bibinfo {year} {1993})}\BibitemShut {NoStop}%
\bibitem [{\citenamefont {Bertl}\ \emph {et~al.}(2006)\citenamefont {Bertl}
  \emph {et~al.}}]{SINDRUMII:2006dvw}%
  \BibitemOpen
  \bibfield  {author} {\bibinfo {author} {\bibfnamefont {W.~H.}\ \bibnamefont
  {Bertl}} \emph {et~al.} (\bibinfo {collaboration} {SINDRUM II}),\ }\bibfield
  {title} {\bibinfo {title} {{A Search for muon to electron conversion in
  muonic gold}},\ }\href {https://doi.org/10.1140/epjc/s2006-02582-x}
  {\bibfield  {journal} {\bibinfo  {journal} {Eur. Phys. J. C}\ }\textbf
  {\bibinfo {volume} {47}},\ \bibinfo {pages} {337} (\bibinfo {year}
  {2006})}\BibitemShut {NoStop}%
\bibitem [{\citenamefont {Bartoszek}\ \emph {et~al.}(2014)\citenamefont
  {Bartoszek} \emph {et~al.}}]{Mu2e:2014fns}%
  \BibitemOpen
  \bibfield  {author} {\bibinfo {author} {\bibfnamefont {L.}~\bibnamefont
  {Bartoszek}} \emph {et~al.} (\bibinfo {collaboration} {Mu2e}),\ }\bibfield
  {title} {\bibinfo {title} {{Mu2e Technical Design Report}}\ }\href
  {https://doi.org/10.2172/1172555} {10.2172/1172555} (\bibinfo {year}
  {2014}),\ \Eprint {https://arxiv.org/abs/1501.05241} {arXiv:1501.05241
  [physics.ins-det]} \BibitemShut {NoStop}%
\bibitem [{\citenamefont {Abgrall}\ \emph {et~al.}(2021)\citenamefont {Abgrall}
  \emph {et~al.}}]{LEGEND:2021bnm}%
  \BibitemOpen
  \bibfield  {author} {\bibinfo {author} {\bibfnamefont {N.}~\bibnamefont
  {Abgrall}} \emph {et~al.} (\bibinfo {collaboration} {LEGEND}),\ }\bibfield
  {title} {\bibinfo {title} {{The Large Enriched Germanium Experiment for
  Neutrinoless $\beta\beta$ Decay}: {LEGEND-1000 Preconceptual Design
  Report}},\ }\href@noop {} {\  (\bibinfo {year} {2021})},\ \Eprint
  {https://arxiv.org/abs/2107.11462} {arXiv:2107.11462 [physics.ins-det]}
  \BibitemShut {NoStop}%
\bibitem [{\citenamefont {Adhikari}\ \emph {et~al.}(2022)\citenamefont
  {Adhikari} \emph {et~al.}}]{nEXO:2021ujk}%
  \BibitemOpen
  \bibfield  {author} {\bibinfo {author} {\bibfnamefont {G.}~\bibnamefont
  {Adhikari}} \emph {et~al.} (\bibinfo {collaboration} {nEXO}),\ }\bibfield
  {title} {\bibinfo {title} {{nEXO: neutrinoless double beta decay search
  beyond 10$^{28}$ year half-life sensitivity}},\ }\href
  {https://doi.org/10.1088/1361-6471/ac3631} {\bibfield  {journal} {\bibinfo
  {journal} {J. Phys. G}\ }\textbf {\bibinfo {volume} {49}},\ \bibinfo {pages}
  {015104} (\bibinfo {year} {2022})},\ \Eprint
  {https://arxiv.org/abs/2106.16243} {arXiv:2106.16243 [nucl-ex]} \BibitemShut
  {NoStop}%
\bibitem [{\citenamefont {Abramishvili}\ \emph {et~al.}(2020)\citenamefont
  {Abramishvili} \emph {et~al.}}]{COMET:2018auw}%
  \BibitemOpen
  \bibfield  {author} {\bibinfo {author} {\bibfnamefont {R.}~\bibnamefont
  {Abramishvili}} \emph {et~al.} (\bibinfo {collaboration} {COMET}),\
  }\bibfield  {title} {\bibinfo {title} {{COMET Phase-I Technical Design
  Report}},\ }\href {https://doi.org/10.1093/ptep/ptz125} {\bibfield  {journal}
  {\bibinfo  {journal} {PTEP}\ }\textbf {\bibinfo {volume} {2020}},\ \bibinfo
  {pages} {033C01} (\bibinfo {year} {2020})},\ \Eprint
  {https://arxiv.org/abs/1812.09018} {arXiv:1812.09018 [physics.ins-det]}
  \BibitemShut {NoStop}%
\bibitem [{\citenamefont {Kitano}\ \emph {et~al.}(2002)\citenamefont {Kitano},
  \citenamefont {Koike},\ and\ \citenamefont {Okada}}]{Kitano:2002mt}%
  \BibitemOpen
  \bibfield  {author} {\bibinfo {author} {\bibfnamefont {R.}~\bibnamefont
  {Kitano}}, \bibinfo {author} {\bibfnamefont {M.}~\bibnamefont {Koike}},\ and\
  \bibinfo {author} {\bibfnamefont {Y.}~\bibnamefont {Okada}},\ }\bibfield
  {title} {\bibinfo {title} {{Detailed calculation of lepton flavor violating
  muon electron conversion rate for various nuclei}},\ }\href
  {https://doi.org/10.1103/PhysRevD.76.059902} {\bibfield  {journal} {\bibinfo
  {journal} {Phys. Rev. D}\ }\textbf {\bibinfo {volume} {66}},\ \bibinfo
  {pages} {096002} (\bibinfo {year} {2002})},\ \bibinfo {note} {[Erratum:
  Phys.Rev.D 76, 059902 (2007)]},\ \Eprint
  {https://arxiv.org/abs/hep-ph/0203110} {arXiv:hep-ph/0203110} \BibitemShut
  {NoStop}%
\bibitem [{\citenamefont {Cline}\ \emph {et~al.}(2013)\citenamefont {Cline},
  \citenamefont {Kainulainen}, \citenamefont {Scott},\ and\ \citenamefont
  {Weniger}}]{Cline:2013gha}%
  \BibitemOpen
  \bibfield  {author} {\bibinfo {author} {\bibfnamefont {J.~M.}\ \bibnamefont
  {Cline}}, \bibinfo {author} {\bibfnamefont {K.}~\bibnamefont {Kainulainen}},
  \bibinfo {author} {\bibfnamefont {P.}~\bibnamefont {Scott}},\ and\ \bibinfo
  {author} {\bibfnamefont {C.}~\bibnamefont {Weniger}},\ }\bibfield  {title}
  {\bibinfo {title} {{Update on scalar singlet dark matter}},\ }\href
  {https://doi.org/10.1103/PhysRevD.88.055025} {\bibfield  {journal} {\bibinfo
  {journal} {Phys. Rev. D}\ }\textbf {\bibinfo {volume} {88}},\ \bibinfo
  {pages} {055025} (\bibinfo {year} {2013})},\ \bibinfo {note} {[Erratum:
  Phys.Rev.D 92, 039906 (2015)]},\ \Eprint {https://arxiv.org/abs/1306.4710}
  {arXiv:1306.4710 [hep-ph]} \BibitemShut {NoStop}%
\bibitem [{\citenamefont {Herrero-Garcia}\ \emph {et~al.}(2018)\citenamefont
  {Herrero-Garcia}, \citenamefont {Molinaro},\ and\ \citenamefont
  {Schmidt}}]{Herrero-Garcia:2018koq}%
  \BibitemOpen
  \bibfield  {author} {\bibinfo {author} {\bibfnamefont {J.}~\bibnamefont
  {Herrero-Garcia}}, \bibinfo {author} {\bibfnamefont {E.}~\bibnamefont
  {Molinaro}},\ and\ \bibinfo {author} {\bibfnamefont {M.~A.}\ \bibnamefont
  {Schmidt}},\ }\bibfield  {title} {\bibinfo {title} {{Dark matter direct
  detection of a fermionic singlet at one loop}},\ }\href
  {https://doi.org/10.1140/epjc/s10052-018-5935-5} {\bibfield  {journal}
  {\bibinfo  {journal} {Eur. Phys. J. C}\ }\textbf {\bibinfo {volume} {78}},\
  \bibinfo {pages} {471} (\bibinfo {year} {2018})},\ \bibinfo {note} {[Erratum:
  None 82, 53 (2022)]},\ \Eprint {https://arxiv.org/abs/1803.05660}
  {arXiv:1803.05660 [hep-ph]} \BibitemShut {NoStop}%
\bibitem [{\citenamefont {O'Hare}(2021)}]{OHare:2021utq}%
  \BibitemOpen
  \bibfield  {author} {\bibinfo {author} {\bibfnamefont {C.~A.~J.}\
  \bibnamefont {O'Hare}},\ }\bibfield  {title} {\bibinfo {title} {{New
  Definition of the Neutrino Floor for Direct Dark Matter Searches}},\ }\href
  {https://doi.org/10.1103/PhysRevLett.127.251802} {\bibfield  {journal}
  {\bibinfo  {journal} {Phys. Rev. Lett.}\ }\textbf {\bibinfo {volume} {127}},\
  \bibinfo {pages} {251802} (\bibinfo {year} {2021})},\ \Eprint
  {https://arxiv.org/abs/2109.03116} {arXiv:2109.03116 [hep-ph]} \BibitemShut
  {NoStop}%
\end{thebibliography}%

\end{document}